\documentclass[nonblindrev,copyedit]{informs3}

\OneAndAHalfSpacedXI 

\usepackage{endnotes}
\let\footnote=\endnote
\newcommand{\EndnoteScope}{main}

\theoremstyle{TH}

\newcommand{\PaperTitle}{Paying for Proof: Stance Disclosure and Verified-Quality Incentives on Content Platforms}

\makeatletter
\def\@appseccntformat#1{{\upshape Appendix~\csname the#1\endcsname:}\quad}
\makeatother

\usepackage{graphicx}
\usepackage{placeins}
\usepackage{subfigure, epsfig}
\usepackage{natbib}

 \bibpunct[, ]{(}{)}{,}{a}{}{,}%
 \def\bibfont{\footnotesize\baselineskip=10.5pt plus .2pt minus .2pt}%

\usepackage{xurl}
\usepackage{hyperref}
\hypersetup{
    colorlinks=true,
    linkcolor=black,
    filecolor=black,
    urlcolor=black,
    citecolor=blue,
}

\usepackage{array}       
\usepackage{booktabs}    
\usepackage{setspace}    
\usepackage{tabularx}    

\newcolumntype{P}[1]{%
  >{\raggedright\arraybackslash}p{#1}%
}
\newcolumntype{Y}{%
  >{\raggedright\arraybackslash}X%
}
\renewcommand{\theHsection}{\thesection}

\TheoremsNumberedThrough     
\ECRepeatTheorems

\EquationsNumberedThrough    

\begin{document}



\RUNTITLE{Stance Disclosure and Verified-Quality Incentives}

\TITLE{\PaperTitle}

\ARTICLEAUTHORS{%
    \AUTHOR{Ce ZHANG}
    \AFF{HKUST Business School, Hong Kong University of Science and Technology, \EMAIL{czhangdp@connect.ust.hk}}
    \AUTHOR{Lijian Lu\thanks{The authors used generative AI tools (ChatGPT and Claude Code) to assist with editing, derivations, proof validation, and numerical verification. Authors retain sole responsibility for the paper's content. The authors thank Prof. Dongwook SHIN for his helpful comments and suggestions that significantly improve the paper.}}
    \AFF{HKUST Business School, Hong Kong University of Science and Technology, \EMAIL{lijianlu@ust.hk}}
} 

\ABSTRACT{%
Content platforms can reward verifiable production effort and control what viewers learn before reading an item. We study their joint design in a commissioning program with an inherited revenue share, reserved viewing opportunities, and private evidence-production costs. The stance preview changes the audience premium from a favorable verdict and hence the payment needed to induce investment. With uniform outside options and costs, perfect audits, and unconstrained rewards, full disclosure or a cap that preserves this premium is optimal among finite common, audit-independent, stance-only previews. The revenue share determines whether rewards create or remove a capped-disclosure regime. With uniform outside options and perfect audits, an optimal verdict-contingent policy fully reveals stance after favorable verdicts and for unaudited items. A cap on expected reward expenditure can make a disclosure lottery strictly optimal. Independent outside revelation limits feasible coarsening. We characterize payments and equilibria under verification errors at fixed coverage and distinguish evidence quality, viewer choice, and opposing-content exposure. In a public-news illustration, changing disclosure adds substantially less than optimizing rewards. Economies matching the same click rates and baseline quality can favor different policies. Transferring an unchanged contract can lower profit relative to full disclosure without rewards. Deployment
therefore requires separate measurements of demand for verified quality, production responses to payments, and audit accuracy.
}%


\maketitle


\section{Introduction}\label{sec:intro}
Consider a local-news platform commissioning explainers on New York City’s \emph{City of Yes for Housing Opportunity}, a zoning reform adopted in December 2024.\footnote{See \url{https://zoningresolution.planning.nyc.gov/recently-adopted/city-yes-housing-opportunity-n-240290-zry} from New York City Zoning Resolution.} An editor commissions a factual dossier before assigning an article to emphasize
housing supply or neighborhood adjustment. Both assignments use the same evidence
standard: documented sources, reproducible calculations where relevant, and
corroboration of material claims. Comparable assignments arise in coverage of Manhattan’s Congestion Relief Zone---highlighting congestion benefits or travel costs\footnote{See the Metropolitan Transportation Authority's \href{https://www.mta.info/fares-tolls/tolls/congestion-relief-zone}{Congestion Relief Zone tolls}.}---and Britain’s Clean Power 2030 pathways---highlighting decarbonization or delivery and reliability.\footnote{See \url{https://www.neso.energy/publications/clean-power-2030} from National Energy System Operator.} In each case, the platform must choose how much of the assigned perspective to reveal before a reader opens the article and how to pay for additional evidence work.

Existing platforms illustrate elements of this arrangement: NewsBreak shares revenue with publisher partners, YouTube shares advertising revenue with eligible creators, and Ground News separately reports publication-level bias and factuality ratings \endnote{See \url{https://support.newsbreak.com/publisher-faq} from NewsBreak, \url{https://support.google.com/youtube/answer/72902} from YouTube and \url{https://ground.news/rating-system/} from Ground News.}. We study a commissioning program with an inherited revenue share, a fixed creator cohort, and equal reserved viewing opportunities. Creators choose costly evidence investments before receiving an independently assigned editorial emphasis. A random audit applies the same evidence rubric to both perspectives, and a favorable verdict earns a bonus. All eligible content meets a basic standard for factual support and sourcing. Enhanced quality requires extra verifiable work.

The tension is that information which improves preference matching can reduce the return to that work. Sharper stance previews attract aligned viewers even to articles meeting only the basic standard. Once opposing viewers stop opening these articles, greater precision can increase viewing while narrowing the additional audience earned by enhanced quality. A bonus restores the investment incentive, but the platform pays every qualifying creator, including those who would have invested without it. We ask when a platform should finance better evidence by changing the preview, paying a bonus, or combining the two.

A constructed example illustrates this financing channel. Each article has 10,000 reserved opportunities and earns \$0.02 per view, so its potential advertising-revenue scale is \$200. Creators receive 45\% of revenue, 70\% of articles are audited, and the incremental production cost is uniform between \$0 and \$42. For demand parameters $(h,\ell,p)=(.50,.20,.40)$, full disclosure gives enhanced quality a viewing premium of .20 after audit; a preview with 75\% accuracy raises this premium to .30. To induce 60\% of creators to invest, the minimum favorable-verdict bonus is therefore \$18 under full disclosure and \$9 under the coarser preview. Expected expenditure falls from \$7.56 to \$3.78 per article. These savings hold quality fixed; the profit-maximizing preview also depends on viewing revenue and the optimal investment target.

Our central contribution is to characterize how stance information changes the cost of inducing verified quality and how an inherited revenue share shapes the optimal combination of disclosure and rewards. With uniform viewer outside options and creator costs, perfect audits, and unconstrained rewards, an optimum uses full disclosure or a cap that preserves the audited quality premium among finite common, audit-independent, stance-only experiments. The minimum bonus covers the marginal creator’s cost net of her additional viewing revenue. At low creator shares, rewards can generate a capped-disclosure regime by making a high quality target profitable, leaving fewer basic-quality items whose audiences benefit from sharper sorting. At intermediate shares, rewards can sustain investment under full disclosure and eliminate that regime. Monetary incentives can therefore reinforce or substitute for information coarsening.

We then identify conditions that change this prescription. With uniform outside options and perfect audits, an optimal audit-contingent policy fully reveals stance after a favorable verdict and when no audit occurs, concentrating useful coarsening among unfavorable verdicts. A binding cap on expected reward expenditure can favor a disclosure lottery over either pure policy. Independent revelation of stance outside the platform limits feasible coarsening. At fixed audit coverage, verification errors can direct rewards to basic-quality items. The numerical comparisons show how errors can change the preferred bonus and common binary preview. Extensions to general demand and cost distributions separate the financing mechanism from the benchmark’s distributional assumptions.

At a fixed preview, a profit-maximizing bonus that raises the high-quality share strictly increases consumer surplus and aggregate creator profit and weakly benefits every creator. Changing the preview can lower consumer surplus or creator profit even as the high-quality share rises. The ecosystem objective assigns a monetary weight to consumer surplus. We track opposing views by assigned stance, both per item and as a share of all views. Viewers update beliefs about item quality and stance before clicking, with their own stance preferences held fixed.

Finally, public news-interface evidence disciplines a conditional numerical illustration. In the central scenario, optimizing the common stance preview and reward raises platform profit by 6.97\% and the enhanced-quality share by 20.37 percentage points relative to full disclosure without rewards. Relative to full disclosure with its optimal reward, the incremental gains are 0.92\% and 0.88 percentage points. Matching the same published click rates can support different policies, including zero reward. Even at matched baseline quality, applying the central contract unchanged can lower profit relative to full disclosure without rewards. The illustration motivates measuring the viewing premium of verified quality under alternative previews, creators' response to bonus offers, and audit accuracy.

\noindent\textbf{Outline.} Section~\ref{sec:lit} discusses the related literature, and Section~\ref{sec:model} formalizes the operating protocol. Sections~\ref{sec:equilibrium} and~\ref{sec:rewards} analyze equilibrium policies without and with verified-quality rewards. Section~\ref{sec:extensions} extends the analysis to all finite common stance experiments, general costs, and general viewer outside options. Section~\ref{sec:data} presents the evidence, calibration, and fixed-contract comparisons, and Section~\ref{sec:conclusion} concludes. All proofs, calibration details, and supplemental analyses appear in the E-Companion.

\section{Related Literature}\label{sec:lit}
This paper connects research on polarized content markets, information design, and creator incentives. We examine how stance information changes the audience premium for independently verified quality and, consequently, the payment required to induce investment under an inherited revenue share. Table~\ref{tab:literature} summarizes the closest antecedents and the specific contributions relative to
each.

\noindent\textbf{Polarized consumption and social learning.}
Research on media markets shows how demand for congenial news, competition, and advertising restrictions shape slant and ideological positioning \citep{mullainathan2005market,perego2022media,bondi2025privacy}. On social platforms, curation and engagement incentives affect network formation and content quality \citep{berman2020curation,geng2022social,acemoglu2024model}. Audience selection shapes learning from reviews \citep{acemoglu2022learning} and can bias ratings when consumers conflate preference fit with quality \citep{chen2021reviews}. Selective reporting and sharing affect learning and disagreement \citep{kucukgul2022engineering,allon2021information,bowen2023learning}.

The closest content-market antecedent is \citet{Shin2024}, who show that polarization can confound quality inference from viewing histories, weaken production incentives, and alter the effects of informational interventions and popularity-based compensation. Their model includes Bayesian learning from disaggregated viewing histories. Our mechanism instead operates through a separate quality audit: a common stance cue changes the audience premium associated with a favorable verdict and hence the bonus required to induce investment, without sequential learning from other viewers’ choices. Ideological preferences and the distribution of assigned stances remain fixed.

\begin{table}[t]
\caption{Closest antecedents and distinctive contributions of this paper}
\label{tab:literature}
\small\renewcommand{\arraystretch}{1.05}
\begin{tabularx}{\linewidth}{@{}P{.20\linewidth}P{.36\linewidth}Y@{}}
\toprule
Study & Established mechanism & Distinctive contributions in this paper \\
\midrule
\citet{Shin2024}
& Polarization shapes quality inference and production; popularity-based pay
changes incentives.
& A separate audit makes stance disclosure change the bonus required to implement
a quality target. \\
\addlinespace
\citet{qian2024digital}
& Recommendations and revenue-sharing arrangements affect preference matching
and creator investment.
& Common previews influence the quality premium within reserved opportunities,
jointly with a verified bonus under an inherited share. \\
\addlinespace
\citet{shi2022design}
& Withholding quality ratings can improve seller investment and platform profit.
& Coarsening concerns stance; quality verdicts remain separately reported, and
disclosure changes the monetary cost of inducing quality. \\
\addlinespace
\citet{shin2024product}
& Reviews, manufacturer information, and vertical contracts jointly affect
product quality.
& Viewer-facing horizontal information changes quality-incentive costs within a
fixed contributor cohort. \\
\addlinespace
\citet{bimpikis2024information}
& Information affects supplier entry, exit, and pricing and can substitute for
commission subsidies.
& The inherited revenue split determines whether quality rewards create or
eliminate a capped-disclosure region. \\
\bottomrule
\end{tabularx}
\end{table}

\noindent\textbf{Information design and quality incentives.}
Information policies can strengthen quality incentives by reshaping demand.
\citet{qian2024digital} show that personalized recommendations that sacrifice
preference matching can induce creators to improve quality, while
\citet{shi2022design} show that withholding some quality ratings can increase
seller investment and platform profit. \citet{shin2024product} examine how
reviews, information sharing with manufacturers, and vertical contracts
affect quality. We study a different margin: disclosure of a horizontal
attribute to viewers, with quality verdicts reported separately and monetary
rewards optimized jointly. Because the contributor cohort and reserved
viewing opportunities are fixed, incentives operate through the audited
quality premium rather than through exposure reallocation.

Our analysis builds on the posterior-based approach to information design
\citep{KamenicaGentzkow2011}. For clinical trial enrollment,
\citet{khademi2026dosefinding} characterize an optimal disclosure rule with
revelation and pooling regions.
\citet{horner2021motivational} design dynamic ratings that motivate effort
through market compensation, while \citet{boleslavsky2021persuasion} study
persuasion when private effort changes the distribution of the underlying
state. In our setting, the audited quality premium determines the minimum
payment required to implement an investment target.

\noindent\textbf{Creator contracts and platform operations.}
Information design interacts with financial incentives. Revenue sharing and
compensation schemes affect creator participation and investment
\citep{sun2013ad,jain2021compensating,bhargava2022creator,ma2025ugc}.
Revenue-sharing contracts alter responses to competition
\citep{wu2022competition}, while advertising opportunities affect content
differentiation \citep{kerkhof2024advertising}. Endogenous entry creates
trade-offs between quality and variety
\citep{zou2026qualityvariety}, and quality-contingent payments provide an
operations precedent for inducing supplier investment
\citep{ayvaz2021quality}. Contract menus can screen a retailer's private
store-brand cost \citep{cao2023storebrand}, and payments to buyers can elicit
reviews that shape future demand \citep{yang2022onlinereviews}.

Platform information policies can shape entry and pricing
\citep{bimpikis2023strategic}, sustain credible communication through coarser
demand forecasts \citep{avinadav2025information}, and complement promotion
policies in influencing seller prices \citep{gur2023information}. Aggregating
quality ratings can also change equilibrium pricing \citep{yu2025qualityratings}.
Most closely, \citet{bimpikis2024information} show that information provision
affects supplier entry, exit, and pricing and can substitute for commission
subsidies. We instead study quality investment within an existing contributor
cohort under an inherited revenue share. We characterize the minimum cost of
implementing quality and the interaction between stance disclosure and
quality-contingent payments. Under the benchmark assumptions, rewards can
create or eliminate a capped-disclosure regime, depending on the revenue
share and production costs. The revenue split therefore determines when
financial incentives reinforce or substitute for information coarsening.

\noindent\textbf{Verification and evidence.}
Verification creates new incentive considerations. Certification design
affects effort and voluntary disclosure
\citep{hui2023high,asseyer2024certification}, while verification timing
matters when reviews are biased \citep{guan2026quality}.
\citet{chen2026noisycertification} study how the accuracy and cost of
certification shape firms' decisions to seek certification and signal quality
through prices. Anticipated truthful revelation can increase incentives for
biased reporting
\citep{godes2026truth}. Related work studies accuracy signaling and the
engagement--misinformation trade-off \citep{candogan2020signaling}, as well
as the direct and spillover effects of reducing a group's visibility
\citep{mudambi2025fighting}. Other work examines moderation under uncertain
receiver responses \citep{kominers2024robust} and how ideologically neutral
toxicity policies can discourage non-toxic contributions from minority groups
\citep{bao2025spiral}. Taking audit coverage and accuracy as given, we study how verification errors
affect payments and preview design.

Empirical studies link partisan exposure and sharing channels to the news
users consume and circulate \citep{levy2021social,yoganarasimhan2024feeds}.
Experiments on stance labels, credibility labels, and source visibility
further inform news-choice behavior \citep{gao2018label,aslett2022news}, as
does the Gallup--Knight Foundation's NewsLens study.\footnote{See
\url{https://knightfoundation.org/wp-content/uploads/2021/05/Newslens-2020.pdf}.}
These studies inform the numerical illustration and its evidentiary limits
in Section~\ref{sec:data}. Their source-level and interface treatments do not identify creators'
evidence-production costs or the response to the proposed verified-quality bonus.
Our numerical analysis therefore pairs conditional counterfactuals with an
identification and policy-transfer analysis.

\section{Model and Operating Protocol}\label{sec:model}
\noindent\textbf{Commissioning environment.} The platform commissions one public-affairs item from each member of a fixed contributor cohort and reserves the same number of viewing opportunities for every item. It announces the topic, evidence rubric, preview rule, and quality bonus before production. A creator first decides whether to prepare an enhanced evidence dossier; an editor then assigns one of two equally likely perspectives independently of cost and investment. For a housing explainer, the common dossier might contain the zoning provisions, a reproducible capacity calculation, and corroborated implementation evidence. Either editorial assignment must use that dossier faithfully.
This sequence is appropriate when the costly evidence work is reusable across editorial perspectives. The two stances represent opposing audience preferences over emphasis; two complementary subjects, such as supply and neighborhood adjustment, need not satisfy this preference structure. The application therefore requires a pair of perspectives for which audience testing supports the assumed ranking.

Every item meets a basic publication standard of factual support and identified sources. Enhanced quality requires additional verifiable evidence under the same rubric for either stance. An unfavorable audit verdict indicates an eligible item meeting only the basic standard. The mechanism applies most directly to a bounded commissioning pilot with an established review process, rather than every item in an open feed.

The creator revenue share $\rho\in(0,1)$ is inherited. The platform can add a verified-quality bonus but cannot renegotiate the share. This restriction is substantive: with participation and output fixed, reducing the share and compensating through the bonus can preserve investment while transferring surplus to the platform. Reserved opportunities hold entry, output, and placement competition fixed. The analysis evaluates incremental policies within this program; launching it would additionally require covering review, commissioning, and placement opportunity costs. Video explainers could use the same protocol.\footnote{YouTube
supports title and thumbnail tests and pays partners who enable Watch Page
Ads 55\% of net advertising revenue on their public watch-page videos; see
\url{https://support.google.com/youtube/answer/16391400} and
\url{https://support.google.com/youtube/answer/72902}, respectively. Reserved
viewing opportunities and a verification bonus would be additional pilot
design choices.}

\noindent\textbf{Viewers, investment, and audits.} 
There are unit mass of the creator cohort and unit mass of each item's potential audience (viewers or readers). Half of the viewers have stance $+1$ and half have stance $-1$.\footnote{The symmetric population separates the effect of polarization intensity from that of the majority's size: neither side has an aggregate advantage, so any effect of stance information stems from polarization intensity itself.}
Let $T_v$ denote a randomly sampled viewer's stance and $t_v$ its realization.
An item has evidence quality $q\in\{\ell,h\}$ and assigned stance $t_c\in\{-1,+1\}$.
The basic and enhanced evidence levels are $\ell$ and $h$, with $h>\ell>0$
and $\delta_q\equiv h-\ell$.
Write $Q$ and $T_c$ for a randomly sampled item's quality and stance.
A viewer's gross utility is
\begin{equation}\label{eq:utility}
u(q,t_c;t_v)=q+p\,\mathbf{1}\{t_c=t_v\}-p\,\mathbf{1}\{t_c\neq t_v\},\quad \forall q\in\{\ell,h\}, t_c\in\{+1,-1\}, t_v\in\{+1,-1\},
\end{equation}
where $p>0$ is the \emph{polarization intensity}, measuring the value of ideological alignment. Thus, alignment
adds $p$ to utility and opposition subtracts $p$. Preferences are fixed, and equal group sizes separate alignment intensity from audience imbalance.

For each item, a viewer draws an outside option
$U^{\mathrm o}\sim\mathrm{Unif}[0,1]$, independently of item attributes and
signals. Let $u^{\mathrm o}$ be its realization and
$\hat u(s_q,s_c;t_v)$ the viewer's posterior expected utility given the
audit and stance signals defined below. Bayesian viewers consume when
$\hat u\geq u^{\mathrm o}$, with probability
$\min\{1,\hat u^+\}$, where $x^+\equiv\max\{x,0\}$.
Viewing decisions are independent across items. When $p>\ell$, a viewer
who learns that an item has basic quality and the opposing stance obtains
negative utility and does not consume. This captures selective avoidance
of counter-attitudinal content.\footnote{For example,
\citet{frimer2017liberals} find willingness to forgo earnings to avoid opposing views on same-sex marriage.}

Each creator privately observes the incremental cost $c$ of enhanced
quality; the basic production cost is normalized to zero. The random cost
$C$ has a continuous, strictly increasing CDF $F$ on $[0,\bar c]$, with
$\bar c>0$, $F(0)=0$, and $F(\bar c)=1$. Extend $F$ by zero below zero and
by one above $\bar c$, and write $c(e)=F^{-1}(e)$. If a share $e$ of creators
invests, average quality is $\bar q(e)=\ell+\delta_q e$. The assignment rule
makes $T_c$ independent of $(C,Q)$, with each stance equally likely.
Quality may depend on cost, but it is independent of assigned stance.
The benchmark uses uniform costs, so $F(c)=c/\bar c$ on its support and
$c(e)=\bar c e$.

Each item is independently selected for audit with probability
$\alpha\in(0,1]$, and every audit identifies whether the item meets the enhanced evidence standard without error.\footnote{For a finite cohort, $\alpha$ is the expected fraction of items selected for audit.}
Selection is independent of production cost, quality, stance, and cue
randomization. The public audit signal has distribution
\begin{equation}\label{eq:audit}
\Pr(S_q=q\mid Q=q)=\alpha,\qquad \Pr(S_q=\varnothing\mid Q=q)=1-\alpha, \quad \forall q\in\{\ell,h\}.
\end{equation}
Thus, $\alpha$ measures audit coverage; $\varnothing$ explicitly identifies
an unaudited item. We use the verifiability premise of the disclosure
literature \citep{grossman1981informational,milgrom1981good,dye1985disclosure};
random sampling and public reporting are operating assumptions of this
program. The platform commits to a bonus $b\geq0$ for each favorable verdict
($s_q=h$). Audit coverage and review costs are fixed. We omit review costs from profits.

Normalize monetary amounts by the number of reserved opportunities times
net advertising revenue per realized view. The creator receives revenue
share $\rho$, and the platform retains $1-\rho$. Accordingly, $c$ and $b$
are normalized monetary amounts, whereas $h$, $\ell$, and $p$ are utility
parameters. Maintain $h+p\leq1$ and, with uniform outside options,
$\bar c\geq\rho\alpha\delta_q$. Under uniform costs, write
$\bar e\equiv\rho\alpha\delta_q/\bar c\in(0,1]$. The distributional
extensions state their corresponding conditions.

\noindent\textbf{Stance disclosure and its implementation.} We define common previews using finite \emph{stance experiments} and begin the
analysis with binary symmetric experiments. A stance experiment is a
conditional distribution
$\Pi(s_c\mid t_c)=\Pr(S_c=s_c\mid T_c=t_c)$ on a finite signal set
$\mathcal S_c$. The same rule applies to every item, is publicly known,
and depends only on assigned stance, independently of quality and the
audit outcome. Each item's realized cue is shown to all its potential
viewers. Cue generation has no direct cost. An experiment is symmetric
if a bijection $s_c\mapsto s_c'$ interchanges its conditional signal laws: $\Pi(s_c'\mid +1)=\Pi(s_c\mid -1)$ and $\Pi(s_c'\mid -1)=\Pi(s_c\mid +1)$. Discard signals with zero marginal probability. Equal stance priors give
\[
\Pr(S_c=s_c)\equiv\frac12[\Pi(s_c\mid +1)+\Pi(s_c\mid -1)], \quad r(s_c)\equiv \Pr(T_c=+1\mid S_c=s_c)=\Pi(s_c\mid +1)/[2\Pr(S_c=s_c)],\] Define the signal's \emph{separation} as
\begin{equation}\label{eq:ms}
m({s_c})\equiv p\,\big|2r(s_c)-1\big|\in[0,p], \quad \forall s_c\in\mathcal S_c.
\end{equation}
The expected ideological payoff is $m(s_c)$ for the viewer type favored
by the cue and $-m(s_c)$ for the other type. Both are zero when $r(s_c)=1/2$.
Let $M\equiv m(S_c)$, and let $\nu$ denote its distribution. We write
$\mathbb E_{M\sim\nu}$ for expectations over separation.

A binary symmetric experiment has signals $\mathcal S_c=\{+1,-1\}$ and accuracy $\beta\in[1/2,1]$: $\Pi(t_c\mid t_c)=\beta$ and $\Pi(-t_c\mid t_c)=1-\beta$ for each $t_c\in\{+1,-1\}$. Each cue occurs with probability $1/2$, with posteriors $r(+1)=\beta$ and
$r(-1)=1-\beta$. Hence, $M=m\equiv p(2\beta-1)$ with probability one.
Full disclosure has $\beta=1$ and $m=p$; omission has $\beta=1/2$ and $m=0$.
Within this family, greater accuracy is more informative: any lower
accuracy can be obtained by independently flipping the cue.

\noindent\textbf{Operational interpretation.}
A topic card can name the assigned emphasis, omit it, or display a calibrated cue such as \emph{Likely emphasis: housing supply (75\% probability)}. Under the public 75\%-accurate rule and equal stance priors, that statement is a truthful posterior description. Omission is a particularly simple implementation of coarsening. Under uniform demand, all experiments with separations at most $\ell$ preserve the same quality premium; the cap selects the most informative member of this class.

The interface must control other preview information in titles, thumbnails, descriptions, and attribution. Full sourcing remains available after opening the item. Recognizable authors or external information can defeat the intended coarsening, motivating the outside-revelation extension. The common-preview benchmark applies when a single stance cue is fixed before review and served unchanged with every audit outcome, or when an editorial rule requires the same cue rule across outcomes. When the interface permits it, the platform can use the displayed audit outcome to select among cached cards (Section~\ref{sec:audit-contingent}).

\noindent\textbf{Viewing and payoffs.}
The platform jointly chooses the policy $(\Pi,b)$ to maximize expected
profit. Fix a common experiment and an anticipated high-quality share $e$.
The independence assumptions and the belief convention below imply that
posterior quality depends only on $S_q$, and posterior stance only on $S_c$.
Thus, $y(s_q)\equiv\mathbb E[Q\mid S_q=s_q]$ satisfies $y(q)=q$ after a
verdict and $y(\varnothing)=\bar q(e)$ when $\alpha<1$. The two equally
sized viewer groups have expected utilities $y\pm m(s_c)$. Because
$y+m(s_c)\leq h+p\leq1$, average viewing is
\begin{equation}\label{eq:d}
d(y,m)\equiv\tfrac12(y+m)+\tfrac12(y-m)^+=y+\tfrac12(m-y)^+.
\end{equation}
For a binary symmetric experiment, $m$ is constant and this rate applies
under either assigned stance. Averaging over audit outcomes gives
\begin{equation}\label{eq:V}
v(e,m)\equiv\alpha e\,d(h,m)+\alpha(1-e)\,d(\ell,m)+(1-\alpha)\,d(\bar q(e),m).
\end{equation}
For a general common experiment, expected normalized viewing is
$v(e,\nu)\equiv\mathbb E_{M\sim\nu}[v(e,M)]$. Platform profit per item is
$\pi_p(e,\nu,b)=(1-\rho)v(e,\nu)-\alpha be$,
where $\alpha be$ is expected reward expenditure. 

A creator with cost $c$ chooses quality before learning the assigned stance
and takes aggregate investment $e$ as given. Her expected profit is
$\rho\,\mathbb E_{M\sim\nu}\!\left[\alpha d(q,M)+(1-\alpha)d(\bar q(e),M)\right]
+\mathbf{1}\{q=h\}(\alpha b-c)$. Consequently, investing changes her payoff by
$\rho\alpha\,\mathbb E_{M\sim\nu}[d(h,M)-d(\ell,M)]+\alpha b-c.$
This expression isolates the financing mechanism: the stance experiment
changes the audited audience premium, and the bonus supplements the
creator's share of that premium.

If the lowest-cost share $e$ invests, aggregate investment cost is $K(e)\equiv\int_0^e F^{-1}(x)\,dx$, which equals $\bar ce^2/2$ under uniform costs. Aggregate creator profit is
$\pi_c(e,\nu,b)=\rho v(e,\nu)+\alpha be-K(e)$.

The \emph{without-rewards} benchmark sets $b=0$; subscript~0 denotes its
outcomes. Table~\ref{tab:notation} summarizes the notation, and
Table~\ref{tab:operational-map} maps the primitives to the housing program.
Uppercase letters denote random variables and lowercase letters their
realizations, parameters, and functions.

\begin{figure}[!htb]
\vspace{-0.1in}
\centering
\includegraphics[width=0.96\textwidth]{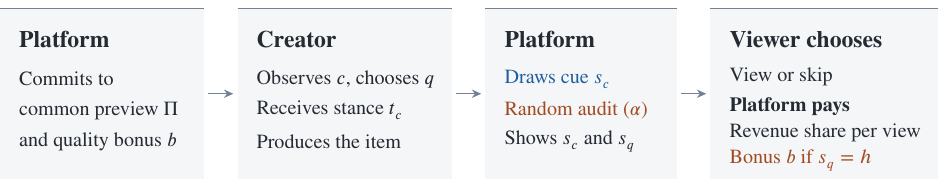}
\caption{Commissioning protocol: The platform commits to the preview rule and bonus before creators decide whether to invest. Stance is assigned independently after investment. Viewers see the stance cue and audit outcome before viewing.}\label{fig:commissioning-protocol}
\vspace{-0.1in}
\end{figure}

\noindent\textbf{Timing and equilibrium.} 
Figure~\ref{fig:commissioning-protocol} summarizes the timeline of game. The platform
announces $(\Pi,b)$; creators choose quality based on their private costs;
editors assign stances; cues and audit outcomes are generated and disclosed;
viewers choose whether to consume; and revenues and bonuses are paid.
We study perfect Bayesian equilibria with the following belief consistency condition. At every signal pair feasible under at least one quality, beliefs are limits of Bayesian posteriors under vanishing full-support perturbations of quality choices, holding the information rules fixed. Thus an unexpected feasible unfavorable verdict still reveals basic quality when all creators are expected to invest. An indifferent creator invests, and an indifferent viewer consumes. A nonatomic creator's deviation leaves the aggregate prior unchanged.

We solve the post-announcement \emph{continuation game} by backward induction. Uniqueness concerns feasible histories, up to null sets of indifferent types. In the \emph{Blackwell order}, $\Pi$ is at least as informative as $\Pi'$ if a stance-independent randomized transformation of its signal reproduces $\Pi'$. Among profit maximizers, we first select the largest enhanced-quality share and then an experiment that Blackwell-dominates every remaining experiment, when one exists.

This framework studies how a platform should jointly choose stance disclosure and verified-quality payments to finance evidence production under an inherited revenue share. The central trade-off is that sharper disclosure may increase viewing while reducing the audited-audience premium for higher quality: a policy that improves preference matching may also increase the payment needed to induce investment. We characterize this trade-off through the minimum cost of implementing a quality target and identify when rewards create or eliminate capped disclosure as the revenue share varies. The baseline isolates this mechanism using binary symmetric previews, uniform creator costs and viewer outside options, and error-free audits of randomly selected items. Sections~\ref{sec:general}, \ref{sec:hazard}, and \ref{sec:outside} extend the analysis to finite common experiments, nonuniform costs, and nonuniform outside options, respectively. Section~\ref{sec:audit-contingent} allows previews to depend on the audit outcome. The E-Companion studies outside stance information, reward budgets, and verification errors. These results distinguish the financing mechanism from policy prescriptions tied to particular informational, distributional, or operational assumptions.

\section{Disclosure Without Verified-Quality Rewards}\label{sec:equilibrium}

\subsection{Demand and Quality Investment}\label{sec:demand}
Unless stated otherwise, costs and outside options are uniform and previews are binary symmetric. The audited viewing premium is
\begin{equation}\label{eq:Gamma}
\gamma_q(m)\equiv d(h,m)-d(\ell,m)=\delta_q-\tfrac12\big[(m-\ell)^+-(m-h)^+\big]=
\begin{cases}
\delta_q, & m\le \ell,\\
\delta_q-\frac12(m-\ell), & \ell<m<h,\\
\frac12\delta_q, & m\ge h.
\end{cases}
\end{equation}

\begin{lemma}[Quality Investment]\label{lem:demand}
Under uniform costs, a binary symmetric experiment with accuracy $\beta$ and no reward has a unique continuation equilibrium. A creator invests in high quality if and only if $c\le c_0(m)\equiv\rho\alpha\gamma_q(m)$, with $\gamma_q(m)$ given by \eqref{eq:Gamma}. The equilibrium high-quality share is $e_0(m)\equiv c_0(m)/\bar c=\bar e\,\gamma_q(m)/\delta_q$.
\end{lemma}

\begin{figure}[!htb]
    \caption{Viewing and Quality Investment Without Rewards}\label{fig:viewing-investment}
    {\centering\includegraphics[width=0.95\textwidth]{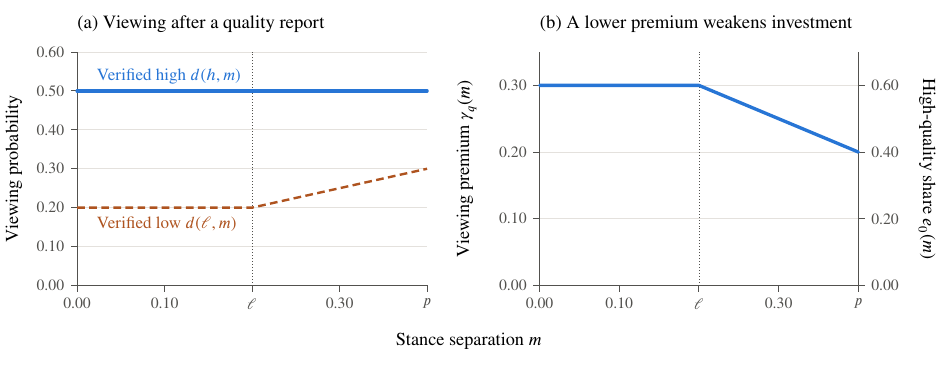}\par}
    \vspace{4pt}
    {\FigureNoteStyle\noindent\NOTE{\FigureNoteName}$(h,\ell,p,\alpha,\rho,\bar c)=(0.50,0.20,0.40,0.70,0.80,0.28)$. In (b), one curve gives $\gamma_q(m)$ and $e_0(m)=2\gamma_q(m)$.\par}
\end{figure}

For $m\le y$, the two groups' viewing responses offset. Opposing viewing reaches zero at $m=y$. In the \emph{avoidance region} ($m>y$), sharper cues add only matching views. Figure~\ref{fig:viewing-investment}(a) shows rising verified low-quality viewing for $m>\ell$ and flat verified high-quality viewing. The narrower audited premium lowers investment in panel~(b). A pilot can vary cue precision on the same audited items and track views per eligible impression by verdict and cue alignment.

\FloatBarrier

\subsection{Optimal Stance Disclosure}\label{sec:disclosure}
Equations~\eqref{eq:d} and~\eqref{eq:V} decompose total viewing into average quality $\bar q(e)$ and the additional views from sorting when viewers with an opposing cue avoid an item. Without rewards, the platform earns ${\pi_{p,0}(m)\equiv(1-\rho)v_0(m)}$, where $v_0(m)\equiv v(e_0(m),m)$. We call the use of an experiment less informative than full disclosure \emph{coarsening}.\footnote{Coarsening is a form of strategic ambiguity, that is, deliberately imprecise communication \citep[e.g.,][]{alesina1990politics,bernheim1998incomplete,aragones2000strategic}. It is not ambiguity in the decision-theoretic sense: viewers know the experiment and update by Bayes' rule.}
To define the switching threshold, we evaluate the formulas for $e_0(m)$ and $v_0(m)$ for all $m\ge0$. Feasible separations satisfy $0\le m\le p$.

\begin{theorem}[Disclosure Regimes Without Rewards]\label{thm:regimes}
Under uniform costs, consider binary symmetric experiments without rewards.
\begin{enumerate}
\item[(i)] If $p\le\ell$, all experiments yield the same profit and share $\bar e$, and the platform selects full disclosure.
\item[(ii)] If $\bar c\ge(1+\alpha)\rho\delta_q$, the platform chooses full disclosure for every $p$.
\item[(iii)] If $\bar c<(1+\alpha)\rho\delta_q$, there is a unique threshold $p_0^*>\ell$, given in \eqref{eq:pstar} in Appendix~\ref{app:proof}, such that the optimal experiments are those with $m\le \ell$, all of which induce $\bar e$, if $\ell<p<p_0^*$; full disclosure alone, which induces $e_0(p)<\bar e$, if $p>p_0^*$; and those of both kinds if $p=p_0^*$. The platform thus chooses the cap $\beta_c\equiv\frac12(1+\ell/p)$, which sets $m=\ell$, if $\ell<p\le p_0^*$, and full disclosure if $p>p_0^*$.
\end{enumerate}
\end{theorem}

\begin{figure}[!htb]
    \caption{Equilibrium Stance Disclosure and High-Quality Share}\label{fig:eq}
    {\centering\includegraphics[width=0.95\textwidth]{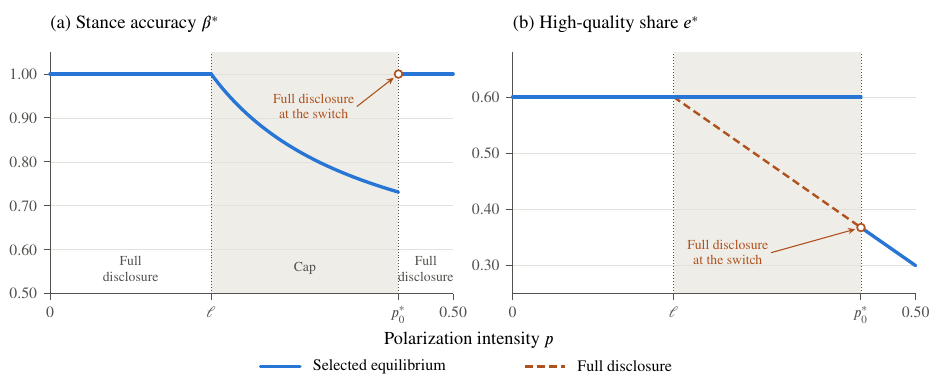}\par}
    \vspace{4pt}
    {\FigureNoteStyle\noindent\NOTE{\FigureNoteName}Uniform costs with $(h,\ell,\alpha,\rho,\bar c)=(0.50,0.20,0.70,0.80,0.28)$ give $\bar e=0.60$. Shading marks the capped regime through $p_0^*\approx0.43$. Open circles show full disclosure at the switch. The dashed curve in (b) gives $e_0(p)$.\par}
\end{figure}

Figure~\ref{fig:eq} shows the disclosure regimes when $\bar c<(1+\alpha)\rho\delta_q$. At low polarization, even full disclosure triggers no avoidance. At intermediate polarization, the cap protects investment, raising the high-quality share by $\bar e-e_0(p)=\bar e\min\{p-\ell,\delta_q\}/(2\delta_q)$ relative to full disclosure. Coarser experiments match its profit and quality. Full disclosure also matches its profit at the switch but induces less investment, so the selection rule picks the cap as the most informative of the profit maximizers that induce the highest quality share. Beyond the switch, sorting gains dominate. This regime arises only if $p_0^*<1-h$. A higher audit probability $\alpha$ raises $\bar e$ and the upper cost threshold $(1+\alpha)\rho\delta_q$ for capped disclosure. The cap's accuracy $\beta_c$ is unchanged. For $\bar c\ge(1+\alpha)\rho\delta_q$, investment responds too weakly for the cap to outperform full disclosure.

\subsection{Viewer Choice, Creator Rents, and Ecosystem Surplus}\label{sec:welfare}
Because beliefs are consistent, a viewer's posterior expected utility $\hat u$ is her expected utility from viewing. She views if and only if $\hat u\ge u^{\mathrm o}$; since $\hat u\le1$, her expected surplus over the outside option is $\mathbb{E}[(\hat u-U^{\mathrm o})^+]=(\hat u^+)^2/2$, which differs from her viewing probability $\hat u^+$. Averaging over the two viewer types in Section~\ref{sec:model}, the surplus from an item with posterior mean quality $y$ is
\begin{equation}\label{eq:psi}
\psi(y,m)\equiv\tfrac14\big[(y+m)^2+((y-m)^+)^2\big],
\end{equation}
so consumer surplus per item is
\begin{equation}\label{eq:C}
w_v(e,m)\equiv\alpha e\,\psi(h,m)+\alpha(1-e)\,\psi(\ell,m)+(1-\alpha)\,\psi(\bar q(e),m).
\end{equation}
The investing creators have the lowest costs by Lemma~\ref{lem:demand}, so their total investment cost is $K(e)$. Let $\varpi>0$ be the value of one unit of consumer surplus in the normalized monetary units of platform and creator profit. The ecosystem objective and its unit-weight benchmark are
\begin{equation}\label{eq:W}
w^{(\varpi)}(e,m)\equiv\varpi w_v(e,m)+v(e,m)-K(e),\qquad
w(e,m)\equiv w^{(1)}(e,m).
\end{equation}
We report unit-weight ecosystem surplus $w$ unless stated otherwise. Click rates leave $\varpi$ unidentified. A social-welfare interpretation requires advertising receipts to equal net advertising value and omitted political, privacy, and misinformation externalities to be zero. Appendix~\ref{app:welfare-weight} varies the conversion weight.

\begin{proposition}[Information Value and Stakeholder Disagreement]\label{prop:welfare}
Under uniform costs, consider binary symmetric experiments without rewards, and let $w_{v,0}(m)\equiv w_v(e_0(m),m)$, $w_0(m)\equiv w(e_0(m),m)$, and $\pi_{c,0}(m)\equiv\rho v_0(m)-K(e_0(m))$, the aggregate creator profit.
\begin{enumerate}
\item[(i)] On $m\in [0,\ell]$, the high-quality share, $\pi_{p,0}$, and $\pi_{c,0}$ are constant, whereas $w_{v,0}(m)=w_{v,0}(0)+m^2/2$ and $w_0(m)=w_0(0)+m^2/2$. Hence, if $p\le \ell$, full disclosure maximizes $w_{v,0}$ and $w_0$. If $\bar c<(1+\alpha)\rho\delta_q$ and ${\ell<p<p_0^*}$, the cap maximizes $w_{v,0}$ and $w_0$ among the platform's optimal experiments, and omission (${\beta=1/2}$) yields the same profits but lowers both by $\ell^2/2$.
\item[(ii)] The algebraic extensions of $w_{v,0}$, $\pi_{c,0}$, and $w_0$ to $m\in[\ell,\infty)$ are convex. Hence, for $p>\ell$, each attains its maximum over $m\in[0,p]$ at $m=\ell$ or $m=p$.
\item[(iii)] For ${\vartheta}\in\{w_v,\pi_c,w\}$, there is a threshold $p_{\vartheta}\ge \ell$ such that, for $p>\ell$, the cap yields a strictly higher ${\vartheta}_0$ than full disclosure if and only if $p<p_{\vartheta}$. Moreover, $p_{\vartheta}>\ell$ if and only if ${{\vartheta}_0'(\ell^+)<0}$, where ${\vartheta}_0'(\ell^+)$, the right derivative of ${\vartheta}_0$ at $m=\ell$, is given in \eqref{eq:derivs} in Appendix~\ref{app:proof}.
\item[(iv)] If $\bar c<(1+\alpha)\rho\delta_q$, then $p_{\pi_c}<p_0^*$.
\end{enumerate}
\end{proposition}

For $m\le\ell$, a sharper preview widens the difference in expected utility across signals without changing total viewing. Convexity of viewer surplus in expected utility gives the gain over omission in part~(i).
For $\ell<m<h$, more information has two opposing effects on viewers: it improves matching, but it erodes the return to quality and hence the high-quality share. At $m=\ell$, the first effect raises consumer surplus at rate $\ell$, and the second lowers it at rate $\bar e[\frac14\alpha(h+\ell)+\frac12(1-\alpha)\bar q(\bar e)]$. A creator with cost $c$ earns the low-quality baseline $\rho[\alpha d(\ell,m)+(1-\alpha)d(\bar q(e),m)]$ plus the rent $(c_0(m)-c)^+$. More information lets items verified as low quality attract viewers receiving a matching signal, but it lowers both the posterior quality of unaudited items and the rent. At $m=\ell$, the first effect weakly dominates, so that $p_{\pi_c}=\ell$, if and only if $\bar c\ge\rho\delta_q$.

Parts~(ii)--(iv) and Theorem~\ref{thm:regimes} show that the platform's choice need not serve viewers, creators, or the ecosystem: the platform ignores both viewers' gain from stance information and creators' investment costs. When $\bar c<(1+\alpha)\rho\delta_q$, unit-weight ecosystem surplus is higher under full disclosure at $p_w<p\le p_0^*$ and under the cap at $p_0^*<p<p_w$. The platform selects the other preview on each interval. Because $p_{\pi_c}<p_0^*$, creators lose from the cap near the platform's switching threshold, where the platform's gain in viewing vanishes but creators still bear the cost of the additional investment.

Under the parameters of Figure~\ref{fig:eq}, $p_{w_v}=p_{\pi_c}=p_w=\ell$: the cap raises the high-quality share and lowers consumer surplus, aggregate creator profit, and unit-weight ecosystem surplus throughout the capped regime. If instead $\ell=0.10$, with the other parameters unchanged, then $\bar e=0.80$, $p_{w_v}\approx0.17$, $p_{\pi_c}\approx0.34$, $p_w\approx0.31$, and $p_0^*=0.58>1-h$, so the cap benefits all three for $p$ close to $\ell$. The signs of the consumer and ecosystem effects are thus not determined by the sign of the quality effect.

\begin{corollary}[What Is Insulated from Polarization]\label{cor:insulation}
In the capped regime ($\ell<p\le p_0^*$) of Theorem~\ref{thm:regimes}, the high-quality share, total viewing, platform profit, aggregate creator profit, consumer surplus, and ecosystem surplus are constant in $p$, whereas $\beta_c$ strictly decreases in $p$.
\end{corollary}

As polarization rises, recalibrating the cap keeps $m=\ell$. At its old accuracy, separation would exceed $\ell$ and investment would fall below $\bar e$. Under full disclosure, investment falls as $p$ rises from $\ell$ to $h$ (Figure~\ref{fig:eq}(b)).

\subsection{Stable Outcomes and Changing Exposure}\label{sec:exposure}
The high-quality share $e$ measures production. Exposure $\chi$ is the expected mass of views per item by viewers opposed to its assigned stance. These views account for a share $\chi/v$ of total viewing.

\begin{proposition}[Exposure to Opposing Content]\label{prop:exposure}
Under uniform costs, consider a binary symmetric experiment with separation $m\le \ell$ and no reward. Then the high-quality share is $\bar e$, total viewing is $\bar q(\bar e)$, consumer surplus is $w_v(\bar e,0)+\frac12m^2$, and exposure is $\chi=\tfrac12[\bar q(\bar e)-m^2/p]$. Hence consumer surplus plus $p\chi$ equals $w_v(\bar e,0)+\frac12p\bar q(\bar e)$ for every such experiment. Under the cap, with $p>\ell$, both exposure and the share of views by opposing viewers, $\chi/\bar q(\bar e)$, strictly increase in $p$.
\end{proposition}

\begin{figure}[!htb]
    \caption{Consumer Surplus, Exposure, and Quality}\label{fig:exposure-welfare}
    {\centering\includegraphics[width=0.95\textwidth]{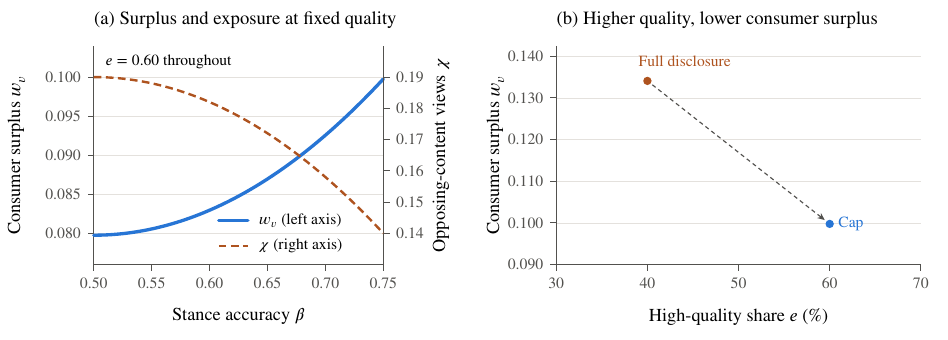}\par}
    \vspace{4pt}
    {\FigureNoteStyle\noindent\NOTE{\FigureNoteName}Figure~\ref{fig:eq}'s parameters at $p=0.40$, without rewards. In (a), $\chi$ counts opposing views per item by assigned stance.\par}
\end{figure}

At fixed $p$, moving from omission to the cap raises consumer surplus by $p$ per opposing view forgone at fixed quality and profits (Figure~\ref{fig:exposure-welfare}(a)). As $p$ rises within the no-reward capped regime, recalibration holds $m=\ell$. The viewing gap between aligned and opposing groups is $\ell$ by displayed cue and $\ell^2/p$ by assigned stance (Appendix~\ref{app:proof}). With total viewing fixed, both the mass and share of views opposing the assigned stance rise, while the cue-based measures remain constant. A pilot can record alignment by assigned stance and displayed cue separately.

\begin{corollary}[Valuing Exposure]\label{cor:exposure}
Under uniform costs, let $\bar c<(1+\alpha)\rho\delta_q$ and $\ell<p<p_0^*$, so that the platform's optimal binary symmetric experiments without rewards are those with $m\le \ell$ (Theorem~\ref{thm:regimes}(iii)). Let an evaluator choose among them to maximize $w_0(m)+\xi\chi$, where $\xi\ge0$ is the value assigned to each unit of exposure. This objective equals a constant plus $\frac12(1-\xi/p)m^2$. It is therefore maximized by the cap if $\xi<p$ and by omission if $\xi>p$; it does not vary among the platform's optimal experiments if $\xi=p$.
\end{corollary}

The exposure weight $\xi$ values each unit of $\chi$ separately from the consumer-surplus weight $\varpi$. Among these profit-maximizing previews, $w^{(\varpi)}(e_0(m),m)+\xi\chi$ varies with $m$ through $\tfrac12(\varpi-\xi/p)m^2$, so the indifference threshold is $\xi=\varpi p$ (Proposition~\ref{prop:exposure}). With a feasible minimum exposure target, the evaluator selects the most accurate eligible preview meeting it. A target strictly between the cap and omission levels binds at an intermediate accuracy.

Figure~\ref{fig:exposure-welfare}(b) compares the cap and full disclosure at a common $p$ and at their induced quality shares. Under the cap, the surplus loss from weaker matching outweighs the gain from higher quality (Proposition~\ref{prop:welfare}). A pilot can track investment using audit outcomes.

\FloatBarrier

\section{Joint Disclosure and Verified-Quality Rewards}\label{sec:rewards}
The operational decision is how to finance a quality target and then which target to choose. The same stance preview affects advertising receipts and the bonus needed to recruit the marginal investor. We first separate these effects at a common target, then optimize them jointly.

\subsection{Quality Targets and Optimal Rewards}\label{sec:target}
\begin{proposition}[Quality Implementation and Minimum Reward]\label{prop:target}
Under uniform costs, fix a binary symmetric experiment with separation $m$ and a reward $b\ge0$.
\begin{enumerate}
\item[(i)] The continuation game has a unique equilibrium, in which a creator invests in high quality if and only if $c\le c_0(m)+\alpha b$. The equilibrium high-quality share is $e=\min\{[c_0(m)+\alpha b]/\bar c,1\}$.
\item[(ii)] A target $e\in[e_0(m),1]$ is implemented at the minimum reward $\underline b(e,m)\equiv[\bar ce-c_0(m)]/\alpha$. Expected expenditure per item is $\sigma(e,m)\equiv\alpha\,\underline b(e,m)\,e=e[\bar ce-c_0(m)]$.
\item[(iii)] At the minimum reward, platform profit is $\pi_p(e,m)\equiv(1-\rho)v(e,m)-\sigma(e,m)$ for $e\in[e_0(m),1]$, with $\pi_p(e_0(m),m)=\pi_{p,0}(m)$. At a target feasible under both experiments, a less informative experiment weakly reduces $\sigma(e,m)$, and strictly if it raises $\gamma_q(m)$.
\end{enumerate}
\end{proposition}

The no-reward share is the starting point for budgeting. To reach a higher target, the platform sets the bonus so that the expected payment covers the marginal creator's cost after accounting for the extra viewing revenue. Raising the target expands the set of creators who qualify for payment and raises the bonus for those who would already meet the standard. An editor therefore needs the expected number of favorable verdicts as well as the payment per verdict.

\begin{figure}[!htb]
    \caption{Reward Expenditure and Profit by Quality Target}\label{fig:quality-target}
    {\centering\includegraphics[width=0.95\textwidth]{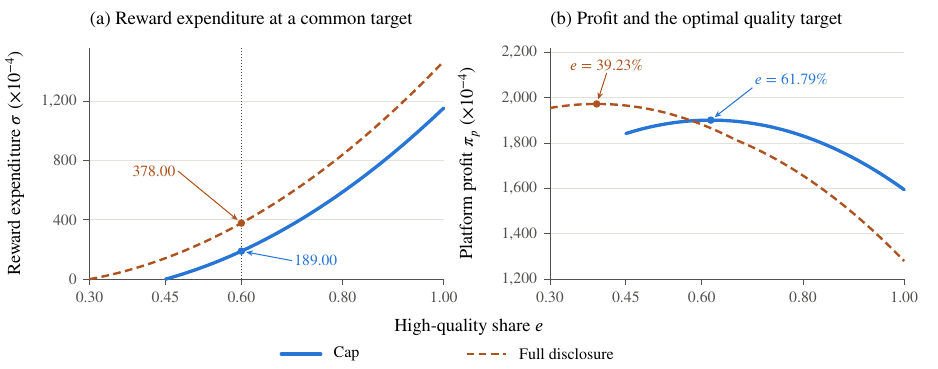}\par}
    \vspace{4pt}
    {\FigureNoteStyle\noindent\NOTE{\FigureNoteName}Parameters are $(h,\ell,p,\alpha,\rho,\bar c)=(0.50,0.20,0.40,0.70,0.45,0.21)$.\par}
\end{figure}

A preset quality target calls for comparing viewing revenue and reward expenditure at that target. At the 60\% target in Figure~\ref{fig:quality-target}(a), expected reward expenditure per item is $189.00\times10^{-4}$ under the cap and $378.00\times10^{-4}$ under full disclosure. The cap saves cash by preserving more of the viewing return to quality.

We next choose the quality target for a given stance experiment.
Because $d(y,m)=\max\{y,\frac12(y+m)\}$, total viewing \eqref{eq:V} is the larger of two functions that are affine in $e$, $v(e,m)=\max\{v^{\mathrm I}(e,m),v^{\mathrm{II}}(e,m)\}$, which are given in \eqref{eq:Vbranches} in Appendix~\ref{app:proof} and differ only in the viewing of unaudited items. Branch $\mathrm I$ applies when $\bar q(e)\ge m$, and branch $\mathrm{II}$ applies when opposing viewers avoid unaudited items. Subtracting expected reward expenditure from the viewing revenue on each branch gives $\pi_p^j(e,m)\equiv(1-\rho)v^j(e,m)-\sigma(e,m)$. Each is a strictly concave quadratic in $e$ with linear coefficient $\eta^j(m)$, given in \eqref{eq:aj} in Appendix~\ref{app:proof}. The larger branch gives $\pi_p(e,m)$.
For $a_-\le a_+$, let $[x]_{a_-}^{a_+}\equiv\min\{a_+,\max\{a_-,x\}\}$ denote the truncation of $x$ to $[a_-,a_+]$.

\begin{proposition}[Two Candidate Targets]\label{prop:two-candidates}
Under uniform costs, fix a binary symmetric experiment with separation $m$, consider rewards $b\ge0$, and let $e^j(m)\equiv[\eta^j(m)/(2\bar c)]_{e_0(m)}^1$ for $j\in\{\mathrm I,\mathrm{II}\}$. An optimal target is $e^j(m)$ for a $j$ that maximizes $\pi_p^j(e^j(m),m)$; it is implemented by the minimum reward $\underline b(e^j(m),m)$. The platform's maximized profit is $\pi_{p,\mathrm \sigma}(m)\equiv\max_{j\in\{\mathrm I,\mathrm{II}\}}\pi_p^j(e^j(m),m)$.
\begin{enumerate}
\item[(i)] If $m\le \ell$, the optimal target is $[\delta_q(1-\rho+\rho\alpha)/(2\bar c)]_{\bar e}^1$. When $\bar e<1$, it requires a strictly positive reward if and only if $\rho<1/(1+\alpha)$.
\item[(ii)] If $m\ge h$, the optimal target is $[\delta_q(1-\rho+\rho\alpha)/(4\bar c)]_{\bar e/2}^1$, which does not depend on $m$.
\end{enumerate}
\end{proposition}

When some items go unaudited and $\ell<m<h$, a larger bonus can raise $\bar q(e)$ enough for viewers receiving an opposing signal to start opening unaudited items. A pilot using only a small bonus could miss this gain. For unaudited items, tracking impressions and views by whether the cue matches the viewer's stance helps the platform measure this response.

Part~(i) shows when the revenue share and audit program already provide enough incentive for the platform to choose zero reward. At $m\ge h$, viewers avoid items with an opposing cue at every quality level. Further increases in precision add aligned views at the same rate across quality levels. Part~(ii) therefore makes the reward decision independent of those increases.

At the common 60\% target, the cap's reward savings outweigh the platform's extra viewing revenue under full disclosure. The profit ranking reverses when the platform can optimize each target. In Figure~\ref{fig:quality-target}(b), full disclosure earns more profit at its optimal target of 39.23\% than the cap does at 61.79\%. If a commissioning program sets a minimum qualifying share, the platform should optimize the target for each preview subject to that floor before comparing profits.

\FloatBarrier

\subsection{Jointly Choosing Rewards and Stance Information}\label{sec:joint}
Define the cost threshold
\begin{equation}\label{eq:cR}
\hat c_\sigma\equiv
\begin{cases}
(1+\alpha)\rho\delta_q, & \rho\ge1/(1+\alpha),\\[3pt]
\dfrac{\delta_q(1-\rho+\rho\alpha)}{2(1-\rho)}, & \rho<1/(1+\alpha).
\end{cases}
\end{equation}

\begin{theorem}[Optimal Rewards and Stance Information]\label{thm:joint}
Under uniform costs, consider binary symmetric experiments and rewards $b\ge0$.
\begin{enumerate}
\item[(i)] For $p\le\ell$, full disclosure attains the maximum profit $\pi_{p,\mathrm \sigma}(\ell)$. For $p>\ell$, the maximum is $\max\{\pi_{p,\mathrm \sigma}(\ell),\pi_{p,\mathrm \sigma}(p)\}$, attained by the cap or full disclosure with its optimal reward from Proposition~\ref{prop:two-candidates}.
\item[(ii)] The algebraic extension of $\pi_{p,\mathrm \sigma}$ is constant on $[0,\ell]$, convex on $[\ell,\infty)$, and affine on $[h,\infty)$ with slope $\frac12(1-\rho)$.
\item[(iii)] If $\bar c\ge\hat c_\sigma$, then $\pi_{p,\mathrm \sigma}(p)>\pi_{p,\mathrm \sigma}(\ell)$ for every $p>\ell$. If $\bar c<\hat c_\sigma$, there is a unique threshold $p_\sigma^*>\ell$ such that $\pi_{p,\mathrm \sigma}(p)<\pi_{p,\mathrm \sigma}(\ell)$ if $\ell<p<p_\sigma^*$ and $\pi_{p,\mathrm \sigma}(p)>\pi_{p,\mathrm \sigma}(\ell)$ if $p>p_\sigma^*$.
\end{enumerate}
Under the selection rule, the platform chooses full disclosure if $p\le \ell$ or $\pi_{p,\mathrm \sigma}(p)>\pi_{p,\mathrm \sigma}(\ell)$, and the cap if $\pi_{p,\mathrm \sigma}(\ell)>\pi_{p,\mathrm \sigma}(p)$, each with its largest optimal target in Proposition~\ref{prop:two-candidates}. If $\pi_{p,\mathrm \sigma}(\ell)=\pi_{p,\mathrm \sigma}(p)$ and $p>\ell$, it chooses full disclosure when both policies have optimal target $1$ and the cap otherwise.
\end{theorem}

\begin{figure}[!htb]
    \caption{Equilibrium Stance Disclosure, Rewards, and High-Quality Share}\label{fig:eq-rewards}
    {\centering\includegraphics[width=0.95\textwidth]{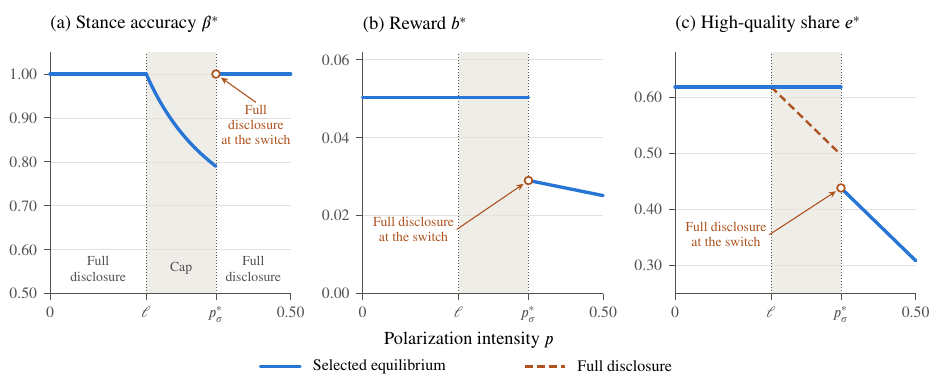}\par}
    \vspace{4pt}
    {\FigureNoteStyle\noindent\NOTE{\FigureNoteName}Costs are uniform, with $(h,\ell,\alpha,\rho,\bar c)=(0.50,0.20,0.70,0.45,0.21)$. Shading marks the capped regime through $p_\sigma^*\approx3448.95\times10^{-4}$. Open circles show rewarded full disclosure at the switch. The dashed curve in (c) shows its high-quality share, which jumps at a lower $p$.\par}
\end{figure}

Convexity of $\pi_{p,\mathrm \sigma}$ above $\ell$ reduces the comparison to the cap and full disclosure. At $p=p_\sigma^*$, the cap's higher quality target determines the choice unless both policies induce full investment. The selection rule then picks full disclosure for its greater informativeness. The cap can arise only if $h+\ell<1$, and the high-polarization regime only if $p_\sigma^*<1-h$.
In Figure~\ref{fig:eq-rewards}, the reward and high-quality share stay constant until the switch to full disclosure. As $p$ crosses the switch, the reward falls from approximately $503.57\times10^{-4}$ to $290.56\times10^{-4}$, and the high-quality share from $61.79\%$ to $43.82\%$.

If $\rho\ge1/(1+\alpha)$, the cap requires no reward (Proposition~\ref{prop:two-candidates}(i)), and $\hat c_\sigma$ equals the threshold $(1+\alpha)\rho\delta_q$ of Theorem~\ref{thm:regimes}. If $\rho<1/(1+\alpha)$, the platform pays a positive reward at separations slightly above $\ell$. Raising $m$ above $\ell$ then adds sorting revenue at rate $\frac12(1-\rho)\alpha(1-e)$, from items verified as low quality, but it lowers the return to quality, so that keeping the target $e$ requires additional reward payments at rate $\frac12\rho\alpha e$. The cap is therefore preferred just above $\ell$ if and only if its target $e^{\mathrm I}(\ell)$ exceeds $1-\rho$, which is equivalent to $\bar c<\hat c_\sigma$.

\begin{corollary}[When Rewards Replace or Reinforce Coarsening]\label{cor:replace}
Consider binary symmetric experiments under uniform costs, and let $h+\ell<1$.
\begin{enumerate}
\item[(i)] If $\rho<1/2$, then $\hat c_\sigma>(1+\alpha)\rho\delta_q$. If $(1+\alpha)\rho\delta_q\le\bar c<\hat c_\sigma$, the platform chooses full disclosure for every $p$ without rewards, whereas with rewards it chooses the cap for every $p\in(\ell,p_\sigma^*)$ with $p\le1-h$.
\item[(ii)] If $1/2<\rho<1/(1+\alpha)$, then $\hat c_\sigma<(1+\alpha)\rho\delta_q$. If $\hat c_\sigma\le\bar c<(1+\alpha)\rho\delta_q$, the platform always selects full disclosure with rewards and selects the cap without rewards for $p\in(\ell,p_0^*]$ with $p\le1-h$.
\item[(iii)] If $\rho\ge1/(1+\alpha)$, then $\hat c_\sigma=(1+\alpha)\rho\delta_q$, and $p_\sigma^*\le p_0^*$ whenever $\bar c<\hat c_\sigma$.
\end{enumerate}
\end{corollary}

\begin{figure}[!htb]
    \caption{How Rewards Change the Capped Disclosure Regime}\label{fig:reward-thresholds}
    {\centering\includegraphics[width=0.95\textwidth]{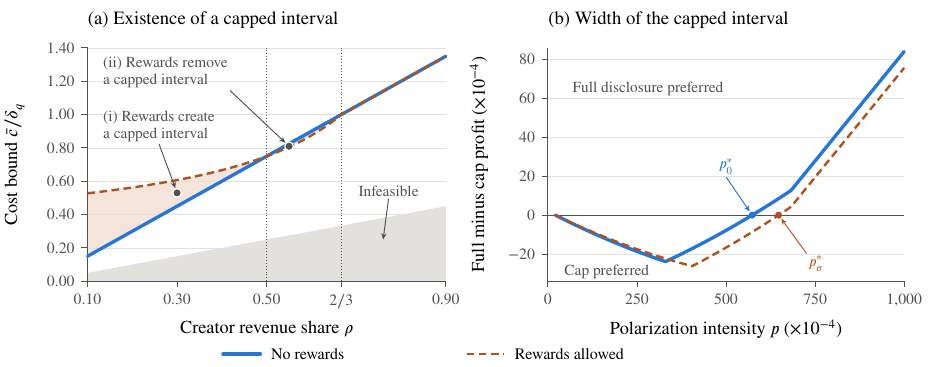}\par}
    \vspace{4pt}
    {\FigureNoteStyle\noindent\NOTE{\FigureNoteName}$\alpha=0.50$ in both panels. In (a), gray marks $\bar c<\rho\alpha\delta_q$. In (b), $\rho=0.55$ and $(h,\ell,\bar c)\approx(682.48,21.00,298.34)\times10^{-4}$.\par}
\end{figure}

This reversal is the central comparative-static contribution. When the creator share is low, the platform retains more of the return to quality and can find a high target attractive. Few basic-quality items remain to benefit from sharper sorting, whereas full disclosure raises the bonus paid on favorable verdicts; rewards can therefore create a capped regime. At intermediate shares, rewards can instead sustain quality under full disclosure and remove the capped regime. At larger shares, the cap already requires no bonus, so allowing rewards can only improve the relative appeal of full disclosure.

Figure~\ref{fig:reward-thresholds}(a) separates the regions where rewards create or remove the cap. The two marked examples use the same $h$ and $\ell$ as panel (b), with $p-\ell=.0001$. At $(\rho,\bar c/\delta_q)=(.30,.53)$, rewards replace full disclosure with the cap and raise quality from $28.28\%$ to $80.19\%$. At $(.55,.81)$, they replace the cap with full disclosure and raise quality from $33.95\%$ to $44.73\%$. The reversal concerns the existence of a capped interval. Its width can behave differently: in panel (b), rewards move the switch from $.057332$ to $.064752$ although $\rho>.50$.

\begin{corollary}[Redundant Rewards]\label{cor:redundant}
Under uniform costs, if $1-\rho\le\alpha/2$, then the zero reward is the unique optimal reward for every binary symmetric experiment. Hence $\pi_{p,\mathrm \sigma}=\pi_{p,0}$, and allowing rewards changes neither the platform's profit nor its choice of experiment.
\end{corollary}

\subsection{Stakeholder Gains from Rewards}\label{sec:stakeholders}
When creators already receive a large share of revenue relative to the audit probability, a reward cannot pay for itself: the platform keeps too small a share of the viewing that additional quality generates, whereas the reward is paid on every item verified as high quality, including items whose creators would invest anyway. A platform should therefore assess the incentives that revenue sharing and verified quality already provide before funding a reward.
Let $\pi_c(e,m)$ denote aggregate creator profit at the minimum reward for target $e$ under separation $m$. The reward is a transfer from the platform to creators, so $w^{(\varpi)}=\varpi w_v+\pi_p+\pi_c$ by \eqref{eq:W}. At $e=e_0(m)$, $\pi_c$ and $w$ reduce to $\pi_{c,0}(m)$ and $w_0(m)$ in Proposition~\ref{prop:welfare}.

\begin{proposition}[Rewards and Stakeholder Welfare]\label{prop:stakeholders}
Let costs be uniform, fix a binary symmetric experiment with separation $m$, and implement each target $e\in[e_0(m),1]$ at its minimum reward.
\begin{enumerate}
\item[(i)] Consumer surplus $w_v(e,m)$ and aggregate creator profit $\pi_c(e,m)$ are strictly increasing in $e$. Each creator's profit is nondecreasing in $e$, and a creator with cost $c$ gains strictly from raising the target from $e$ to $e'>e$ if $\alpha<1$ or $c<\bar ce'$.
\item[(ii)] Relative to no reward, the platform's optimal reward weakly raises its profit and, if it raises the high-quality share, strictly raises consumer surplus, aggregate creator profit, and ecosystem surplus.
\item[(iii)] Every target that maximizes $w(\cdot,m)$ on $[e_0(m),1]$ is at least as large as every platform-optimal target, and strictly larger if the platform-optimal target is below one.
\item[(iv)] At an interior platform-optimal target $e_{p}\in(e_0(m),1)$, $w(\cdot,m)$ is differentiable with strictly positive derivative, given in \eqref{eq:W-gap} in Appendix~\ref{app:proof}.
\end{enumerate}
\end{proposition}

A reward can raise investment while holding the stance experiment and audit rule fixed. When some items go unaudited, higher investment raises their posterior mean quality $\bar q(e)$. At a common target, switching from full disclosure to the cap can lower consumer surplus. The difference in investment incentives has three components. The platform excludes viewers' marginal surplus and creators' share of additional viewing of unaudited items, and it counts extra payments to creators who would invest anyway as a cost.

\begin{proposition}[An Ecosystem-Surplus Benchmark]\label{prop:benchmark}
Under uniform costs, consider binary symmetric experiments and rewards $b\ge0$. A policy maximizes ecosystem surplus if and only if its experiment is full disclosure and it implements a target $e_w$ that maximizes $w(\cdot,p)$ on $[e_0(p),1]$; the minimum reward that implements $e_w$ is $\underline b(e_w,p)$. Moreover, $w(\cdot,p)$ is polynomial of degree at most two on each side of $e=(p-\ell)/\delta_q$, so $e_w$ is one of finitely many explicit candidates.
\end{proposition}

At a common quality target, full disclosure weakly raises consumer surplus and total viewing. The platform may still prefer the cap because it pays more to sustain the same quality under full disclosure. The ecosystem benchmark can therefore require payments that the platform would decline to fund. Full disclosure remains optimal for every positive valuation of consumer surplus under these assumptions, although the investment target can depend on that valuation (Appendix~\ref{app:welfare-weight}).

\subsection{Audit-Contingent Stance Previews}\label{sec:audit-contingent}
When the interface can select a preview after the audit outcome is known, the platform can commit before investment to a separate finite stance experiment for each outcome. With uniform outside options, perfect audits, and no reward budget, Theorem~\ref{thm:audit-contingent} in Appendix~\ref{app:audit-contingent} gives an optimum that fully reveals stance after favorable verdicts and for unaudited items. Sharper favorable previews weakly raise viewing and the return to investment. Sharper unaudited previews affect viewing alone.

After an unfavorable verdict, more viewing earns sorting revenue on basic-quality items but raises the reward needed at a fixed target. At a feasible target $e<1-\rho$, full disclosure is optimal on this branch. At $e>1-\rho$, the platform chooses the lowest viewing rate compatible with the target and a nonnegative reward. At equality, all feasible viewing rates give the same profit. If the cap would overshoot an interior target, a sharper preview implements it at zero reward.
In the constructed example (Appendix~\ref{app:preview-examples}), conditioning raises platform profit by $15.48\%$ and the high-quality share by $6.73$ percentage points, from $80.77\%$ to $87.50\%$, relative to the common-preview optimum. Both optima pay zero reward. Section~\ref{sec:counterfactuals} compares the two policy classes in the calibration.

\section{Scope and Extensions}\label{sec:extensions}
The financing identity extends beyond the binary benchmark. The optimal preview additionally depends on the feasible information class, the distribution of marginal production costs, and viewer demand curvature. These extensions identify which operating recommendations transfer.
\subsection{Finite Common Stance Experiments}\label{sec:general}
We now allow any finite cue set under the common stance-only rule. For example, a cue can name the more likely stance at one of two confidence levels, yielding four signals.
The investment incentive depends on the viewing gain from quality averaged over the separation distribution $\nu$. The creator's share of this gain, weighted by audit coverage, gives the cost cutoff without rewards. A reward $b$ raises the cutoff by $\alpha b$, so experiments with the same average gain induce the same investment at a given reward. Lemma~\ref{lem:reduction} establishes uniqueness of the continuation equilibrium. Appendix~\ref{app:proof} gives the implementation and payoff formulas.
An experiment $\Pi'$ is a \emph{garbling} of $\Pi$ if $\Pi$ is at least as informative as $\Pi'$ in the Blackwell order defined in Section~\ref{sec:model}.

\begin{theorem}[Optimal Disclosure Among Finite Common Previews]\label{thm:general}
Under uniform costs, consider all finite common stance experiments as defined in Section~\ref{sec:model}, without rewards.
\begin{enumerate}
\item[(i)] An experiment affects the high-quality share, total viewing, consumer surplus, and aggregate creator profit only through $\nu$, and every distribution with finite support in $[0,p]$ is the $\nu$ of a symmetric experiment.
\item[(ii)] If $p\le \ell$, every experiment induces the high-quality share $\bar e$ and the profit $(1-\rho)\bar q(\bar e)$.
\item[(iii)] If $p>\ell$, the platform's maximum profit is $\max\{\pi_{p,0}(\ell),\pi_{p,0}(p)\}$. If $\pi_{p,0}(\ell)>\pi_{p,0}(p)$, an experiment is optimal if and only if $1-\beta_c\le\Pr(T_c=+1\mid S_c=s_c)\le\beta_c$ for every $s_c$; every such experiment induces $\bar e$ and is a garbling of the cap. If $\pi_{p,0}(p)>\pi_{p,0}(\ell)$, an experiment is optimal if and only if each of its signals reveals the stance, that is, $\Pr(T_c=+1\mid S_c=s_c)\in\{0,1\}$ for every $s_c$. If $\pi_{p,0}(\ell)=\pi_{p,0}(p)$, the optimal experiments are those of both kinds.
\end{enumerate}
Hence the selection rule gives the choice in Theorem~\ref{thm:regimes}.
\end{theorem}

For $p>\ell$, Lemma~\ref{lem:reduction} replaces any experiment with a mix of the cap and full disclosure that preserves the viewing gain from quality and weakly raises viewing. The platform commits to the mixing probability before investment. After investment, the platform randomly assigns each item to capped or full disclosure, independently of its stance, quality, and production cost. Viewers observe the assigned rule and the resulting stance cue. With uniform costs and no rewards, profit is strictly convex in the full-disclosure probability, so the better pure policy earns more than any interior mix.
In the capped regime, the selection rule picks the cap over its garblings. The cap also maximizes consumer surplus within this set because consumer surplus increases with separation up to $\ell$, which the cap attains at every signal (Proposition~\ref{prop:welfare}(i)).

\begin{theorem}[Optimal Rewards Among Finite Common Previews]\label{thm:joint-finite}
Under uniform costs, consider all finite common stance experiments as defined in Section~\ref{sec:model} and rewards $b\ge0$.
\begin{enumerate}
\item[(i)] If $p\le \ell$, every experiment yields $\pi_p(e,\ell)$ at each feasible target $e\in[\bar e,1]$, so maximum profit is $\pi_{p,\mathrm \sigma}(\ell)$.
\item[(ii)] If $p>\ell$, the platform's maximum profit is $\max\{\pi_{p,\mathrm \sigma}(\ell),\pi_{p,\mathrm \sigma}(p)\}$, attained by the cap or by full disclosure, each with its optimal reward in Proposition~\ref{prop:two-candidates}.
\item[(iii)] If $1-\rho\le\alpha/2$, the zero reward is the unique optimal reward for every such experiment.
\end{enumerate}
The selection rule gives the choice in Theorem~\ref{thm:joint}.
\end{theorem}

For these mixes under uniform costs, profit is affine in the full-disclosure probability at a fixed feasible target. When each mix is evaluated at its own no-reward quality share, profit is strictly convex in that probability. The cap and full disclosure therefore suffice with unrestricted rewards. Corollaries~\ref{cor:replace} and~\ref{cor:redundant} extend to finite common stance experiments.
We next study how the shape of $F$ affects disclosure without rewards. With general costs, the cap sustains $e_0(\ell)=F(\rho\alpha\delta_q)$.

\subsection{General Cost Distributions}\label{sec:hazard}

\begin{theorem}[Cost Distributions and Disclosure]\label{thm:hazard}
Let $\bar c>\rho\alpha\delta_q$, and let $F$ have a density $f$ that is continuous at $c_0(\ell)=\rho\alpha\delta_q$. Consider finite common stance experiments without rewards.
\begin{enumerate}
\item[(i)] At $m=\ell$, the right derivative is $v_0'(\ell^+)=\tfrac12\alpha[1-e_0(\ell)-\rho\delta_q f(c_0(\ell))]$.
\item[(ii)] Let $h+\ell<1$. If $\rho\delta_q f(c_0(\ell))/[1-e_0(\ell)]>1$, then, for every $p\in(\ell,1-h]$ sufficiently close to $\ell$, an experiment is optimal if and only if $1-\beta_c\le\Pr(T_c=+1\mid S_c=s_c)\le\beta_c$ for every $s_c$, and the selection rule picks the cap. If $\rho\delta_q f(c_0(\ell))/[1-e_0(\ell)]<1$, then, for every such $p$, an experiment is optimal if and only if each of its signals reveals the stance, and the selection rule picks full disclosure.
\item[(iii)] Let $F$ be convex on $[\frac12\rho\alpha\delta_q,\rho\alpha\delta_q]$, as when $f$ is nondecreasing there. The algebraic extension of $v_0$ is strictly convex on $[\ell,h]$ and affine with slope $\frac12$ on $[h,\infty)$. For every $p>\ell$, the platform's maximum profit and its optimal experiments are as in Theorem~\ref{thm:general}(iii), with $e_0(\ell)$ in place of $\bar e$, and the selection rule picks the cap if $\pi_{p,0}(\ell)\ge\pi_{p,0}(p)$ and full disclosure otherwise. If $\rho\delta_q f(c_0(\ell))\le1-e_0(\ell)$, then $\pi_{p,0}(p)>\pi_{p,0}(\ell)$ for every $p>\ell$. Otherwise, there is a unique $p_0^*>\ell$ such that $\pi_{p,0}(p)<\pi_{p,0}(\ell)$ if $\ell<p<p_0^*$ and $\pi_{p,0}(p)>\pi_{p,0}(\ell)$ if $p>p_0^*$; under uniform costs, $p_0^*$ is the threshold in Theorem~\ref{thm:regimes}(iii).
\end{enumerate}
\end{theorem}

The ratio in parts (ii) and (iii) is $\rho\delta_q$ times the cost hazard rate at the cap's investment cutoff. Just above $\ell$, the gain from sorting scales with the share of creators who do not invest, while the loss from lower investment scales with the density near the cutoff. Under uniform costs, the ratio reduces to $\rho\delta_q/(\bar c-\rho\alpha\delta_q)$, giving the condition in Theorem~\ref{thm:regimes}(iii).

The endpoint result can fail when $F$ is not convex over the relevant cutoffs. Let $(h,\ell,\alpha,\rho,p)=(0.50,0.05,0.90,0.80,0.50)$, and let $F$ have density $40/9$ on $[0,0.18]$ and $5/12$ on $(0.18,0.66]$, so that $\bar c=0.66$. Then the cap and full disclosure yield the same total viewing, $v_0(\ell)=v_0(p)\approx0.44$, whereas the binary symmetric experiment with $m=0.45$ yields $v_0(0.45)\approx0.45$ (Appendix~\ref{app:proof}), so neither the cap nor full disclosure is optimal. At $m=0.45$, the cutoff $c_0(m)$ reaches $0.18$, below which the density of costs is more than ten times higher, so additional stance information would remove many more creators from the investment margin. The ratio in part (ii) equals $15/14$ in this example, so the cap is nonetheless optimal for $p$ slightly above $\ell$. A platform that evaluates coarser stance summaries therefore needs the density of creators near the investment margin, not only the average cost or the current high-quality share; because costs are private, this density must be estimated or varied in a sensitivity analysis.
The exposure and stakeholder results in Sections~\ref{sec:exposure} and~\ref{sec:stakeholders} extend to finite common experiments and general costs.

\begin{proposition}[Viewers, Creators, and Exposure Beyond the Benchmark]\label{prop:general-welfare}
Consider finite common stance experiments and general costs $F$.
\begin{enumerate}
\item[(i)] Without rewards, experiments with all separations at most $\ell$ induce the same high-quality share and total viewing. Consumer surplus rises with $\mathbb{E}_{M\sim\nu}[M^2]$, and $w_v+p\chi$ is constant across these experiments.
\item[(ii)] At a fixed experiment, the platform's optimal reward weakly raises each creator's expected profit relative to zero reward. If it raises the high-quality share, consumer surplus, aggregate creator profit, and ecosystem surplus rise strictly. At the same experiment, every target maximizing ecosystem surplus is at least as high as every platform-optimal target and strictly higher if the latter is below one.
\item[(iii)] With nonnegative rewards, a policy maximizes ecosystem surplus if and only if it fully reveals stance and implements a target maximizing $w(\cdot,p)$ on $[e_0(p),1]$.
\end{enumerate}
\end{proposition}

\subsection{General Outside-Option Distributions}\label{sec:outside}
In this subsection, the outside option $U^{\mathrm o}$ has a continuous CDF $G$ supported on $[0,1]$ and strictly increasing there, with density $g$ when it exists. All other primitives are as in Section~\ref{sec:model}, except for the cost support condition below. A viewer with posterior expected utility $\hat u\le1$ views with probability $G(\hat u^+)$ and obtains expected surplus $\int_0^{\hat u^+}G(\upsilon)\,d\upsilon$ relative to her outside option. At posterior mean quality $y$ and separation $m$, the average viewing rate is $d_G(y,m)\equiv\tfrac12[G(y+m)+G((y-m)^+)]$. Let $\psi_G(y,m)$ be the corresponding average surplus over the two equally sized viewer groups.
The quality premium, or viewing gain from quality, is $\gamma_{q,G}(m)\equiv d_G(h,m)-d_G(\ell,m)$, with minimum and maximum $\underline\gamma_{q,G}$ and $\bar\gamma_{q,G}$ on $[0,p]$. For an experiment with separation distribution $\nu$, its average is $\gamma_{q,G}(\nu)\equiv\mathbb{E}_{M\sim\nu}[\gamma_{q,G}(M)]$. We use a subscript $G$ for viewing and surplus computed with $d_G$ and $\psi_G$, and for investment and payoffs based on these quantities (Appendix~\ref{app:proof}). We retain $h+p\le1$ and replace the bound on $\bar c$ in $\bar c\ge\rho\alpha(h-\ell)$ with $\bar c\ge\rho\alpha\bar\gamma_{q,G}$. Under uniform outside options, $G(u^{\mathrm o})=u^{\mathrm o}$ and $\bar\gamma_{q,G}=\delta_q$. Under nonlinear demand, $\bar\gamma_{q,G}$ can lie on either side of $\delta_q$.

Lemma~\ref{lem:outside-demand} gives the unique continuation equilibrium and the minimum reward for each feasible target under $G$.
At a fixed share $e\in[0,1]$ and average viewing gain $z\in[\underline\gamma_{q,G},\bar\gamma_{q,G}]$, define the \emph{viewing frontier} $\bar v_G(e,z)$ as the maximum of $v_G(e,\nu)$ over finite common stance experiments with $\gamma_{q,G}(\nu)=z$. It is the height at $z$ of the upper boundary of the convex hull of the points $(\gamma_{q,G}(m),v_G(e,m))$ for $m\in[0,p]$.

\begin{theorem}[Two Separations Suffice]\label{thm:two-separations}
Consider finite common stance experiments and rewards $b\ge0$.
\begin{enumerate}
\item[(i)] For each $(e,z)$ as defined above, $\bar v_G(e,z)$ is attained by a distribution of at most two separations, implementable by a symmetric experiment with at most four signals.
\item[(ii)] The platform's maximum profit is the maximum of
\begin{equation}\label{eq:outside-envelope}
(1-\rho)\bar v_G(e,z)-e[F^{-1}(e)-\rho\alpha z]
\end{equation}
over $z\in[\underline\gamma_{q,G},\bar\gamma_{q,G}]$ and $e\in[F(\rho\alpha z),1]$, and this maximum is attained. At any maximizing pair $(e^*,z^*)$, the experiment in part (i) with reward $[F^{-1}(e^*)-\rho\alpha z^*]/\alpha$ is optimal.
\item[(iii)] Let $p>\ell$. For $t\in[0,1]$, let $\nu_t$ be the distribution that assigns probability $t$ to separation $p$ and $1-t$ to $\ell$. Under uniform outside options, $\bar v_G(e,z)$ is attained by $\nu_t$ with $t=[\delta_q-z]/[\delta_q-\gamma_q(p)]$.
\end{enumerate}
\end{theorem}

\begin{figure}[!htb]
    \caption{Demand Curvature and the Viewing Frontier}\label{fig:premium-curvature}
    {\centering\includegraphics[width=0.95\textwidth]{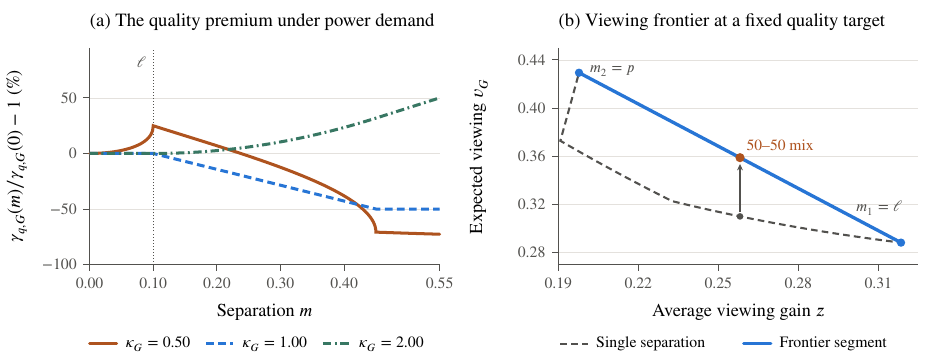}\par}
    \vspace{4pt}
    {\FigureNoteStyle\noindent\NOTE{\FigureNoteName}$(h,\ell,p)=(0.45,0.10,0.55)$. In (a), $G(u^{\mathrm o})=(u^{\mathrm o})^{\kappa_G}$. In (b), $G(u^{\mathrm o})=0.80u^{\mathrm o}+0.20(u^{\mathrm o})^2$, $(\alpha,e)=(0.50,0.65)$, and the mix assigns equal weight to $m_1=\ell$ and $m_2=p$.\par}
\end{figure}

At fixed quality target $e$ and average viewing gain from quality $z$, the frontier gives the most viewing at the common minimum reward expenditure. In the example with nonuniform outside options in Figure~\ref{fig:premium-curvature}(b), the 50--50 mix yields more viewing than the single separation at the same $z$. Under uniform outside options, if $p\le\ell$, all separations give the same viewing and quality premium.

\begin{theorem}[Demand Curvature and Full Disclosure]\label{thm:curvature}
Consider finite common stance experiments with $b\ge0$.
\begin{enumerate}
\item[(i)] Suppose $d_G(y,p)\ge d_G(y,m)$ and $\gamma_{q,G}(p)\ge\gamma_{q,G}(m)$ for every $y\in[\ell,h]$ and $m\in[0,p]$. Replacing any policy $(\nu,b)$ with full disclosure and reward $\tilde b=\max\{0,b-\rho[\gamma_{q,G}(p)-\gamma_{q,G}(\nu)]\}$ weakly raises the high-quality share and platform profit and weakly lowers expected reward expenditure. If the viewing inequality is strict for all $y\in[\ell,h]$ and $m<p$, profit rises strictly when any original signal has separation below $p$. Every optimum then reveals stance. The rule selects full disclosure at its highest optimal target.
\item[(ii)] The conditions in part (i) hold if $g$ is nondecreasing and convex on $[0,h+p]$ with $g(0)=0$. The viewing inequality is strict for $m<p$ if $g$ is also strictly increasing there.
\item[(iii)] Let $G(u^{\mathrm o})=(u^{\mathrm o})^{\kappa_G}$ with $\kappa_G>0$. If $\kappa_G\ge2$, the strict conditions in part (i) hold, and every optimum reveals stance with or without rewards. If $0<\kappa_G<1$, $\gamma_{q,G}$ strictly increases on $[0,\min\{\ell,p\}]$ and, if $p>\ell$, strictly decreases on $[\ell,p]$. Also, $d_G(y,\cdot)$ strictly decreases on $[0,\min\{y,p\}]$ for every $y\in[\ell,h]$.
\end{enumerate}
\end{theorem}

Under Theorem~\ref{thm:curvature}(i), at a target feasible under both experiments, full disclosure saves $\rho[\gamma_{q,G}(p)-\gamma_{q,G}(\nu)]$ per favorable verdict. Demand curvature thus governs the reward savings in Proposition~\ref{prop:target}(iii).
Figure~\ref{fig:premium-curvature}(a) shows the percentage change in the viewing gain from quality relative to its value at $m=0$ for each outside-option distribution. When separation crosses $\ell$, opposing viewers with low outside options begin to avoid items verified as low quality. With a continuous density and a finite positive right limit at zero, this lowers the slope of the viewing gain from quality and raises the slope of total viewing at a fixed positive quality share below one. The slope changes vanish if that limit is zero (Lemma~\ref{lem:outside-demand}). Proposition~\ref{prop:outside-boundary} gives the change in slope when creators adjust their investment. For $1<\kappa_G<2$, the gain first falls and then rises if the feasible range reaches its turning point (Lemma~\ref{lem:power-demand}).

\begin{proposition}[Stakeholders and Ecosystem Surplus Under General Demand]\label{prop:general-demand-welfare}
Consider finite common stance experiments, general costs $F$, and rewards $b\ge0$.
\begin{enumerate}
\item[(i)] Fix an experiment with distribution $\nu$. The platform's optimal reward weakly raises every creator's expected profit relative to zero reward. If it raises the high-quality share, consumer surplus, aggregate creator profit, and ecosystem surplus rise strictly. Every target that maximizes ecosystem surplus is at least as high as every platform-optimal target. The comparison is strict if the platform-optimal target is below one and either $G$ has a continuous density on $(0,1]$ or that target equals $e_{0,G}(\nu)$.
\item[(ii)] Suppose $d_G(y,p)\ge d_G(y,m)$ for all $y\in[\ell,h]$ and $m\in[0,p]$, as when $G$ is convex on $[0,h+p]$. A policy maximizes ecosystem surplus if and only if it reveals stance and implements a target maximizing $w_G(\cdot,p)$ on $[e_{0,G}(p),1]$.
\end{enumerate}
\end{proposition}

\begin{proposition}[Concave Demand Can Make Omission Optimal]\label{prop:concave-omission}
Let $G(u^{\mathrm o})=(u^{\mathrm o})^{1/2}$, costs be uniform, and $(h,\ell,p,\alpha,\rho,\bar c)=(0.49,0.36,0.35,1.00,0.25,0.50)$. Among finite common stance experiments, omission is the unique optimal distribution of separations for platform profit both without and with rewards, and for ecosystem surplus with rewards. Full disclosure induces a higher share in both profit comparisons.
\end{proposition}

With concave power demand, more stance information can reduce viewing before any viewer avoids opposing content. In this example, $p<\ell$, where all experiments are equivalent under uniform outside options (Theorems~\ref{thm:regimes} and~\ref{thm:general}). Without rewards, omission and full disclosure earn approximately $0.45$ and $0.36$, respectively, with high-quality shares of $5.00\%$ and approximately $8.70\%$. With their respective optimal rewards, profits are approximately $0.46$ and $0.37$, and the shares are $10.00\%$ and approximately $17.40\%$. With unit weight, their maximized ecosystem surpluses are approximately $0.78$ and $0.73$. Here sharper disclosure strengthens quality incentives but reduces viewing enough to make omission optimal under the unit-weight benchmark. At $\varpi=2$, full disclosure yields higher surplus than omission when each uses its own surplus-maximizing target (Appendix~\ref{app:welfare-weight}).
Before coarsening stance previews to protect investment, a platform should measure how the viewing gain from verified quality varies across previews.

\subsection{Other Operating Conditions}\label{sec:operating-conditions}
Under perfect audits, an expected reward budget caps mean payout per item, $\alpha be$. Realized payout per item can exceed the cap in a finite cohort. With uniform outside options, this budget can make a public lottery between the cap and full disclosure strictly optimal (Appendix~\ref{sec:budget}). Independent, observable outside revelation sets a floor on effective full disclosure and can raise the minimum reward at a common target under the same demand and audit assumptions (Appendix~\ref{sec:outside-revelation}).

With fixed coverage and symmetric audit errors below one half, false favorable verdicts can trigger payments to basic-quality items. Under the maintained cost support, a positive reward rules out zero investment, and zero rewards can admit multiple equilibria. The analytic reward optimum assumes uniform costs and outside options and common previews with separations at most $\ell$ (Appendix~\ref{sec:noisy}). The numerical search spans common binary previews and rewards and evaluates each contract at its smallest equilibrium investment share (Figure~\ref{fig:verification-errors}).

\section{Observed Evidence, Calibration, and Policy Transfer}\label{sec:data}

\subsection{Observed Demand Evidence}\label{sec:evidence}
We use news-consumption evidence to discipline the demand calibration, then compare policies that are reoptimized or transferred unchanged across compatible economies. Stance labels increase the share of selections that match the reader's stance \citep{gao2018label}. NewsGuard's offer-minus-control differences in news-diet reliability are near zero in the observed sample, with confidence intervals that include zero \citep{aslett2022news}. Among partisan NewsLens users shown outlet names, click rates are 4.6\% for sympathetic outlets and 3.8\% for adversarial outlets. Names also convey reputation. The demand evidence in Appendix~\ref{app:computation} leaves creator costs and investment responses unmeasured.

\subsection{Calibration and Identification}\label{sec:calibration}
In the proposed \emph{City of Yes} program (Sections~\ref{sec:intro} and~\ref{sec:model}), full disclosure names the explainer's emphasis (housing supply or neighborhood adjustment), and the cap gives a less revealing cue.
The central scenario matches both source-visible NewsLens rates under full disclosure without rewards. We use YouTube's revenue-share benchmark $\rho=0.55$ and assume uniform outside options and costs, $\ell=21.00\times10^{-4}$, $\alpha=0.50$, and $e_0(p)=60.00\%$. The rates imply $p\approx42.11\times10^{-4}$ and $h\approx682.48\times10^{-4}$. The bound $\bar c\approx298.34\times10^{-4}$ reproduces the assumed share. Since $p>\ell$, opposing viewers avoid items verified as low quality under full disclosure. Table~\ref{tab:scenario} and Appendix~\ref{app:computation} give the inputs and calculations.

The same rates can arise with or without avoidance and give no positive lower bound on reward gains in quality or platform profit, even at fixed audit coverage, revenue share, and cost distribution (Proposition~\ref{prop:nonid} in Appendix~\ref{sec:identification}). They also leave the outside-option distribution unidentified. Matching the rates and baseline quality share can thus yield different optimal disclosure policies (Proposition~\ref{prop:outside-nonid}).

\subsection{Policy Gains and Fixed-Contract Transfer}\label{sec:counterfactuals}
\begin{figure}[!htb]
    \caption{Profit and Quality Gains from Rewards and Disclosure}\label{fig:policy-gains}
    {\centering\includegraphics[width=0.95\textwidth]{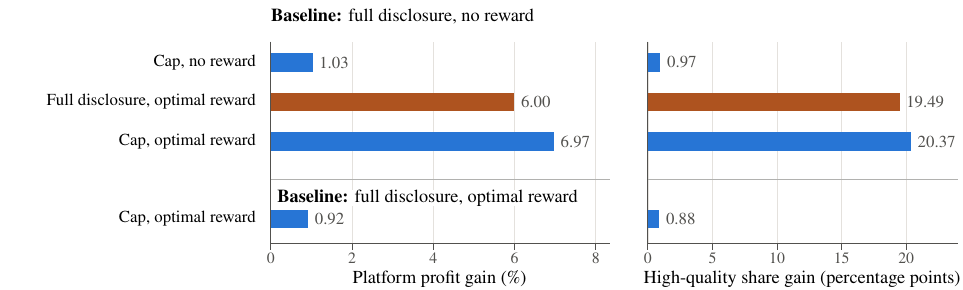}\par}
\vspace{4pt}
{\FigureNoteStyle\noindent\NOTE{\FigureNoteName}Left bars show relative changes in platform profit. Right bars show absolute changes in the high-quality share in percentage points. Each comparison uses the indicated baseline and unrounded outcomes for common previews in Table~\ref{tab:policies}.\par}
\end{figure}

In the central scenario, optimizing the common stance preview and reward raises profit by 6.97\% and the high-quality share by 20.37 percentage points over full disclosure without rewards (Table~\ref{tab:policies} and Figure~\ref{fig:policy-gains}). Optimizing the reward under full disclosure accounts for most of both gains. Switching to the cap and reoptimizing adds 0.92\% to profit and 0.88 percentage points to the high-quality share. The cap reduces expenditure at a common target (Proposition~\ref{prop:target}(iii)) but spends slightly more at its higher optimal target.

\begin{table}[!htb]
\caption{Policy Outcomes in the Central Scenario}\label{tab:policies}
{\centering\renewcommand{\arraystretch}{1.12}
\begin{tabular}{lrrrrrr}
\hline
\up Policy & $e$ (\%) & $\pi_p$ & $b$ & $\sigma$ & $w_v$ & $w$\down\\
\hline
\up Full disclosure, no reward & 60.00 & 189.00 & 0.00 & 0.00 & 11.44 & 377.74\\
Cap, no reward & 60.97 & 190.95 & 0.00 & 0.00 & 11.63 & 380.50\\
Full disclosure, optimal reward & 79.49 & 200.33 & 116.29 & 46.22 & 16.82 & 470.45\\
Common cap, optimal reward & 80.37 & 202.18 & 115.76 & 46.52 & 17.02 & 473.31\\
Omission, optimal reward & 80.37 & 202.18 & 115.76 & 46.52 & 17.00 & 473.29\\
Audit-contingent cap, optimal reward & 80.37 & 202.18 & 115.76 & 46.52 & 17.08 & 473.37\\
Ecosystem-surplus benchmark & 100.00 & 187.78 & 238.67 & 119.34 & 23.38 & 556.69\down\\
\hline
\end{tabular}\par}
\vspace{4pt}
{\TableNoteStyle\noindent\NOTE{\TableNoteName}Entries other than $e$ are in units of $10^{-4}$. The bonus $b$ is per favorable verdict. Profit $\pi_p$ is net of expenditure $\sigma$. The terms $w_v$ and $w$ denote consumer and unit-weight ($\varpi=1$) ecosystem surplus. The audit-contingent cap fully reveals stance except after unfavorable verdicts.\par}
\end{table}

Relative to the common cap with its optimal reward, the unit-weight ecosystem benchmark uses full disclosure and raises the high-quality share from 80.37\% to 100.00\% at lower platform profit (Table~\ref{tab:policies}). Opposing views per item rise from $271.09$ to $320.19$ in units of $10^{-4}$, while their share of all views falls from 49.05\% to 46.91\% (Table~\ref{tab:stakeholders}). At a fixed preview, a profit-maximizing reward that raises the high-quality share benefits viewers and creators in aggregate (Proposition~\ref{prop:stakeholders}(ii)). Changing both levers can lower consumer surplus or creator profit (Appendix~\ref{app:computation}).

At the same optimized bonus, omission and the audit-contingent cap match the common cap's profit and high-quality share (Table~\ref{tab:policies}). The selection rule favors the common cap over omission for its greater informativeness. The audit-contingent cap also maximizes profit in the expanded policy class. Full disclosure for verified high-quality and unaudited items raises consumer surplus at the same viewing rates (Appendix~\ref{app:computation}).

Relative to full disclosure with its optimal reward, each of the three coarsening policies adds about $1.84\times10^{-4}$ in profit per item. On the illustrative \(\$200\) revenue scale in Section~\ref{sec:intro}, the break-even incremental preview cost is 3.69 cents per article. The precise common cap earns zero incremental profit over omission. Relative to full disclosure without rewards, optimizing the reward alone adds 22.66 cents and optimizing both levers adds 26.35 cents, at fixed audit coverage and reserved opportunities (Appendix~\ref{app:fixed-transfer}).

\textit{Transferring an announced contract.}
We hold the two click rates, $\alpha=0.50$, $\rho=0.55$, and $e_0(p)=60.00\%$ fixed across the eleven values of $\ell$ used in Appendix~\ref{app:computation}. For each $\ell$, we recalibrate $h$, $p$, and $\bar c$. The fixed contracts retain the announced accuracy and bonus from either the selected central common-preview optimum or the central optimum under full disclosure. Each economy's investment share adjusts, and the posted bonus remains payable even at full investment.

\begin{table}[!htb]
\caption{Fixed Contracts at Matched Click Rates and Baseline Quality}\label{tab:fixed-transfer}
{\centering\renewcommand{\arraystretch}{1.10}
\begin{tabular}{rrrrr}
\hline
\up $\ell$ & Fixed common & Fixed full & Reoptimized & Common regret (\%)\down\\
\hline
\up 5.00 & 202.89 & 200.95 & 204.43 & 0.81\\
21.00 & 202.18 & 200.33 & 202.18 & 0.00\\
100.00 & 197.39 & 197.37 & 197.91 & 0.27\\
250.00 & 182.12 & 181.86 & 193.73 & 6.14\\
300.00 & 167.12 & 166.86 & 192.34 & 13.34\down\\
\hline
\end{tabular}\par}
\vspace{2pt}
{\TableNoteStyle\noindent\NOTE{\TableNoteName}Selected cases from Appendix~\ref{app:fixed-transfer}. Values of $\ell$ and profits are in units of $10^{-4}$. The full-disclosure baseline without rewards is 189.00. Regret is the shortfall relative to reoptimized profit, as a percentage of baseline profit.\par}
\end{table}

Both fixed contracts earn less than the no-reward baseline in two of the eleven selected cases. At $\ell=300.00\times10^{-4}$, the fixed common contract induces full investment yet earns 11.58\% less than baseline, with regret of 13.34\% of baseline profit. In separate one-at-a-time checks of costs, audit coverage, and revenue share at the central demand parameters, the cap remains optimal and the break-even preview cost ranges from 3.29 to 4.13 cents.

\subsection{Sensitivity and Deployment}
\textit{Polarization.}
With other inputs fixed at their central values, rewards raise the full-disclosure threshold (Figure~\ref{fig:reward-thresholds}(b)). At $p=600.00\times10^{-4}$ between the thresholds, rewards switch the optimum to the cap. The high-quality share rises from 34.29\% to 80.37\%, platform profit and unit-weight ecosystem surplus rise, and consumer surplus falls by 11.50\%.

\begin{figure}[!htb]
    \caption{Policy Sensitivity at Matched Click Rates}\label{fig:matched-sensitivity}
    {\centering\includegraphics[width=0.95\textwidth]{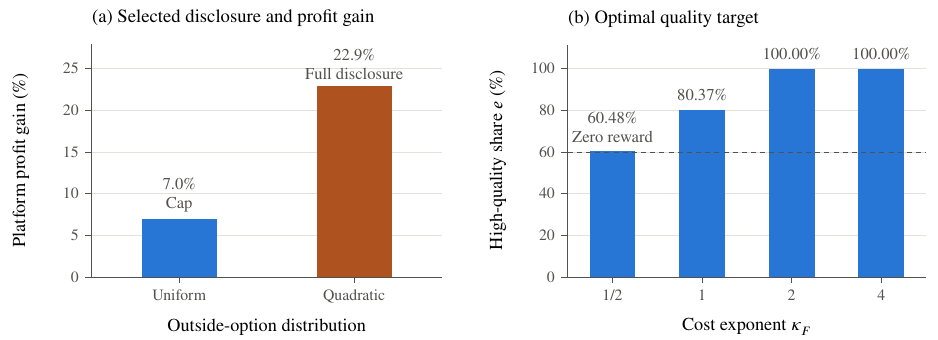}\par}
    \vspace{4pt}
    {\FigureNoteStyle\noindent\NOTE{\FigureNoteName}Each calibration matches click rates of 4.6\% and 3.8\% and an assumed 60\% high-quality share under full disclosure without rewards. Profit gains are relative to that policy in each calibration. The dashed line in (b) marks the assumed share.\par}
\end{figure}

\textit{Demand and costs.}
With uniform costs, the rewarded optimum uses the cap under uniform outside options and full disclosure under quadratic outside options (Figure~\ref{fig:matched-sensitivity}(a)). Panel~(b) varies $F(c)=(c/\bar c)^{\kappa_F}$ under uniform outside options. The optimal reward is zero at $\kappa_F=1/2$ and induces full investment at $\kappa_F=2,4$ (Table~\ref{tab:costs}). Reward gains vary widely across 539 rate-matched cases (Table~\ref{tab:ranges}).

A pilot can compare viewing across previews on the same audited items and test nearby announced bonuses across cohorts under fixed preview and audit rules. Use reserved impressions and net revenue per view to compare the preview's profit gain with implementation cost.

\FloatBarrier

\section{Conclusions}\label{sec:conclusion}
A commissioning platform can target a share meeting its enhanced evidence standard. The viewing premium, audit coverage, and revenue share determine the creator's expected advertising gain from investment. The expected bonus covers the marginal creator's remaining cost. Expected expenditure includes rewards for all favorable verdicts, even on items that would meet the standard without a bonus.

The creator contract can change which preview the platform prefers. With uniform viewer outside options and costs, perfect audits, and unconstrained rewards, the cap and full disclosure suffice for profit maximization among finite common, audit-independent, stance-only previews. The cap preserves the extra readership from verified quality. For some costs, rewards create a capped regime when the platform retains more than half of advertising revenue. At intermediate creator revenue shares, rewards can sustain investment under full disclosure and eliminate the cap. If the interface permits audit-contingent previews, useful coarsening under uniform outside options and perfect audits is confined to unfavorable verdicts. A binding limit on expected reward expenditure can favor a public lottery. Verification errors can direct payments to items meeting only the basic evidence standard.

In the central scenario, optimizing the reward under full disclosure captures most gains from joint design. At their optimal bonus, omission and the audit-contingent cap match the common cap in platform profit. Even at matched click rates and baseline quality, transferring a bonus can yield less profit than no reward.
A pilot can randomize the preview and verdict display for a fixed, independently assessed set of articles. Use eligible impressions and views by actual stance alignment and assessed quality to estimate each preview's viewing premium when verdicts are shown. Then randomly assign announced bonuses to creator cohorts before investment, holding the preview, audit rule, and revenue share fixed. Independently assess the share meeting the enhanced evidence standard at each bonus. To forecast payments, record coverage and favorable-verdict rates by assessed quality among audited items. A later cohort trial can compare policies.

Track consumer surplus and creator profit alongside the high-quality share, opposing views per item, and their share of all views. Ecosystem rankings can depend on the consumer-surplus weight (Appendix~\ref{app:welfare-weight}). With uniform outside options and nonnegative rewards, full disclosure maximizes ecosystem surplus among common previews at every positive weight. Its target can exceed what the platform funds under full disclosure. Recalibrating the no-reward cap as polarization rises increases the mass and share of opposing views by assigned stance, while the high-quality share, total viewing, and cue-based exposure stay fixed.

When audits are costly, future work could study joint choices of audit coverage, verification effort, and bonuses under one budget. With scarce feed placements, ranking can change the return to quality. Endogenous participation would show how previews and rewards affect which creators accept commissions as well as their investment. A follow-up experiment could measure changes in factual beliefs and policy attitudes after reading, alongside exposure.

\vspace{.1in}
\theendnotes
\vspace{.1in}


 \let\oldbibliography\thebibliography
 \renewcommand{\thebibliography}[1]{%
    \oldbibliography{#1}%
    \baselineskip14pt 
    \setlength{\itemsep}{5pt}
 }
\begingroup
\raggedbottom
\bibliographystyle{stance_references}
\bibliography{reference}
\newpage
\endgroup
\ECSwitch 
\renewcommand*{\thepage}{ec\arabic{page}}
\SingleSpacedXI
\let\AppendixFontSize\normalsize
\let\AppendixSectionHeadSize\normalsize
\setlength{\textfloatsep}{8pt plus 2pt minus 2pt}
\setlength{\intextsep}{8pt plus 2pt minus 2pt}
\setlength{\floatsep}{8pt plus 2pt minus 2pt}
\setcounter{endnote}{0}
\renewcommand{\EndnoteScope}{ec}
\def\theHfigure{EC.\arabic{figure}}
\def\theHtable{EC.\arabic{table}}
\def\theHproposition{EC.\arabic{proposition}}
\def\theHcorollary{EC.\arabic{corollary}}
\def\theHlemma{EC.\arabic{lemma}}
\def\theHtheorem{EC.\arabic{theorem}}

\pdfbookmark[0]{E-Companion}{main-e-companion}
\ECHead{E-Companion for \PaperTitle}
Appendix~\ref{app:proof} proves the main-text results. Appendix~\ref{app:computation} documents the evidence and computations. Appendix~\ref{app:variants} presents policy extensions and identification results.

\begin{table}[!htb]
\caption{Model primitives in the proposed housing-explainer program}
\label{tab:operational-map}
\small\renewcommand{\arraystretch}{1.05}
\begin{tabularx}{\linewidth}{@{}P{.17\linewidth}P{.43\linewidth}Y@{}}
\toprule
Primitive & Concrete object & Measurement or control \\
\midrule
Stance & Assigned emphasis on housing supply or neighborhood adjustment & Editorial assignment recorded before preview construction. \\
\addlinespace
Quality & Basic publication standard or enhanced evidence dossier & A stance-invariant rubric and independent reference assessment. \\
\addlinespace
Cost & Additional creator time and expenditure for enhanced evidence work & Bonus-response experiments identify the investment margin. \\
\addlinespace
Preview & An explicitly probabilistic editorial cue, separate from the verdict & Known assignment probabilities; check for other visible stance or quality cues. \\
\addlinespace
Audit & Random assessment against the enhanced evidence rubric & Record coverage, verdicts, and agreement with reference assessments. \\
\addlinespace
Reward & A fixed dollar payment for a favorable verdict & Pay independently of the item's realized views; record total expenditure. \\
\addlinespace
Viewing opportunity & A reserved impression offered to the potential audience & Record both impressions and views by cue, verdict, and viewer stance. \\
\bottomrule
\end{tabularx}
\end{table}

\begin{table}[!htb]
\caption{Notation}\label{tab:notation}
{\centering\renewcommand{\arraystretch}{1.12}
\begin{tabular}{@{}p{0.24\textwidth}p{0.68\textwidth}@{}}
\hline
\up Symbol & Definition\down\\
\hline
\up $T_v,\ t_v$ & Viewer type and its realization in $\{+1,-1\}$\\
$T_c,\ t_c$ & Creator (or item) stance and its realization in $\{+1,-1\}$\\
$Q,\ q$ & Item quality and its realization $q\in\{h,\ell\}$, and gap $\delta_q=h-\ell$\\
$S_q,\ s_q$ & Audit signal and its realization, $s_q\in\{\ell,h,\varnothing\}$\\
$S_c,\ s_c,\ \mathcal S_c$ & Stance signal, its realization, and the finite signal set\\
$C,\ c,\ F,\ f$ & Cost of high quality, its realization, cumulative distribution function, and density when it exists\\
$U^{\mathrm o},\ u^{\mathrm o}$ & Viewer outside option and its realization\\
$p,\alpha,\beta,\rho$ & Polarization intensity, audit coverage, binary stance accuracy, and creator revenue share\\
$\Pi(s_c\mid t_c),\ \nu$ & Stance experiment and the distribution of the induced separations\\
$M,\ m(s_c),\ m$ & Random separation, its value for signal $s_c$, and the common separation in the binary benchmark\\
$e,\ \bar q(e),\ y(s_q)$ & High-quality share, mean quality, and posterior mean quality after $s_q$\\
$u,\ \hat u,\ d,\ \psi$ & Viewing utility, posterior expected utility, average viewing share, and average viewer surplus at a given posterior mean quality and separation\\
$\gamma_q,\ v,\ \chi$ & Viewing gain from a high rather than low verdict under verifiable audits, expected views per item, and exposure to opposing content\\
$b,\ \sigma,\ \bar\sigma$ & Reward per favorable verdict, expected payout per item, and its upper bound\\
$\pi_p,\ \pi_c,\ w_v,\ w,\ K$ & Platform profit, aggregate creator profit, consumer surplus per item, unit-weight ecosystem surplus, and total investment cost \\
$\varpi,\ w^{(\varpi)}$ & Positive conversion weight on consumer surplus and the corresponding ecosystem objective\down\\
\hline
\end{tabular}\par}
\end{table}

\begin{APPENDICES}

\section{Technical Proofs of Main Results}\label{app:proof}
Auxiliary results are in Appendix~\ref{app:additional-proofs} of the Additional E-Companion.


\subsubsection*{Proof of Lemma~\ref{lem:demand}.}\label{app:lem-demand}
Expanding \eqref{eq:V} with \eqref{eq:d} gives
\[
v(e,m)=\bar q(e)+\tfrac12\big[\alpha e(m-h)^++\alpha(1-e)(m-\ell)^++(1-\alpha)(m-\bar q(e))^+\big].
\]
At any anticipated share $e$, the unaudited term in the creator's payoff is common to both qualities. The gain from choosing high quality is therefore $\rho\alpha[d(h,m)-d(\ell,m)]-c=c_0(m)-c$, so a creator invests if and only if $c\le c_0(m)$. Since $\gamma_q(m)\in[\delta_q/2,\delta_q]$ and $\bar c\ge\rho\alpha\delta_q$, we have $0<c_0(m)\le\bar c$. Uniform costs give the unique consistent share $e_0(m)=c_0(m)/\bar c$. The beliefs and viewing rule in Section~\ref{sec:model} determine the continuation equilibrium on feasible signal histories, up to null sets of indifferent creators and viewers.
\Halmos

\subsubsection*{Proof of Theorem~\ref{thm:regimes}.}\label{app:thm-regimes}
\textit{Step 1: Reduction.} Equation~\eqref{eq:V} gives viewing averaged over the audit outcomes. Applying the two affine branches of \eqref{eq:d} to unaudited viewing gives $v(e,m)=\max\{v^{\mathrm I}(e,m),v^{\mathrm{II}}(e,m)\}$, where

\begin{equation}\label{eq:Vbranches}
\begin{aligned}
v^{\mathrm I}(e,m)&\equiv\alpha d(\ell,m)+\alpha\gamma_q(m)e+(1-\alpha)\bar q(e),\\
v^{\mathrm{II}}(e,m)&\equiv\alpha d(\ell,m)+\alpha\gamma_q(m)e+\tfrac12(1-\alpha)[\bar q(e)+m];
\end{aligned}
\end{equation}
By Section~\ref{sec:model}, choosing an accuracy is equivalent to choosing a separation, with larger separations more informative. Extend $v_0$ to $m\ge0$ by \eqref{eq:V} to define thresholds, even if they exceed $1-h$.

\textit{Step 2: Shape of $v_0$.} We show that (a) $v_0(m)=\bar q(\bar e)$ on $[0,\ell]$; (b) $v_0$ is continuous, strictly convex on $[\ell,h]$, and convex on $[\ell,\infty)$; (c) $v_0$ is affine with slope $\frac12$ on $[h,\infty)$; and (d) $v_0'(\ell^+)=\frac12[\alpha(1-\bar e)-\bar e]$.

For (a), if $m\le \ell$, then $e_0(m)=\bar e$ and $m\le \ell\le \bar q(\bar e)\le h$, so \eqref{eq:d} gives $d(y,m)=y$ for each term of \eqref{eq:V}. Let $x\equiv m-\ell$. On $[\ell,h]$, $e_0=\bar e[1-x/(2\delta_q)]$, $\bar q(e_0)=\bar q(\bar e)-\frac12\bar ex$, and $(m-h)^+=0$, so
\begin{equation}\label{eq:V0-mid}
v_0(\ell+x)=\bar q(\bar e)-\tfrac12\bar ex+\tfrac12\alpha(1-\bar e)x+\frac{\alpha\bar e}{4\delta_q}x^2+\tfrac12(1-\alpha)\Big[\Big(1+\frac{\bar e}{2}\Big)x-\delta_q\bar e\Big]^+,\qquad 0\le x\le\delta_q.
\end{equation}
The first three terms are affine in $x$, the fourth is a strictly convex quadratic, and the last is the positive part of an affine function; hence $v_0$ is strictly convex on $[\ell,h]$. For $m\ge h$, we have $e_0=\bar e/2$, and \eqref{eq:d} gives $d(y,m)=(y+m)/2$ for all three posterior means in \eqref{eq:V}. Averaging gives
\begin{equation}\label{eq:V0-high}
v_0(m)=\tfrac12\big[m+\bar q(\bar e/2)\big],\qquad m\ge h,
\end{equation}
which proves (c). Both \eqref{eq:V0-mid} and \eqref{eq:V0-high} give $v_0(h)=\ell+\frac12\delta_q+\frac14\delta_q\bar e$, so $v_0$ is continuous. Since $(1+\frac12\bar e)\delta_q-\delta_q\bar e=\delta_q(1-\frac12\bar e)>0$, the last term in \eqref{eq:V0-mid} is active near $x=\delta_q$, and the left derivative of $v_0$ at $h$ equals $\frac12-\frac14(1+\alpha)\bar e$, which does not exceed the right derivative $\frac12$. A continuous function that is convex on $[\ell,h]$ and on $[h,\infty)$, and whose left derivative at $h$ does not exceed its right derivative, is convex on $[\ell,\infty)$; this proves (b). For (d), let $\tilde x\equiv2\delta_q\bar e/(2+\bar e)\in(0,\delta_q)$ be the value of $x$ at which $m=\bar q(e_0(m))$. For $0\le x\le\tilde x$, \eqref{eq:V0-mid} reduces to
\begin{equation}\label{eq:phi1}
v_0(\ell+x)-\bar q(\bar e)=-ax+\frac{\alpha\bar e}{4\delta_q}x^2,\qquad a\equiv\tfrac12\big[(1+\alpha)\bar e-\alpha\big],
\end{equation}
so $v_0'(\ell^+)=-a=\frac12[\alpha(1-\bar e)-\bar e]$.

\textit{Step 3: Optimal experiment.} If $p\le\ell$, all separations give the same viewing and share, and the selection rule picks full disclosure. For $p>\ell$, convexity and constancy on $[0,\ell]$ reduce the comparison to $\ell$ and $p$. If $v_0(\ell)>v_0(p)$, the chord bound excludes all $m>\ell$, and the cap is selected. If $v_0(p)>v_0(\ell)$, it excludes all $m<p$. At equality, any maximizer above $\ell$ has $e_0(m)<\bar e$, so the cap is selected.

\textit{Step 4: Sign of $\varphi$.} Write $\varphi(p)=v_0(p)-v_0(\ell)$. If $a\le0$, \eqref{eq:phi1} makes $\varphi$ positive just above $\ell$, and convexity with $\varphi(\ell)=0$ extends positivity to every $p>\ell$. The inequality $a\le0$ is equivalent to $\bar c\ge(1+\alpha)\rho\delta_q$.

If $a>0$, $\varphi$ is negative just above $\ell$ and diverges to $+\infty$, so continuity gives a zero $p_0^*>\ell$. From a nearby negative point to any such zero the secant slope is positive. By convexity, all secant slopes to its right are at least as large, so the zero is unique. Thus $\varphi$ is negative on $(\ell,p_0^*)$ and positive above $p_0^*$. At $p=p_0^*$, $v_0(m)<v_0(\ell)$ for $\ell<m<p_0^*$, leaving only the two classes in part~(iii).

\textit{Step 5: Closed form of $p_0^*$.} Let $a>0$, that is, $\bar e>\alpha/(1+\alpha)$, and let $x^*\equiv p_0^*-\ell$. Let $\bar e_1\equiv\frac12\big[\sqrt{(2+\alpha)^2+8\alpha}-(2+\alpha)\big]$ be the positive root of the polynomial $\bar e^2+(2+\alpha)\bar e-2\alpha$. This polynomial is increasing on $[0,\infty)$, equals $-\alpha^3/(1+\alpha)^2<0$ at $\bar e=\frac{\alpha}{1+\alpha}$, and equals $\frac{16}{9}-\frac{4\alpha}{3}>0$ at $\bar e=\frac23$; hence $\frac{\alpha}{1+\alpha}<\bar e_1<\frac23$, and the polynomial is nonpositive if and only if $\bar e\le\bar e_1$. We show that
\begin{equation}\label{eq:pstar}
p_0^*=\ell+
\begin{cases}
x_1, & \frac{\alpha}{1+\alpha}<\bar e\le\bar e_1,\\
x_2, & \bar e_1<\bar e\le\frac23,\\
x_3, & \bar e>\frac23,
\end{cases}
\end{equation}
where $x_1$, $x_2$, and $x_3$ are obtained from the three pieces of $v_0$ as follows.
\begin{itemize}
\item On $[0,\tilde x]$, the quadratic in \eqref{eq:phi1} has roots $0$ and $x_1\equiv\frac{4\delta_q a}{\alpha\bar e}=\frac{2\delta_q\big[(1+\alpha)\bar e-\alpha\big]}{\alpha\bar e}$ and is negative on $(0,x_1)$. A direct computation gives $x_1-\tilde x=2\delta_q[\bar e^2+(2+\alpha)\bar e-2\alpha]/[\alpha\bar e(2+\bar e)]$, so $x_1\le\tilde x$ if and only if $\bar e\le\bar e_1$.
\item On $[\tilde x,\delta_q]$, \eqref{eq:V0-mid} gives the quadratic below, whose largest root is $x_2$.
\begin{gather*}
\varphi(\ell+x)=\frac{\alpha\bar e}{4\delta_q}x^2+\Big[\tfrac12-\tfrac14(1+3\alpha)\bar e\Big]x-\tfrac12(1-\alpha)\delta_q\bar e,\\
x_2\equiv\frac{2\delta_q}{\alpha\bar e}\Big\{\tfrac14(1+3\alpha)\bar e-\tfrac12+\sqrt{\big[\tfrac12-\tfrac14(1+3\alpha)\bar e\big]^2+\tfrac12\alpha(1-\alpha)\bar e^2}\Big\}.
\end{gather*}
\item On $[\delta_q,\infty)$, \eqref{eq:V0-high} gives $\varphi(\ell+x)=\frac12x-\frac34\delta_q\bar e$, whose root is $x_3\equiv\frac32\delta_q\bar e$; in particular, $\varphi(h)=\delta_q(\frac12-\frac34\bar e)$.
\end{itemize}
If $\bar e\le\bar e_1$, then $x_1\in(0,\tilde x]$ is a zero of $\varphi(\ell+\cdot)$, so $x^*=x_1$. If $\bar e_1<\bar e\le\frac23$, then $x_1>\tilde x$, so $\varphi<0$ on $(\ell,\ell+\tilde x]$, whereas $\varphi(h)\ge0$; hence $x^*\in(\tilde x,\delta_q]$. Since the quadratic on $[\tilde x,\delta_q]$ is convex and negative at $\tilde x$, its only root above $\tilde x$ is its largest root, so $x^*=x_2$. If $\bar e>\frac23$, then $\varphi(h)<0$, so $x^*>\delta_q$ and $x^*=x_3$.
\Halmos

\subsubsection*{Proof of Proposition~\ref{prop:welfare}.}\label{app:prop-welfare}
\textit{Preliminaries.} From \eqref{eq:psi}, $\psi$ is convex and continuously differentiable, with $\psi_y=\frac12(y+m)+\frac12(y-m)^+$ and $\psi_m=\frac12(y+m)-\frac12(y-m)^+$. The profit and surplus accounting is given in \eqref{eq:C}--\eqref{eq:W}.

\textit{Part (i).} On $[0,\ell]$, $e_0=\bar e$, so $\pi_{p,0}$ and $\pi_{c,0}$ are constant by Step 2(a) of the proof of Theorem~\ref{thm:regimes}. Every posterior mean quality ($h$, $\ell$, or $\bar q(\bar e)$) is at least $\ell\ge m$, so $\psi(y,m)=\frac12(y^2+m^2)$ for each, and $w_{v,0}(m)=w_{v,0}(0)+\frac12m^2$; hence $w_0(m)=w_0(0)+\frac12m^2$. If $p\le \ell$, full disclosure ($m=p$) therefore maximizes $w_{v,0}$ and $w_0$. If $\bar c<(1+\alpha)\rho\delta_q$ and $\ell<p<p_0^*$, Theorem~\ref{thm:regimes}(iii) shows that the platform's optimal experiments are exactly those with $m\in[0,\ell]$. Among them, profits are equal, whereas $w_{v,0}$ and $w_0$ are maximized at $m=\ell$ and minimized at $m=0$ (omission), with difference $\frac12\ell^2$.

\textit{Part (ii).} Let $x\equiv m-\ell$. On $[\ell,h]$, $e_0=\bar e[1-x/(2\delta_q)]$ with $e_0'=-\bar e/(2\delta_q)$. Write $\psi_{\mathrm{ver}}(m)\equiv e_0\psi(h,m)+(1-e_0)\psi(\ell,m)$. Then $w_{v,0}(m)=\alpha\psi_{\mathrm{ver}}(m)+(1-\alpha)\psi(\bar q(e_0(m)),m)$. The second term is convex because $\psi$ is convex and $(\bar q(e_0(m)),m)$ is affine in $m$. On $[\ell,h]$, $\psi(h,m)=\frac12(h^2+m^2)$ and $\psi(\ell,m)=\frac14(\ell+m)^2$. Thus $\psi_{\mathrm{ver}}''(m)=2e_0'[m-\tfrac12(\ell+m)]+e_0+\tfrac12(1-e_0)$. Substituting $e_0$ and $e_0'$ gives $\tfrac12+\tfrac12\bar e-3\bar e x/(4\delta_q)\ge\tfrac12-\tfrac14\bar e>0$. Hence $w_{v,0}$ is strictly convex on $[\ell,h]$. On $[h,\infty)$, $e_0=\bar e/2$ is constant, so $w_{v,0}$ is convex because $\psi$ is convex in $m$. At $m=h$, $e_0'$ jumps from $-\bar e/(2\delta_q)$ to $0$; since $w_v$ is continuously differentiable, the jump in the derivative of $w_{v,0}$ at $h$ is $\bar e\,\partial_e w_v(\bar e/2,h)/(2\delta_q)$. The partial derivative equals $\alpha[\psi(h,h)-\psi(\ell,h)]+(1-\alpha)\delta_q\,\psi_y(\bar q(\bar e/2),h)>0$. Hence $w_{v,0}$ is convex on $[\ell,\infty)$.

On $[\ell,h]$, the cost is $K(e_0(\ell+x))=\tfrac12\bar c\bar e^2(1-x/(2\delta_q))^2$. Since $\bar c\bar e=\rho\alpha\delta_q$, this expands to $\tfrac12\rho\alpha\delta_q\bar e-\tfrac12\rho\alpha\bar e x+\rho\alpha\bar e x^2/(8\delta_q)$. Combined with \eqref{eq:V0-mid}, $\pi_{c,0}=\rho v_0-K(e_0)$ is the sum of a quadratic in $x$ with leading coefficient $\frac{\rho\alpha\bar e}{4\delta_q}-\frac{\rho\alpha\bar e}{8\delta_q}=\frac{\rho\alpha\bar e}{8\delta_q}>0$ and a nonnegative multiple of the positive part of an affine function, so it is strictly convex on $[\ell,h]$. On $[h,\infty)$, $\pi_{c,0}$ is affine with slope $\rho/2$ by \eqref{eq:V0-high}. Its left derivative at $h$ is $\rho[\frac12-\frac14(1+\alpha)\bar e]+\frac{\bar c\bar e^2}{4\delta_q}=\rho(\frac12-\frac14\bar e)<\frac12\rho$. Hence $\pi_{c,0}$ is convex on $[\ell,\infty)$. Finally, $w_0=w_{v,0}+(1-\rho)v_0+\pi_{c,0}$ is convex on $[\ell,\infty)$ and strictly convex on $[\ell,h]$.

Let $p>\ell$. On $[0,\ell]$, $w_{v,0}$ and $w_0$ increase and $\pi_{c,0}$ is constant by part (i); on $[\ell,p]$, each is convex and hence maximized at $\ell$ or $p$. Therefore, each attains its maximum over $m\in[0,p]$ at $m=\ell$ or $m=p$.

\textit{Part (iii).} For ${\vartheta}\in\{w_v,\pi_c,w\}$, let $\varphi_{\vartheta}(p)\equiv {\vartheta}_0(p)-{\vartheta}_0(\ell)$ for $p\ge \ell$; the cap yields a strictly higher ${\vartheta}_0$ than full disclosure if and only if $\varphi_{\vartheta}(p)<0$. By part (ii), $\varphi_{\vartheta}$ is convex on $[\ell,\infty)$ and strictly convex on $[\ell,h]$, with $\varphi_{\vartheta}(\ell)=0$. Moreover, $\varphi_{\vartheta}(p)\to\infty$ as $p\to\infty$: on $[h,\infty)$, $e_0$ is constant, $v_0$ and $\pi_{c,0}$ are affine with positive slopes, and $w_{v,0}$ is a quadratic in $m$ with leading coefficient $\frac14$, because every posterior mean quality is at most $m$. If $\varphi_{\vartheta}'(\ell^+)\ge0$, strict convexity gives positivity on $(\ell,h]$ and convexity extends it to $(\ell,\infty)$, so set $p_{\vartheta}=\ell$. Otherwise, Step~4 in the proof of Theorem~\ref{thm:regimes} gives the unique threshold and sign pattern.

At $m=\ell$, $e_0=\bar e$ and $e_0'(\ell^+)=-\bar e/(2\delta_q)$, and, for $y\ge \ell$, $\psi_m(y,\ell)=\ell$ and $\psi_y(y,\ell)=y$. The chain rule gives $w_{v,0}'(\ell^+)=\partial_m w_v(\bar e,\ell)+\partial_e w_v(\bar e,\ell)e_0'(\ell^+)$. Since $\psi(h,\ell)-\psi(\ell,\ell)=\frac12(h^2-\ell^2)$, this equals $\ell-\frac{\bar e}{2\delta_q}[\tfrac12\alpha(h^2-\ell^2)+(1-\alpha)\delta_q\bar q(\bar e)]$. By Step 2(d) of the proof of Theorem~\ref{thm:regimes}, $v_0'(\ell^+)=-a$, and $\frac{d}{dm}K(e_0(m))\big|_{m=\ell^+}=\bar c\bar e\,e_0'(\ell^+)=-\frac12\rho\alpha\bar e$. Because $\pi_{c,0}=\rho v_0-K(e_0)$ and $w_0=w_{v,0}+v_0-K(e_0)$, $\pi_{c,0}'(\ell^+)=-\rho a+\frac12\rho\alpha\bar e$ and $w_0'(\ell^+)=w_{v,0}'(\ell^+)-a+\frac12\rho\alpha\bar e$. Substituting $a=\frac12[(1+\alpha)\bar e-\alpha]$ and $(h^2-\ell^2)/\delta_q=h+\ell$ gives
\begin{equation}\label{eq:derivs}
\begin{aligned}
w_{v,0}'(\ell^+)&=\ell-\bar e\big[\tfrac14\alpha(h+\ell)+\tfrac12(1-\alpha)\bar q(\bar e)\big],\qquad \pi_{c,0}'(\ell^+)=\tfrac12\rho(\alpha-\bar e),\\
w_0'(\ell^+)&=w_{v,0}'(\ell^+)+\tfrac12\big[\alpha-\bar e-(1-\rho)\alpha\bar e\big].
\end{aligned}
\end{equation}
In particular, $p_{\pi_c}>\ell$ if and only if $\bar e>\alpha$, that is, $\bar c<\rho\delta_q$.

\textit{Part (iv).} If $\bar c<(1+\alpha)\rho\delta_q$, Theorem~\ref{thm:regimes} gives $p_0^*>\ell$ with $v_0(p_0^*)=v_0(\ell)$. Hence the viewing term in $\varphi_{\pi_c}(p_0^*)=\rho[v_0(p_0^*)-v_0(\ell)]-[K(e_0(p_0^*))-K(\bar e)]$ vanishes. The remaining difference is $\tfrac12\bar c[\bar e^2-e_0(p_0^*)^2]>0$ because $e_0(p_0^*)<\bar e$. Since $\varphi_{\pi_c}\le0$ on $(\ell,p_{\pi_c}]$ by part (iii) and $p_0^*>\ell$, it follows that $p_{\pi_c}<p_0^*$.
\Halmos

\subsubsection*{Proof of Corollary~\ref{cor:insulation}.}\label{app:cor-insulation}
The cap fixes $m=\ell$, so the high-quality share, viewing, profits, and surplus are constant by Lemma~\ref{lem:demand} and \eqref{eq:V}, \eqref{eq:C}--\eqref{eq:W}. Meanwhile, $d\beta_c/dp=-\ell/(2p^2)<0$.
\Halmos

\subsubsection*{Proof of Proposition~\ref{prop:exposure}.}\label{app:prop-exposure}
The formulas in the proof of Proposition~\ref{prop:general-welfare}(i) specialize to $e=\bar e$ and $\mathbb E_\nu[M^2]=m^2$. In particular, evaluating the constant sum $w_v+p\chi$ at omission gives $w_v(\bar e,0)+p\bar q(\bar e)/2$.

Under the cap, $m=\ell$, and the derivative of $\chi$ in $p$ is $\ell^2/(2p^2)>0$. Its share of viewing is also increasing, since $v_0=\bar q(\bar e)>0$ is constant. The two equally sized groups defined by the signal differ in viewing probability by $2\ell$, so matching the signal yields an excess of $\ell$ views per item. For the groups defined by the true stance, the difference is $\bar q(\bar e)-2\chi=\ell^2/p$.
\Halmos

\subsubsection*{Proof of Corollary~\ref{cor:exposure}.}\label{app:cor-exposure}
By Theorem~\ref{thm:regimes}(iii), the profit maximizers use $m\in[0,\ell]$. On this interval, investment and viewing are constant, so by Proposition~\ref{prop:exposure} the only term of $w_0+\xi\chi$ that varies with $m$ is $(1-\xi/p)m^2/2$. Its coefficient determines whether the cap, omission, or all $m\in[0,\ell]$ maximize the evaluator's objective.
\Halmos


\subsubsection*{Proof of Proposition~\ref{prop:target}.}\label{app:prop-target}
\textit{Part (i).} In Section~\ref{sec:model}, the unaudited viewing term is common to both qualities and only high quality can earn the bonus, with probability $\alpha$. The return to investing is therefore $c_0(m)+\alpha b$, independent of $e$. Uniform costs give the unique consistent share in part (i), and the Model gives beliefs and viewing at feasible histories, up to null sets.

\textit{Part (ii).} By $h+p\le1$ and $\bar c\ge\rho\alpha(h-\ell)$, $0<c_0(m)\le\bar c$. A target $e\in[e_0(m),1)$ requires $c_0(m)+\alpha b=\bar ce$, whereas $e=1$ requires $c_0(m)+\alpha b\ge\bar c$. Thus $\underline b(e,m)$ is nonnegative and is the least implementing reward. Since it is paid on a mass $\alpha e>0$ of items, it uniquely minimizes expenditure at each target.

\textit{Part (iii).} Subtracting the minimum expenditure from $(1-\rho)v(e,m)$ gives the platform's profit and recovers $\pi_{p,0}(m)$ at $e_0(m)$. At any common feasible target, $\sigma(e,m)$ strictly decreases in $\gamma_q(m)$, which is nonincreasing in separation by \eqref{eq:Gamma}.
\Halmos

\subsubsection*{Proof of Proposition~\ref{prop:two-candidates}.}\label{app:prop-two-candidates}
Expanding $(1-\rho)v^j(e,m)-\sigma(e,m)$ using \eqref{eq:Vbranches} and Proposition~\ref{prop:target}(ii) gives
\begin{equation}\label{eq:aj}
\eta^{\mathrm I}(m)\equiv\alpha\gamma_q(m)+(1-\rho)(1-\alpha)\delta_q,\qquad \eta^{\mathrm{II}}(m)\equiv\alpha\gamma_q(m)+\tfrac12(1-\rho)(1-\alpha)\delta_q.
\end{equation}
The platform's profit is the larger of the two branches. Each branch $\pi_p^j(e,m)$ has the strictly concave quadratic term $\eta^j(m)e-\bar ce^2$ and is uniquely maximized over $[e_0(m),1]$ by $e^j(m)$. Maximizing over $e$ and $j$ in either order gives the stated expression for $\pi_{p,\mathrm \sigma}(m)$, and the maximizing targets are exactly the $e^j(m)$ whose branches attain this value. Proposition~\ref{prop:target} gives the implementing reward.

\textit{Part (i).} If $m\le\ell$, then $\bar q(e)\ge m$, so branch $\mathrm I$ determines viewing and profit. Thus $e^{\mathrm I}(m)$ uniquely maximizes profit, and $\eta^{\mathrm I}(m)=\delta_q(1-\rho+\rho\alpha)$. If $\bar e<1$, the optimal reward is positive exactly when $\eta^{\mathrm I}(m)/(2\bar c)>\bar e$, or $\rho<1/(1+\alpha)$.

\textit{Part (ii).} If $m\ge h$, then $\bar q(e)\le m$, so branch $\mathrm{II}$ determines profit. The target is $e^{\mathrm{II}}(m)$ with $e_0(m)=\bar e/2$ and $\eta^{\mathrm{II}}(m)=\delta_q(1-\rho+\rho\alpha)/2$, both independent of $m$.
\Halmos

\subsubsection*{Proof of Theorem~\ref{thm:joint}.}\label{app:thm-joint}
Proposition~\ref{prop:target} reduces the choice to separation and target at the minimum reward. Proposition~\ref{prop:two-candidates} gives $\pi_{p,\mathrm \sigma}$ and the optimal targets at each separation. Let $\pi_{p,\mathrm \sigma}^j(m)=\pi_p^j(e^j(m),m)$, so $\pi_{p,\mathrm \sigma}=\max_j\pi_{p,\mathrm \sigma}^j$ is continuous by continuity of its two branches. As in Theorem~\ref{thm:regimes}, extend the formula to all $m\ge0$ to define the threshold.

\textit{Part (ii).} If $m\le \ell$, then $\gamma_q(m)=\delta_q$, $e_0(m)=\bar e$, and $v(e,m)=\bar q(e)$, so $\pi_p(e,m)$ does not depend on $m$, and $\pi_{p,\mathrm \sigma}$ is constant on $[0,\ell]$. If $m\ge h$, the proof of Proposition~\ref{prop:two-candidates}(ii), $d(\ell,m)=\frac12(\ell+m)$, and $\eta^{\mathrm{II}}(m)=\frac12\delta_q(1-\rho+\rho\alpha)$ give $\pi_{p,\mathrm \sigma}(m)-\tfrac12(1-\rho)(\ell+m)=\max_{e\in[\bar e/2,1]}[\tfrac12\delta_q(1-\rho+\rho\alpha)e-\bar ce^2]$. The maximum is independent of $m$, so the slope is $\frac12(1-\rho)$.

Let $m=\ell+x$ with $x\in[0,\delta_q]$. Then $d(\ell,m)=\ell+\frac12x$, $\gamma_q(m)=\delta_q-\frac12x$, and $e_0(m)=\bar e[1-x/(2\delta_q)]$, so $v^{\mathrm I}(0,m)=\ell+\tfrac12\alpha x$, $v^{\mathrm{II}}(0,m)=\ell+\tfrac12x$, and $\eta^j(m)=\eta^j(\ell)-\tfrac12\alpha x$. The branch value is $\pi_{p,\mathrm \sigma}^j(m)=(1-\rho)v^j(0,m)+\max_{e\in[e_0(m),1]}[\eta^j(m)e-\bar ce^2]$, where the maximum is attained at $e^j(m)=[\eta^j(m)/(2\bar c)]_{e_0(m)}^1$. Because $\eta^j(m)/(2\bar c)-e_0(m)$ and $\eta^j(m)/(2\bar c)-1$ are affine in $x$, $[0,\delta_q]$ is the union of at most three intervals on which $e^j(m)$ equals $\eta^j(m)/(2\bar c)$, $e_0(m)$, or $1$. On these intervals, the maximum equals $\eta^j(m)^2/(4\bar c)$, $\eta^j(m)e_0(m)-\bar ce_0(m)^2$, or $\eta^j(m)-\bar c$, which are quadratic in $x$ with leading coefficients $\alpha^2/(16\bar c)$, $\rho(1-\rho)\alpha^2/(4\bar c)$, and $0$; hence $\pi_{p,\mathrm \sigma}^j$ is convex on each interval. Because $\partial\eta^j/\partial x=-\frac12\alpha$ and $\partial e_0/\partial x=-\rho\alpha/(2\bar c)$, the derivative of $\pi_{p,\mathrm \sigma}^j$ with respect to $x$ in the interior of each interval is
\begin{equation}\label{eq:B-deriv}
(1-\rho)\frac{\partial v^j(0,m)}{\partial x}-\tfrac12\alpha e^j(m)+\frac{\rho\alpha}{2\bar c}\big[2\bar ce_0(m)-\eta^j(m)\big]\mathbf 1\{e^j(m)=e_0(m)\}.
\end{equation}
At an interior switch, $e^j(m)=\eta^j(m)/(2\bar c)$, so the last term vanishes and the one-sided derivatives agree. A continuously differentiable function that is convex on each of finitely many adjacent intervals is convex. Hence $\pi_{p,\mathrm \sigma}^j$, and therefore $\pi_{p,\mathrm \sigma}$, is convex on $[\ell,h]$.

It remains to show that the left derivative of $\pi_{p,\mathrm \sigma}$ at $h$ is at most $\frac12(1-\rho)$, the slope on $[h,\infty)$; as in Step~2 of the proof of Theorem~\ref{thm:regimes}, $\pi_{p,\mathrm \sigma}$ is then convex on $[\ell,\infty)$. Let $e_h$ be an optimal target at $m=h$, and let $m<h$. Equations~\eqref{eq:d} and~\eqref{eq:V} give that $v(e,\cdot)$ is nondecreasing and $\frac12$-Lipschitz. The premium $\gamma_q$ is nonincreasing by \eqref{eq:Gamma}. If $e_h>e_0(h)$, then $e_h\ge e_0(m)$ for $m$ close to $h$, so $\pi_{p,\mathrm \sigma}(m)\ge\pi_p(e_h,m)\ge\pi_p(e_h,h)-\frac12(1-\rho)(h-m)=\pi_{p,\mathrm \sigma}(h)-\frac12(1-\rho)(h-m)$. If $e_h=e_0(h)$, then $\pi_{p,\mathrm \sigma}(h)=\pi_{p,0}(h)$, whereas $\pi_{p,\mathrm \sigma}(m)\ge\pi_{p,0}(m)$ because a zero reward is feasible; by Step~2 of the proof of Theorem~\ref{thm:regimes}, the left derivative of $\pi_{p,0}=(1-\rho)v_0$ at $h$ is $(1-\rho)[\frac12-\frac14(1+\alpha)\bar e]\le\frac12(1-\rho)$. In both cases, the left derivative of $\pi_{p,\mathrm \sigma}$ at $h$ is at most $\frac12(1-\rho)$.

\textit{Part (iii).} If $\alpha<1$, then $v^{\mathrm{II}}(e,\ell)=v^{\mathrm I}(e,\ell)-\frac12(1-\alpha)\delta_q e$, so $\pi_{p,\mathrm \sigma}^{\mathrm{II}}(\ell)<\pi_{p,\mathrm \sigma}^{\mathrm I}(\ell)$ because $e^{\mathrm{II}}(\ell)\ge\bar e>0$, and, by continuity, $\pi_{p,\mathrm \sigma}=\pi_{p,\mathrm \sigma}^{\mathrm I}$ on a right neighborhood of $\ell$; if $\alpha=1$, the two branches coincide. Hence the right derivative $\pi_{p,\mathrm \sigma}'(\ell^+)$ is that of $\pi_{p,\mathrm \sigma}^{\mathrm I}$, obtained by taking $x\downarrow0$ in \eqref{eq:B-deriv} with $\partial v^{\mathrm I}(0,m)/\partial x=\frac12\alpha$, $\eta^{\mathrm I}(\ell)=\delta_q(1-\rho+\rho\alpha)$, and $\rho\alpha/(2\bar c)=\bar e/(2\delta_q)$.

If $\rho\ge1/(1+\alpha)$, then $\eta^{\mathrm I}(\ell)\le2\rho\alpha\delta_q=2\bar c\bar e$, so $e^{\mathrm I}(\ell)=\bar e$. The right derivative is $\tfrac12(1-\rho)\alpha-\tfrac12\alpha\bar e+\tfrac12\bar e(\rho\alpha+\rho-1)$, which equals $\tfrac12(1-\rho)[\alpha-(1+\alpha)\bar e]$. It is negative if and only if $\bar e>\alpha/(1+\alpha)$, that is, $\bar c<(1+\alpha)\rho\delta_q=\hat c_\sigma$. If $\rho<1/(1+\alpha)$, then $\eta^{\mathrm I}(\ell)>2\bar c\bar e$, so $\eta^{\mathrm I}(m)/(2\bar c)>e_0(m)$ near $m=\ell$, the last term of \eqref{eq:B-deriv} vanishes near $x=0$, $e^{\mathrm I}(\ell)=\min\{\eta^{\mathrm I}(\ell)/(2\bar c),1\}$, and $\pi_{p,\mathrm \sigma}'(\ell^+)=\tfrac12\alpha\big[1-\rho-e^{\mathrm I}(\ell)\big]$. Because $1-\rho<1$, this is negative if and only if $\eta^{\mathrm I}(\ell)/(2\bar c)>1-\rho$, that is, $\bar c<\hat c_\sigma$.

Let $\varphi_\sigma(p)\equiv\pi_{p,\mathrm \sigma}(p)-\pi_{p,\mathrm \sigma}(\ell)$ for $p\ge \ell$. By part (ii), $\varphi_\sigma$ is continuous and convex on $[\ell,\infty)$, $\varphi_\sigma(\ell)=0$, and $\varphi_\sigma(p)\to\infty$ as $p\to\infty$. If $\bar c<\hat c_\sigma$, then $\varphi_\sigma'(\ell^+)<0$, and the argument in Step~4 of the proof of Theorem~\ref{thm:regimes} shows that $\varphi_\sigma$ has a unique zero $p_\sigma^*>\ell$, with $\varphi_\sigma<0$ on $(\ell,p_\sigma^*)$ and $\varphi_\sigma>0$ on $(p_\sigma^*,\infty)$. If $\bar c>\hat c_\sigma$, then $\varphi_\sigma'(\ell^+)>0$, and convexity gives $\varphi_\sigma(p)\ge\varphi_\sigma'(\ell^+)(p-\ell)>0$ for $p>\ell$. If $\bar c=\hat c_\sigma$, then $\varphi_\sigma'(\ell^+)=0$ and $e^{\mathrm I}(\ell)<1$, because $e^{\mathrm I}(\ell)=\bar e=\alpha/(1+\alpha)$ in the first case and $e^{\mathrm I}(\ell)=1-\rho$ in the second. On a right neighborhood of $\ell$, $e^{\mathrm I}(m)$ then equals either $e_0(m)$ or $\eta^{\mathrm I}(m)/(2\bar c)$, so $\pi_{p,\mathrm \sigma}^{\mathrm I}$ is a quadratic in $x$ with zero linear term and positive leading coefficient. Hence $\varphi_\sigma(p)\ge\pi_{p,\mathrm \sigma}^{\mathrm I}(p)-\pi_{p,\mathrm \sigma}^{\mathrm I}(\ell)>0$ for $p$ close to $\ell$, and convexity with $\varphi_\sigma(\ell)=0$ extends $\varphi_\sigma>0$ to $(\ell,\infty)$.

\textit{Part (i).} If $p\le \ell$, part (ii) gives $\pi_{p,\mathrm \sigma}(m)=\pi_{p,\mathrm \sigma}(\ell)$ for every $m\in[0,p]$, and full disclosure attains it. Let $p>\ell$. By part (ii), $\pi_{p,\mathrm \sigma}$ is constant on $[0,\ell]$ and convex on $[\ell,p]$, so $\max_{m\in[0,p]}\pi_{p,\mathrm \sigma}(m)=\max\{\pi_{p,\mathrm \sigma}(\ell),\pi_{p,\mathrm \sigma}(p)\}$, attained by the better policy with its reward from Proposition~\ref{prop:two-candidates}.

\textit{Selection.} All $m\le\ell$ share the unique optimal target $e^{\mathrm I}(\ell)$. If $p\le\ell$, full disclosure is most informative and is selected. For $p>\ell$, strict endpoint comparisons select the same separations as in Step~3 of the proof of Theorem~\ref{thm:regimes}, using the chord bound for $\pi_{p,\mathrm \sigma}$. At a tie, part (iii) gives $p=p_\sigma^*$ and strict inequality for interior $m\in(\ell,p)$. Moreover, \eqref{eq:Gamma} and \eqref{eq:aj} give $e_0(p)<\bar e$ and $\eta^j(p)<\eta^{\mathrm I}(\ell)$ for both branches. Thus every full-disclosure target is at most $e^{\mathrm I}(\ell)$, and equality requires both to be one, by the truncation formula for $e^j$. If full disclosure attains that common target, it is selected as most informative. Otherwise, the cap is most informative among the experiments attaining the largest target.
\Halmos

\subsubsection*{Proof of Corollary~\ref{cor:replace}.}\label{app:cor-replace}
For $\rho<1/(1+\alpha)$, \eqref{eq:cR} gives $\hat c_\sigma-(1+\alpha)\rho\delta_q=\delta_q(1-2\rho)[1-\rho(1+\alpha)]/[2(1-\rho)]$. The sign is therefore the sign of $1-2\rho$. Theorems~\ref{thm:regimes} and \ref{thm:joint} give parts (i) and (ii) by comparing $\bar c$ to the two cutoffs. The condition $h+\ell<1$ ensures a feasible interval above $\ell$.

\textit{Part (iii).} For $\rho\ge1/(1+\alpha)$, the two cost cutoffs coincide, and Proposition~\ref{prop:two-candidates}(i) gives the optimal target $\bar e$ at the cap, with zero reward. Therefore $\pi_{p,\mathrm \sigma}(p_0^*)\ge\pi_{p,0}(p_0^*)=\pi_{p,0}(\ell)=\pi_{p,\mathrm \sigma}(\ell)$. By Theorem~\ref{thm:joint}(iii), $p_\sigma^*\le p_0^*$.
\Halmos

\subsubsection*{Proof of Corollary~\ref{cor:redundant}.}\label{app:cor-redundant}
Apply the derivative bound in the proof of Theorem~\ref{thm:joint-finite}(iii) to a point mass at $m$. It gives the unique profit-maximizing target $e_0(m)$ and reward zero for every binary experiment. The policy choice then follows from Theorem~\ref{thm:regimes}.
\Halmos

\subsubsection*{Proof of Proposition~\ref{prop:stakeholders}.}\label{app:prop-stakeholders}
Fix $m$, and regard $v$, $w_v$, $\sigma$, $\pi_p$, $\pi_c$, and $w$ as functions of $e\in[e_0(m),1]$. By Step~1 of the proof of Theorem~\ref{thm:regimes},
\begin{equation}\label{eq:B-Vsplit}
v(e,m)=\alpha d(\ell,m)+(1-\alpha)d(\bar q(e),m)+\alpha\gamma_q(m)e.
\end{equation}
By \eqref{eq:d}, $d(\cdot,m)$ is convex with slopes in $\{\frac12,1\}$, so \eqref{eq:B-Vsplit} gives $v'_\pm\ge\alpha\gamma_q(m)+\frac12(1-\alpha)\delta_q$.

\textit{Part (i).} By the proof of Proposition~\ref{prop:welfare}, $\psi$ is continuously differentiable, with $\psi_y(y,m)=\frac12(y+m)+\frac12(y-m)^+>0$ for $y>0$. Hence $\psi(h,m)>\psi(\ell,m)$, and, by \eqref{eq:C}, $\partial w_v(e,m)/\partial e=\alpha[\psi(h,m)-\psi(\ell,m)]+(1-\alpha)\delta_q\,\psi_y(\bar q(e),m)>0$, so $w_v$ is continuously differentiable and strictly increasing in $e$.

By the proof of Proposition~\ref{prop:target}, a creator of quality $q$ expects $\alpha d(q,m)+(1-\alpha)d(\bar q(e),m)$ views, and the reward $\underline b(e,m)$ implements $e$ with the cutoff $c_0(m)+\alpha\underline b(e,m)=\bar ce$. A creator with cost $c$ therefore invests if and only if $c\le\bar ce$, up to a null set of indifferent creators, and earns
\begin{equation}\label{eq:B-Uc}
\rho\big[\alpha d(\ell,m)+(1-\alpha)d(\bar q(e),m)\big]+\big(\bar ce-c\big)^+.
\end{equation}
The first term is nondecreasing in $e$, and strictly increasing if $\alpha<1$. The second is nondecreasing in $e$, and strictly larger at $e'>e$ than at $e$ if $c<\bar ce'$. Integrating \eqref{eq:B-Uc} over $c$, which is uniformly distributed on $[0,\bar c]$, gives aggregate creator profit $\rho[v(e,m)-\alpha\gamma_q(m)e]+\frac12\bar ce^2$, which equals $\pi_c(e,m)=\rho v(e,m)+\sigma(e,m)-K(e)$ by Proposition~\ref{prop:target}(ii) and the uniform-cost formula for $K$. The first term is nondecreasing in $e$, and $\frac12\bar ce^2$ is strictly increasing on $[0,1]$. Hence $\pi_c$ is strictly increasing in $e$.

\textit{Part (ii).} Apply the profit and surplus comparison in the proof of Proposition~\ref{prop:general-welfare}(ii) to $\nu$ concentrated at $m$ and uniform costs. Part~(i) gives the strict viewer and aggregate creator gains if $e_{p}>e_0(m)$.

\textit{Part (iii).} With uniform costs, apply the target comparison for Proposition~\ref{prop:general-welfare}(ii) to a point mass at $m$.

\textit{Part (iv).} The differentiability argument for \eqref{eq:W-gap-nu} in Appendix~\ref{app:additional-proofs} applies to $\nu$ concentrated at $m$. Taking $f=1/\bar c$ in that equation gives
\begin{equation}\label{eq:W-gap}
\frac{\partial w(e_{p},m)}{\partial e}=\frac{\partial w_v(e_{p},m)}{\partial e}+\rho(1-\alpha)\delta_q\,\frac{\partial d(\bar q(e_{p}),m)}{\partial y}+\bar ce_{p}>0,
\end{equation}
Here $\partial d(y,m)/\partial y$ is $1$ for $y>m$ and $\frac12$ for $y<m$. The differentiability argument ensures $\bar q(e_p)\ne m$ when $\alpha<1$. When $\alpha=1$, the middle term is omitted.
\Halmos

\subsubsection*{Proof of Proposition~\ref{prop:benchmark}.}\label{app:prop-benchmark}
The proof of Proposition~\ref{prop:general-welfare}(iii) applies to binary symmetric experiments and uniform costs, yielding full disclosure and the minimum reward for $e_w$.

Let $\hat e=(p-\ell)/\delta_q$. By \eqref{eq:d} and \eqref{eq:psi}, the unaudited viewing and surplus terms are affine and quadratic, respectively, in $e$ on either side of $\hat e$. The audit terms are affine and $K$ is quadratic, so $w(\cdot,p)$ is quadratic on the two intervals. Both derivatives contain $\alpha[\psi(h,p)-\psi(\ell,p)+\gamma_q(p)]-\bar ce$. The remaining term is $(1-\alpha)\delta_q[1+\bar q(e)]$ above $\hat e$ and $\tfrac12(1-\alpha)\delta_q[1+\bar q(e)+p]$ below. Both affine derivatives have strictly positive intercepts, since $\alpha>0$, $\gamma_q(p)>0$, and $\psi(h,p)>\psi(\ell,p)$. Neither derivative can vanish identically. Thus the feasible interval endpoints, including the kink if feasible, and any interior stationary points form the required finite candidate set.
\Halmos


\textit{Accounting for finite experiments.} The proofs below use Lemma~\ref{lem:reduction}. For separation distribution $\nu$, use $v(e,\nu)$ and $K(e)$ from Section~\ref{sec:model}. The following formulas give the cutoff and share without rewards, surplus accounting, and payoffs when each feasible target $e\in[e_0(\nu),1]$ is implemented at its minimum reward.
\begin{equation}\label{eq:nu-defs}
\begin{gathered}
\gamma_q(\nu)\equiv\mathbb{E}_{M\sim\nu}[\gamma_q(M)],\qquad c_0(\nu)\equiv\rho\alpha\gamma_q(\nu),\qquad e_0(\nu)\equiv F(c_0(\nu)),\\
w_v(e,\nu)\equiv\mathbb{E}_{M\sim\nu}[w_v(e,M)],\\
w(e,\nu)\equiv w_v(e,\nu)+v(e,\nu)-K(e),\qquad v_0(\nu)\equiv v(e_0(\nu),\nu),\qquad \pi_{p,0}(\nu)\equiv(1-\rho)v_0(\nu),\\
\underline b(e,\nu)\equiv\frac{F^{-1}(e)-c_0(\nu)}{\alpha},\qquad \sigma(e,\nu)\equiv e\big[F^{-1}(e)-c_0(\nu)\big],\\
\pi_p(e,\nu)\equiv(1-\rho)v(e,\nu)-\sigma(e,\nu),\qquad \pi_c(e,\nu)\equiv\rho v(e,\nu)+\sigma(e,\nu)-K(e).
\end{gathered}
\end{equation}
When $\nu$ concentrates on one separation $m$, write $m$ in place of $\nu$.

\subsubsection*{Proof of Theorem~\ref{thm:general}.}\label{app:thm-general}
\textit{Part (i).} Apply Lemma~\ref{lem:reduction}(i) and (ii) at $b=0$.

\textit{Part (ii).} When $p\le\ell$, every separation lies in $[0,\ell]$, where \eqref{eq:Gamma} gives $\gamma_q=\delta_q$ and \eqref{eq:d} gives $d(y,m)=y$ for each posterior mean quality. Hence every experiment gives $e_0=\bar e$ and $v_0=\bar q(\bar e)$.

\textit{Part (iii).} Let $p>\ell$ and use $\gamma$ and $\nu_t$ from Lemma~\ref{lem:reduction}(iii). \textit{Step 1: Maximum profit.} The reduction preserves $e_0$, so
\begin{equation}\label{eq:C1-red}
v_0(\nu)\le v_0(\nu_\gamma).
\end{equation}
Strict convexity in Lemma~\ref{lem:reduction}(iv) gives
\begin{equation}\label{eq:C1-bound}
v_0(\nu_\gamma)\le(1-\gamma)v_0(\ell)+\gamma v_0(p),
\end{equation}
strictly if $0<\gamma<1$. Thus the cap or full disclosure attains the maximum $\max\{v_0(\ell),v_0(p)\}$.

\textit{Step 2: Optimal experiments.} By Lemma~\ref{lem:reduction}(iii), $\gamma=0$ exactly when every separation is at most $\ell$; these experiments attain $v_0(\ell)$ by the argument in part (ii). If $\gamma=1$, equality in \eqref{eq:C1-red} holds exactly when every signal has separation $p$, that is, reveals the stance. By \eqref{eq:ms}, the condition for $\gamma=0$ is the posterior interval in the theorem. No other experiment is optimal by \eqref{eq:C1-bound}. If one endpoint yields higher viewing, only its class is optimal; at a tie both classes are optimal.

\textit{Step 3: Selection.} Full disclosure Blackwell dominates every experiment, since a signal can be drawn from $\Pi(\cdot\mid t_c)$ once $t_c$ is revealed. Every stance-revealing experiment is Blackwell equivalent to full disclosure. Every experiment with $\gamma=0$ is a garbling of the cap by Lemma~\ref{lem:reduction}(v). If both endpoint classes are optimal, $e_0(p)<e_0(\ell)=\bar e$, so the cap is selected. The cap is also selected when it yields higher viewing. Full disclosure is selected otherwise, including when $p\le\ell$. The endpoint comparison is that of Theorem~\ref{thm:regimes}.
\Halmos

\subsubsection*{Proof of Theorem~\ref{thm:joint-finite}.}\label{app:thm-joint-finite}
Costs are uniform, so $F^{-1}(e)=\bar ce$, $e_0(\nu)=\bar e\,\gamma_q(\nu)/\delta_q$, and $\sigma(e,\nu)=e[\bar ce-\rho\alpha\gamma_q(\nu)]$. By Lemma~\ref{lem:reduction}(i), a policy whose experiment has distribution $\nu$ implements some $e\in[e_0(\nu),1]$ and earns at most $\pi_p(e,\nu)$, with equality if and only if its reward is $\underline b(e,\nu)$. The platform therefore maximizes $\pi_p(e,\nu)$ over $\nu$ and $e\in[e_0(\nu),1]$.

\textit{Part (i).} If $p\le \ell$, every experiment has $m(s_c)\le \ell$ for every $s_c$, so $\gamma_q(\nu)=\delta_q$, $e_0(\nu)=\bar e$, $v(e,\nu)=\bar q(e)=v(e,\ell)$, and $\pi_p(e,\nu)=\pi_p(e,\ell)$ for every $e$; the maximum is $\pi_{p,\mathrm \sigma}(\ell)$.

\textit{Part (ii).} Let $p>\ell$, fix $\nu$ and $e\in[e_0(\nu),1]$, and let $\gamma$ and $\nu_t$ be as in Lemma~\ref{lem:reduction}(iii). Because $e_0(\nu_t)=\bar e\{1-t[\delta_q-\gamma_q(p)]/\delta_q\}$ is continuous and strictly decreasing in $t$, the set of $t\in[0,1]$ with $e_0(\nu_t)\le e$ is an interval $[\underline t,1]$ that contains $\gamma$, where $\underline t=0$ if $e\ge\bar e$ and $e_0(\nu_{\underline t})=e$ otherwise. For fixed $e$, $v(e,\nu_t)$ and $\sigma(e,\nu_t)$ are affine in $t$, and so is $\pi_p(e,\nu_t)$. Lemma~\ref{lem:reduction}(iii) therefore gives
\begin{equation}\label{eq:B-bound}
\pi_p(e,\nu)\le\pi_p(e,\nu_\gamma)\le\max\{\pi_p(e,\nu_{\underline t}),\pi_p(e,p)\}.
\end{equation}
Here $\pi_p(e,p)\le\pi_{p,\mathrm \sigma}(p)$. If $\underline t=0$, then $\pi_p(e,\nu_{\underline t})=\pi_p(e,\ell)\le\pi_{p,\mathrm \sigma}(\ell)$. If $\underline t>0$, the target $e=e_0(\nu_{\underline t})$ is implemented without a reward, so $\pi_p(e,\nu_{\underline t})=\pi_{p,0}(\nu_{\underline t})\le\max\{\pi_{p,0}(\ell),\pi_{p,0}(p)\}$ by Lemma~\ref{lem:reduction}(iv), with strict inequality if $\underline t<1$; moreover, $\pi_{p,0}(m)\le\pi_{p,\mathrm \sigma}(m)$ because a zero reward is feasible. Hence every policy earns at most $\pi_p^*\equiv\max\{\pi_{p,\mathrm \sigma}(\ell),\pi_{p,\mathrm \sigma}(p)\}$, which the better of the cap and full disclosure attains with its reward in Proposition~\ref{prop:two-candidates}.

\textit{Part (iii).} Let $1-\rho\le\alpha/2$, so that $\rho\ge1/2$, and fix a finite experiment with distribution $\nu$. Averaging \eqref{eq:B-Vsplit} over $\nu$ gives
\begin{equation}\label{eq:B-Vsplit-nu}
v(e,\nu)=\mathbb{E}_{M\sim\nu}\big[\alpha d(\ell,M)+(1-\alpha)d(\bar q(e),M)\big]+\alpha\gamma_q(\nu)e.
\end{equation}
By \eqref{eq:d}, the right derivative of $d$ in $y$ is at most $1$. For $e\in(e_0(\nu),1)$, $\bar ce>c_0(\nu)$, so \eqref{eq:B-Vsplit-nu} and \eqref{eq:nu-defs} give
\begin{equation*}
\begin{aligned}
\partial_e^+\pi_p(e,\nu)&\le(1-\rho)\big[\alpha\gamma_q(\nu)+(1-\alpha)\delta_q\big]-2\bar ce+\rho\alpha\gamma_q(\nu)\\
&<(1-2\rho)\alpha\gamma_q(\nu)+(1-\rho)(1-\alpha)\delta_q\le\delta_q\big(1-\rho-\tfrac12\alpha\big)\le0,
\end{aligned}
\end{equation*}
where the third inequality uses $1-2\rho\le0$ and $\gamma_q(\nu)\ge\frac12\delta_q$. Hence $\pi_p(\cdot,\nu)$ is strictly decreasing on $[e_0(\nu),1]$, so the unique optimal target is $e_0(\nu)$, and the zero reward is the unique reward that implements it at minimum expenditure. If $e_0(\nu)=1$, any positive reward leaves $e=1$ and strictly increases expenditure, so zero reward remains uniquely optimal.

\textit{Selection.} If $p\le \ell$, every experiment yields $\pi_p(e,\ell)$ at each target, which, on $[\bar e,1]$, equals $\pi_p^{\mathrm I}(e,\ell)$ and has the unique maximizer $e^{\mathrm I}(\ell)$. Full disclosure Blackwell dominates every experiment by Step~3 of the proof of Theorem~\ref{thm:general}, so the selection rule picks it. Let $p>\ell$, and let a policy with distribution $\nu$ and target $e$ earn $\pi_p^*$. Then \eqref{eq:B-bound} holds with equalities, so $\pi_p(e,\nu_\gamma)=\pi_p^*$. Because $\pi_p(e,\nu_t)$ is affine in $t$ on $[\underline t,1]$, $\pi_p(e,\nu_{\underline t})<\pi_p^*$ if $0<\underline t<1$, and $\pi_p(e,p)\le\pi_p^*$, one of the following holds: (a) $\gamma=0$ and $\pi_p(e,\ell)=\pi_p^*$; (b) $\gamma=1$ and $\pi_p(e,p)=\pi_p^*$; (c) $0<\gamma<1$, $\underline t=0$, and $\pi_p(e,\ell)=\pi_p(e,p)=\pi_p^*$. In case (a), $m(s_c)\le \ell$ for every $s_c$ by Lemma~\ref{lem:reduction}(iii), and $e=e^{\mathrm I}(\ell)$. In case (b), $\pi_p(e,\nu)=\pi_p(e,p)$ and $\sigma(e,\nu)=\sigma(e,p)$ give $v(e,\nu)=v(e,p)$, so $m(s_c)=p$ for every $s_c$ by Lemma~\ref{lem:reduction}(iii), and $e$ is an optimal target of full disclosure. In case (c), $e$ is an optimal target of both the cap and full disclosure.

If $\pi_{p,\mathrm \sigma}(\ell)>\pi_{p,\mathrm \sigma}(p)$, cases (b) and (c) are impossible, so every optimal policy induces $e^{\mathrm I}(\ell)$ and, by Lemma~\ref{lem:reduction}(v), is a garbling of the cap; the selection rule picks the cap. If $\pi_{p,\mathrm \sigma}(p)>\pi_{p,\mathrm \sigma}(\ell)$, cases (a) and (c) are impossible, so every optimal policy reveals the stance and uses an optimal target of full disclosure. These experiments are Blackwell equivalent to full disclosure by the same Step~3, so the selection rule picks full disclosure with its largest optimal target. If $\pi_{p,\mathrm \sigma}(\ell)=\pi_{p,\mathrm \sigma}(p)$, the proof of Theorem~\ref{thm:joint} shows that every optimal target of full disclosure is at most $e^{\mathrm I}(\ell)$, with equality only if both equal one. If one is not an optimal target of both, every optimal policy with the largest target $e^{\mathrm I}(\ell)$ is of type (a), and the selection rule picks the cap by Lemma~\ref{lem:reduction}(v). Otherwise, full disclosure with target one is optimal and more informative than every other experiment, so the selection rule picks it. In each case, the choice is that of Theorem~\ref{thm:joint}.
\Halmos

\subsubsection*{Proof of Theorem~\ref{thm:hazard}.}\label{app:thm-hazard}
Using the zero-reward outcomes in \eqref{eq:nu-defs}, for $x\in[0,\delta_q]$ let $\tilde e(x)\equiv e_0(\ell+x)=F(\rho\alpha\delta_q-\frac12\rho\alpha x)$, which is continuous and strictly decreasing, with $\tilde e(0)=e_0(\ell)\in(0,1)$ because $0<\rho\alpha\delta_q<\bar c$. Since $d(\ell,\ell+x)=\ell+\frac12x$ and $\gamma_q(\ell+x)=\delta_q-\frac12x$, \eqref{eq:Vbranches} gives
\begin{equation}\label{eq:V0-branches}
\begin{aligned}
v_0(\ell+x)&=\max\big\{v^{\mathrm I}(\tilde e(x),\ell+x),\,v^{\mathrm{II}}(\tilde e(x),\ell+x)\big\},\\
v^{\mathrm I}(\tilde e(x),\ell+x)&=\ell+\big(\delta_q-\tfrac12\alpha x\big)\tilde e(x)+\tfrac12\alpha x,\\
v^{\mathrm{II}}(\tilde e(x),\ell+x)&=\ell+\big[\tfrac12(1+\alpha)\delta_q-\tfrac12\alpha x\big]\tilde e(x)+\tfrac12x,
\end{aligned}
\end{equation}
and the second branch exceeds the first by $\frac12(1-\alpha)[x-\delta_q\tilde e(x)]$. The function $x-\delta_q\tilde e(x)$ is continuous and strictly increasing, negative at $x=0$, and positive at $x=\delta_q$ because $\tilde e(\delta_q)=F(\frac12\rho\alpha\delta_q)<1$. Let $\bar x\in(0,\delta_q)$ be its zero; on $[0,\bar x]$, $v_0(\ell+x)=v^{\mathrm I}(\tilde e(x),\ell+x)$.

\textit{Part (i).} Because $f$ is continuous at $c_0(\ell)\in(0,\bar c)$, $F$ is differentiable there with derivative $f(c_0(\ell))$, so $\tilde e$ has the right derivative $-\frac12\rho\alpha f(c_0(\ell))$ at $x=0$. Differentiating $v^{\mathrm I}(\tilde e(x),\ell+x)$ from the right at $x=0$ gives $\frac12\alpha-\frac12\alpha e_0(\ell)-\frac12\rho\alpha\delta_q f(c_0(\ell))$.

\textit{Part (ii).} \textit{Step 1: Reduction.} Let $\ell<p\le \ell+\bar x$, and fix an experiment with distribution $\nu$, so that $m(s_c)\in[0,p]$ for every $s_c$. Let $\bar m\equiv \ell+\mathbb{E}_{M\sim\nu}[(M-\ell)^+]\in[\ell,p]$. Because $p<h$, $\gamma_q(m)=\delta_q-\frac12(m-\ell)^+$ on $[0,p]$, so $\gamma_q(\nu)=\gamma_q(\bar m)$ and $e_0(\nu)=e_0(\bar m)=\tilde e(\bar m-\ell)$. Since $\tilde e$ is decreasing and $p-\ell\le\bar x$, $\bar q(e_0(\nu))=\ell+\delta_q\tilde e(\bar m-\ell)\ge \ell+\delta_q\tilde e(p-\ell)\ge p$. Hence every $m\le p$ satisfies $m<h$ and $m\le \bar q(e_0(\nu))$, so substituting \eqref{eq:d} into \eqref{eq:V} gives $v(e_0(\nu),m)=\bar q(e_0(\nu))+\frac12\alpha[1-e_0(\nu)](m-\ell)^+$. Taking expectations under $\nu$,
\begin{equation}\label{eq:hazard-red}
v_0(\nu)=\bar q(\tilde e(\bar m-\ell))+\tfrac12\alpha\big[1-\tilde e(\bar m-\ell)\big](\bar m-\ell)=v_0(\bar m).
\end{equation}

\textit{Step 2: Monotonicity near $\ell$.} For $0\le x_1<x_2\le\bar x$,
\begin{equation*}
v_0(\ell+x_2)-v_0(\ell+x_1)=\big(\delta_q-\tfrac12\alpha x_2\big)\big[\tilde e(x_2)-\tilde e(x_1)\big]+\tfrac12\alpha(x_2-x_1)\big[1-\tilde e(x_1)\big].
\end{equation*}
Here $\tilde e(x_1)-\tilde e(x_2)$ is the integral of $f$ over $[c_0(\ell)-\frac12\rho\alpha x_2,c_0(\ell)-\frac12\rho\alpha x_1]$, an interval of length $\frac12\rho\alpha(x_2-x_1)$ contained in $[c_0(\ell)-\frac12\rho\alpha x_2,c_0(\ell)]$. Because $f$ is continuous at $c_0(\ell)$, $[\tilde e(x_1)-\tilde e(x_2)]/(x_2-x_1)$ converges to $\frac12\rho\alpha f(c_0(\ell))$ as $x_2\downarrow0$, uniformly in $x_1\in[0,x_2)$. Together with the continuity of $\tilde e$ at $0$, this shows that $[v_0(\ell+x_2)-v_0(\ell+x_1)]/(x_2-x_1)$ converges to $v_0'(\ell^+)$ in the same sense. Hence, if $v_0'(\ell^+)\ne0$, there is $\hat x\in(0,\bar x]$ such that $v_0$ is strictly decreasing on $[\ell,\ell+\hat x]$ if $v_0'(\ell^+)<0$ and strictly increasing there if $v_0'(\ell^+)>0$. Because $1-e_0(\ell)>0$, part (i) shows that $v_0'(\ell^+)<0$ if the ratio in part (ii) exceeds one and $v_0'(\ell^+)>0$ if it is below one.

\textit{Step 3: Optimal experiments.} Because $h+\ell<1$, the interval $(\ell,\min\{\ell+\hat x,1-h\}]$ is nonempty; let $p$ lie in it. If $v_0'(\ell^+)<0$, \eqref{eq:hazard-red} and Step~2 give $v_0(\nu)=v_0(\bar m)\le v_0(\ell)$, with equality if and only if $\bar m=\ell$, that is, $m(s_c)\le \ell$ for every $s_c$, because each signal has positive probability. The cap attains $v_0(\ell)$. By \eqref{eq:ms} and $\beta_c=\frac12(1+\ell/p)$, $m(s_c)\le \ell$ if and only if $1-\beta_c\le\Pr(T_c=+1\mid S_c=s_c)\le\beta_c$. Every such experiment induces $e_0(\ell)$ and, by Lemma~\ref{lem:reduction}(v), is a garbling of the cap, so the selection rule picks the cap. If $v_0'(\ell^+)>0$, then $v_0(\nu)=v_0(\bar m)\le v_0(p)$, with equality if and only if $\bar m=p$. Because $(m-\ell)^+\le p-\ell$ for $m\le p$, with equality only at $m=p$, $\bar m=p$ if and only if $m(s_c)=p$ for every $s_c$, that is, each signal reveals the stance. As in Step~3 of the proof of Theorem~\ref{thm:general}, the selection rule then picks full disclosure.

\textit{Part (iii).} Convexity of $F$ on $[\frac12\rho\alpha\delta_q,\rho\alpha\delta_q]$ makes $\tilde e$ convex on $[0,\delta_q]$. In each branch of \eqref{eq:V0-branches}, the coefficient of $\tilde e$ is positive and strictly decreasing on this interval. Since $\tilde e$ is also strictly decreasing, the product is strictly convex by the argument in Lemma~\ref{lem:reduction}(iv). Both branches and their maximum are therefore strictly convex on $[\ell,h]$. For $m\ge h$, $\gamma_q(m)=\frac12\delta_q$, so $e_0(m)=e_0(h)$, and $\bar q(e_0(h))\le h\le m$. By \eqref{eq:d}, $d(y,m)=(y+m)/2$ for all three posterior means, so \eqref{eq:V} gives $v_0(m)=\frac12[m+\bar q(e_0(h))]$, which is affine with slope $\frac12$. Near $x=\delta_q$, $x>\delta_q\tilde e(x)$, so the second branch in \eqref{eq:V0-branches} attains the maximum, and the left derivative of $v_0$ at $h$ is $\frac12-\frac12\alpha e_0(h)+\frac12\delta_q\tilde e'_-(\delta_q)\le\frac12$; here $\tilde e'_-(\delta_q)=-\frac12\rho\alpha F'_+(\frac12\rho\alpha\delta_q)$ is finite and nonpositive because $F$ is convex and nondecreasing on $[\frac12\rho\alpha\delta_q,\rho\alpha\delta_q]$. As in Step~2 of the proof of Theorem~\ref{thm:regimes}, $v_0$ is therefore convex on $[\ell,\infty)$.

Let $p>\ell$. Because $\gamma_q(p)\ge\frac12\delta_q$, $F$ is convex on $[\rho\alpha\gamma_q(p),\rho\alpha\delta_q]$, so $t\mapsto v_0(\nu_t)$ is strictly convex on $[0,1]$ by Lemma~\ref{lem:reduction}(iv). Steps~1 and~2 of the proof of Theorem~\ref{thm:general}(iii) use uniform costs only through this property and through the share of experiments with $m(s_c)\le \ell$ for every $s_c$, which here is $F(\rho\alpha\delta_q)=e_0(\ell)$, with total viewing $\bar q(e_0(\ell))=v_0(\ell)$. They therefore yield the maximum profit and the optimal experiments. Since $F$ is strictly increasing and $\gamma_q(p)<\delta_q$, we have $e_0(p)<e_0(\ell)$. Step~3 of that proof then gives the selection rule with $e_0(\ell)$ in place of $\bar e$.

Finally, let $\varphi(p)\equiv v_0(p)-v_0(\ell)$ for $p\ge \ell$. Then $\varphi$ is continuous and convex on $[\ell,\infty)$ and strictly convex on $[\ell,h]$, $\varphi(\ell)=0$, $\varphi'(\ell^+)=v_0'(\ell^+)$, and $\varphi(p)\to\infty$ as $p\to\infty$. By part (i), $v_0'(\ell^+)\ge0$ if and only if $\rho\delta_q f(c_0(\ell))\le1-e_0(\ell)$. At a nonnegative initial derivative, strict convexity gives positivity on $(\ell,h]$ and hence on $(\ell,\infty)$ by convexity. At a negative initial derivative, the secant argument in Step~4 of the proof of Theorem~\ref{thm:regimes} gives the unique threshold and the signs on either side. Under uniform costs, $\varphi$ is the function of that proof, so $p_0^*$ is given by \eqref{eq:pstar}.

\textit{The example in Section~\ref{sec:hazard}.} Here $\delta_q=0.45$, $\rho\alpha=0.72$, $c_0(\ell)=\frac{81}{250}<\bar c=0.66$, $F(c)=\frac{40}9c$ on $[0,0.18]$, and $F(c)=0.80+\frac5{12}(c-0.18)$ on $[0.18,0.66]$, so $f$ is continuous at $c_0(\ell)$. $h+p\le1$ holds because $h+p=1.00$. Since $p=h$, substituting \eqref{eq:d} into \eqref{eq:V} gives $v_0(m)=\bar q(e_0(m))+\frac12\alpha[1-e_0(m)](m-\ell)+\frac12(1-\alpha)[m-\bar q(e_0(m))]^+$ for $m\in[\ell,p]$. At $m=\ell$, $e_0(\ell)=F(\frac{81}{250})=0.86$, and $v_0(\ell)=\bar q(0.86)=\frac{437}{1000}$. At $m=0.45$, $c_0(m)=0.72(0.45-0.20)=0.18$, $e_0(m)=0.80$, and $\bar q(0.80)=0.41$, so $v_0(0.45)=0.41+\frac12\cdot0.90\cdot0.20\cdot0.40+\frac12\cdot0.10\cdot0.04=\frac{56}{125}$. At $m=p=0.50$, $c_0(p)=0.72\cdot\frac9{40}=\frac{81}{500}$, $e_0(p)=0.72$, and $\bar q(0.72)=\frac{187}{500}$, so $v_0(p)=\frac{187}{500}+\frac12\cdot0.90\cdot0.28\cdot0.45+\frac12\cdot0.10\cdot(0.50-\frac{187}{500})=\frac{437}{1000}$. Hence $v_0(0.45)-v_0(\ell)=v_0(0.45)-v_0(p)=\frac{11}{1000}>0$. The ratio in part (ii) is $0.80\cdot0.45\cdot\frac5{12}/0.14=\frac{15}{14}$.
\Halmos

\subsubsection*{Proof of Proposition~\ref{prop:general-welfare}.}\label{app:prop-general-welfare}
\textit{Part (i).} When every separation is at most $\ell$, \eqref{eq:Gamma} and Lemma~\ref{lem:reduction}(i) give $e=F(\rho\alpha\delta_q)$. At a signal of separation $m(s_c)$ and an audit outcome with mean quality $y$, \eqref{eq:d} and \eqref{eq:psi} give viewing $y$ and surplus $(y^2+m(s_c)^2)/2$. Conditional on these signals, the probability that the true stance agrees with the more likely stance is $(1+m(s_c)/p)/2$ by \eqref{eq:ms} and posterior independence. Thus the opposing viewers have viewing probability $y-m(s_c)$ with this probability, and $y+m(s_c)$ otherwise. Their expected mass of views is $(y-m(s_c)^2/p)/2$, also when $m(s_c)=0$. Averaging over the signals gives $v=\bar q(e)$, $w_v=w_v(e,0)+\mathbb{E}_{M\sim\nu}[M^2]/2$, and $\chi=\{\bar q(e)-\mathbb{E}_{M\sim\nu}[M^2]/p\}/2$. Adding $p\chi$ to $w_v$ gives the invariance.

\textit{Part (ii).} Fix $\nu$ and take derivatives with respect to $e$. By \eqref{eq:d} and \eqref{eq:B-Vsplit-nu}, viewing is convex, with $v'_\pm\ge\alpha\gamma_q(\nu)+\frac12(1-\alpha)\delta_q$.

\textit{Creator and viewer gains.} The positive derivative $\partial_e w_v(e,m)$ in the proof of Proposition~\ref{prop:stakeholders}(i) remains positive after averaging over $\nu$. The platform uses the minimum reward for its target, since any excess raises expenditure without changing viewing. At this reward, the investment cutoff is $F^{-1}(e)$ by Lemma~\ref{lem:reduction}(i), and a creator with cost $c$ earns
\begin{equation}\label{eq:B-Uc-nu}
\rho\,\mathbb{E}_{M\sim\nu}\big[\alpha d(\ell,M)+(1-\alpha)d(\bar q(e),M)\big]+\big(F^{-1}(e)-c\big)^+.
\end{equation}
Both terms are nondecreasing in $e$. If $e'>e$, the second strictly rises for the positive mass of creators with $c<F^{-1}(e')$. Hence aggregate creator profit is strictly increasing in $e$. The platform can implement $e_0(\nu)$ at zero reward, so at any platform-optimal target its profit is weakly higher than at $e_0(\nu)$. Adding viewer surplus and aggregate creator profit proves the ecosystem-surplus comparison.

\textit{Surplus-maximizing targets.} Because $w-\pi_p=w_v+\pi_c$ is strictly increasing and $e_{p}$ maximizes profit, every target below $e_{p}$ yields strictly less surplus. Thus $e_w\ge e_{p}$. If $e_{p}=e_0(\nu)<1$, then $F^{-1}(e_{p})=c_0(\nu)$, so the lower bound on $v'_+$ gives $w'_+(e_{p})\ge w_v'(e_{p})+(1-\rho)\alpha\gamma_q(\nu)>0$. For $e_0(\nu)<e_{p}<1$, monotonicity of $F^{-1}$ gives $\sigma(e_{p},\nu)-\sigma(e_{p}-\epsilon,\nu)\ge\epsilon[F^{-1}(e_{p}-\epsilon)-c_0(\nu)]$. Comparing profit at these two targets and taking $\epsilon\downarrow0$ yields $(1-\rho)v'_-(e_{p})\ge F^{-1}(e_{p})-c_0(\nu)$. Since $v'_+\ge v'_-$ and $K'=F^{-1}$, we obtain $w'_+(e_{p})\ge w_v'(e_{p})+\rho v'_-(e_{p})-c_0(\nu)>0$. Thus $e_w>e_{p}$ whenever $e_{p}<1$.

\textit{Part (iii).} Since $\gamma_q(\nu)\ge\gamma_q(p)$, full disclosure can implement every $e\ge e_0(\nu)$. At a fixed target, $d(y,\cdot)$ is nondecreasing by \eqref{eq:d} and $\psi(y,\cdot)$ is strictly increasing for $y>0$ by the derivative in the proof of Proposition~\ref{prop:welfare}. Averaging over signals and audit outcomes therefore gives $w(e,p)\ge w(e,\nu)$ by \eqref{eq:W} and \eqref{eq:nu-defs}, with equality exactly when every separation is $p$. The result follows by maximizing over $e\in[e_0(p),1]$.

\Halmos


\subsubsection*{Proof of Theorem~\ref{thm:two-separations}.}
\textit{Part (i).} Fix $e$. The convex hull of the compact curve $\{(\gamma_{q,G}(m),v_G(e,m)):m\in[0,p]\}$ is compact (Lemma~\ref{lem:outside-demand}(ii)(a)) and comprises precisely the pairs attainable by finite distributions. Thus its upper boundary $\bar v_G(e,\cdot)$ exists and is concave. At an interior premium $z$, take a supporting line at $(z,\bar v_G(e,z))$. Every point with positive weight in a convex representation of this pair lies on the line: the nonnegative vertical gaps from the line have weighted sum zero. If one point has premium $z$, it alone attains the optimum. Otherwise, choose two points on opposite sides of $z$ and interpolate. At either extreme premium, only points with that premium can enter a mixture, so a point maximizing viewing among them suffices. Lemma~\ref{lem:reduction}(ii) implements any such distribution with at most four signals.

\textit{Part (ii).} By Lemma~\ref{lem:outside-demand}(i), feasibility at premium $z$ is $e\ge F(\rho\alpha z)$, and the minimum reward leaves expenditure $e[F^{-1}(e)-\rho\alpha z]$. Since $\rho\alpha z\le\bar c$, feasibility is equivalent to $F^{-1}(e)\ge\rho\alpha z$. The expenditure depends on $\nu$ only through $z$, so part (i) gives the reduced objective and a policy attaining it at every feasible $(e,z)$. To see attainment over $(e,z)$, parameterize two-point distributions by $m_1,m_2\in[0,p]$ and a weight in $[0,1]$. The feasible tuples together with $e\in[0,1]$ form a nonempty compact set, since $e\ge F(\rho\alpha z)$ is a closed constraint and $z$ is continuous in the distribution parameters. Profit is continuous by Lemma~\ref{lem:outside-demand}(ii)(a) and continuity of $F^{-1}$, so a maximum exists.

\textit{Part (iii).} Under uniform outside options, \eqref{eq:Gamma} gives the stated premium range. By Lemma~\ref{lem:reduction}(iii), $\nu_t$ preserves $z$ and weakly raises viewing, so it attains the frontier.
\Halmos

\subsubsection*{Proof of Theorem~\ref{thm:curvature}.}
\textit{Part (i).} Applying the hypothesis on $d_G$ to each outcome in the $G$ version of \eqref{eq:V} gives
\begin{equation}\label{eq:vp}
v_G(e,p)\ge v_G(e,m)\quad\text{for all }e\in[0,1],\ m\in[0,p].
\end{equation}
Averaging yields $v_G(e,p)\ge v_G(e,\nu)$. Moreover, $v_G(e,m)$ is nondecreasing in $e$: the change in the audited term for a unit increase in $e$ is $\alpha\gamma_{q,G}(m)>0$, and the unaudited term is nondecreasing by Lemma~\ref{lem:outside-demand}(ii)(a).

The stated $\tilde b$ lies in $[0,b]$. If $b-\rho[\gamma_{q,G}(p)-\gamma_{q,G}(\nu)]\ge0$, full disclosure with $\tilde b$ preserves the cutoff and hence the share. Otherwise, $\tilde b=0$ and the cutoff rises, so the share weakly rises even with truncation at $\bar c$. In either case viewing weakly rises and expenditure weakly falls: it is zero when the cutoff rises, and otherwise the share is fixed and the reward weakly falls.

Under the strict condition, a signal of separation below $p$ strictly lowers viewing relative to full disclosure at the same target. This follows by averaging the strict inequalities for $d_G$ over the quality and signal outcomes. Thus every optimal policy reveals the stance. Existence follows from Theorem~\ref{thm:two-separations}(ii), and the set of optimal targets under full disclosure is compact by continuity. The selection rule picks the largest optimal target and full disclosure, which is Blackwell equivalent to any stance-revealing experiment.

\textit{Part (ii).} Extend $g$ by zero on the negative half-line, giving $\tilde g$. Since $g$ is nondecreasing and convex with $g(0)=0$, this extension is nondecreasing and convex on $(-\infty,h+p]$. For $m<m'$, the change in $d_G(y,\cdot)$ is $\frac12\int_m^{m'}[\tilde g(y+s)-\tilde g(y-s)]\,ds$, which is nonnegative and strictly positive if $g$ is strictly increasing. Convexity of $\tilde g$ implies that its increment $\tilde g(y+s)-\tilde g(y-s)$ is nondecreasing in $y$ for fixed $s$. Taking the difference of the integrals at $h$ and $\ell$ shows that $\gamma_{q,G}$ is nondecreasing.

\textit{Part (iii).} For $\kappa_G\ge2$, the power density satisfies the strict condition in part (ii). The case $0<\kappa_G<1$ follows from Lemma~\ref{lem:power-demand}(i).
\Halmos

\subsubsection*{Proof of Proposition~\ref{prop:general-demand-welfare}.}
\textit{Part (i): creators and viewers.} By Lemma~\ref{lem:outside-demand}(i), at target $e$, a creator with cost $c$ invests if and only if $c\le F^{-1}(e)$, up to a null set, and earns $\rho\,\mathbb{E}_{M\sim\nu}\big[\alpha d_G(\ell,M)+(1-\alpha)d_G(\bar q(e),M)\big]+\big(F^{-1}(e)-c\big)^+$, which is nondecreasing in $e$ by Lemma~\ref{lem:outside-demand}(ii)(a). Because a platform-optimal target is at least $e_{0,G}(\nu)$, each creator's profit weakly rises relative to zero reward. Consumer surplus satisfies
\begin{align*}
w_{v,G}(e',\nu)-w_{v,G}(e,\nu)={}&\alpha(e'-e)\mathbb{E}_{M\sim\nu}[\psi_G(h,M)-\psi_G(\ell,M)]\\
&+(1-\alpha)\mathbb{E}_{M\sim\nu}[\psi_G(\bar q(e'),M)-\psi_G(\bar q(e),M)]>0
\end{align*}
for $e'>e$, by Lemma~\ref{lem:outside-demand}(ii)(a). Moreover, $\psi_G$ is continuously differentiable in $y$, with $\partial_y\psi_G(y,m)=d_G(y,m)$, because $x\mapsto\int_0^xG$ has the continuous derivative $G$ and $G(0)=0$. Hence $w_{v,G}(\cdot,\nu)$ is continuously differentiable with a positive derivative.

Aggregate creator profit is $\pi_{c,G}(e,\nu)=\rho[v_G(e,\nu)-\alpha\gamma_{q,G}(\nu)e]+\int_0^e[F^{-1}(e)-F^{-1}(\upsilon)]\,d\upsilon$, as in the proof of Proposition~\ref{prop:general-welfare}(ii). Its first term is nondecreasing in $e$, and its second is strictly increasing, so $\pi_{c,G}(\cdot,\nu)$ is strictly increasing. Because $w_G=w_{v,G}+\pi_{p,G}+\pi_{c,G}$ and the platform's optimal target $e_{p}$ satisfies $\pi_{p,G}(e_{p},\nu)\ge\pi_{p,G}(e_{0,G}(\nu),\nu)$, ecosystem surplus rises strictly whenever $e_{p}>e_{0,G}(\nu)$.

\textit{Part (i): weak target comparison.} Since $w_G-\pi_{p,G}$ is strictly increasing and $e_{p}$ maximizes $\pi_{p,G}$, any $e<e_{p}$ has strictly lower surplus than $e_{p}$.

\textit{Part (i): strict target comparison.} Let $e_{p}<1$. It suffices to show that $w_G(e_{p}+\epsilon,\nu)>w_G(e_{p},\nu)$ for small $\epsilon>0$. Write $v=v_G(\cdot,\nu)$, $c_0=c_{0,G}(\nu)$, $\Delta_+\equiv v(e_{p}+\epsilon)-v(e_{p})$, and $\Delta_-\equiv v(e_{p})-v(e_{p}-\epsilon)$. Set $\Delta_w\equiv w_{v,G}(e_{p}+\epsilon,\nu)-w_{v,G}(e_{p},\nu)$. Because $K(e_{p}+\epsilon)-K(e_{p})\le\epsilon F^{-1}(e_{p}+\epsilon)$,
\begin{equation}\label{eq:outside-welfare-increment}
\frac{w_G(e_{p}+\epsilon,\nu)-w_G(e_{p},\nu)}{\epsilon}\ge\frac{\Delta_w}{\epsilon}+\frac{\Delta_+}{\epsilon}-F^{-1}(e_{p}+\epsilon).
\end{equation}
\emph{If $e_{p}=e_{0,G}(\nu)$}, then $\Delta_+\ge\alpha\epsilon\gamma_{q,G}(\nu)$ and $F^{-1}(e_{p}+\epsilon)\to F^{-1}(e_{0,G}(\nu))=c_0=\rho\alpha\gamma_{q,G}(\nu)$. The lower limit of the right side of \eqref{eq:outside-welfare-increment} is at least $\partial_ew_{v,G}(e_{p},\nu)+(1-\rho)\alpha\gamma_{q,G}(\nu)>0$.

\emph{If $e_{p}\in(e_{0,G}(\nu),1)$}, optimality against $e_{p}-\epsilon$ and the fact that $F^{-1}$ is nondecreasing give $(1-\rho)\Delta_-+c_0\epsilon\ge\epsilon F^{-1}(e_{p}-\epsilon)$. Substituting into \eqref{eq:outside-welfare-increment},
\[
\text{Right side of \eqref{eq:outside-welfare-increment}}\ge\frac{\Delta_w}{\epsilon}+\frac{\Delta_+-\Delta_-}{\epsilon}+\Big(\frac{\rho\Delta_-}{\epsilon}-c_0\Big)-\big[F^{-1}(e_{p}+\epsilon)-F^{-1}(e_{p}-\epsilon)\big].
\]
The third term is nonnegative because $\Delta_-\ge\alpha\epsilon\gamma_{q,G}(\nu)$, and the last bracket tends to zero because $F^{-1}$ is continuous. Let $G$ have a density $g$ that is continuous on $(0,1]$. At $y=\bar q(e_{p})\in(\ell,h)$, $G(y+m)$ has equal left and right derivatives. The same holds for $G((y-m)^+)$ when $y\ne m$. At $y=m$, its left derivative is zero and its right difference quotient is nonnegative. Because $\bar q$ is affine and $\nu$ has finite support, $\liminf_{\epsilon\downarrow0}(\Delta_+-\Delta_-)/\epsilon\ge0$. Hence the right side of \eqref{eq:outside-welfare-increment} has $\liminf$ at least $\partial_ew_{v,G}(e_{p},\nu)>0$. Thus $e_{p}$ does not maximize $w_G(\cdot,\nu)$, and every maximizer exceeds it.

\textit{Part (ii).} Fix a policy with distribution $\nu$ that implements $e\in[e_{0,G}(\nu),1]$. Rewards are transfers, so ecosystem surplus is $w_G(e,\nu)$ whatever the reward. For $m<p$, the assumption gives $v_G(e,m)\le v_G(e,p)$, and Lemma~\ref{lem:outside-demand}(ii)(b) gives $w_{v,G}(e,m)<w_{v,G}(e,p)$, because each $\psi_G$ term is strictly increasing in $m$ and the weights sum to one. Since $K(e)$ does not depend on $m$, $w_G(e,\nu)\le w_G(e,p)$, with equality if and only if every signal has separation $p$.

If $e\ge e_{0,G}(p)$, full disclosure implements $e$ with $\underline b_G(e,p)\ge0$, so $w_G(e,\nu)\le w^*\equiv\max_{e'\in[e_{0,G}(p),1]}w_G(e',p)$; the maximum exists by continuity. If $e<e_{0,G}(p)$, which can occur only if $\gamma_{q,G}(\nu)<\gamma_{q,G}(p)$, then, for $e<e'\le e_{0,G}(p)$,
\[
w_G(e',p)-w_G(e,p)>\big[v_G(e',p)-v_G(e,p)\big]-\int_e^{e'}F^{-1}(\upsilon)\,d\upsilon\ge(e'-e)\big[\alpha\gamma_{q,G}(p)-\rho\alpha\gamma_{q,G}(p)\big]>0,
\]
using $w_{v,G}(e',p)>w_{v,G}(e,p)$, $v_G(e',p)-v_G(e,p)\ge\alpha(e'-e)\gamma_{q,G}(p)$, and $F^{-1}(e')\le F^{-1}(e_{0,G}(p))=\rho\alpha\gamma_{q,G}(p)$ (since $\rho\alpha\gamma_{q,G}(p)\le\bar c$). Hence $w_G(e,\nu)\le w_G(e,p)<w_G(e_{0,G}(p),p)\le w^*$. So $w^*$ is the maximum over all policies. It is attained exactly by policies that reveal the stance, which assign all probability to $p$, and implement a maximizer of $w_G(\cdot,p)$ on $[e_{0,G}(p),1]$. By Lemma~\ref{lem:outside-demand}(ii)(c), the assumption holds when $G$ is convex on $[0,h+p]$.
\Halmos

\subsubsection*{Proof of Proposition~\ref{prop:concave-omission}.}
Here $p<\ell$ and $h+p<1$, so both viewer types have positive expected utility throughout the feasible range. Define the viewing loss relative to omission at quality $y$ by $\lambda_y(m)\equiv\sqrt y-d_G(y,m)$. For $0<m\le p$, rationalization gives $\lambda_y(m)/m^2=1/[2(y+\sqrt{y^2-m^2})(\sqrt y+d_G(y,m))]$. Both factors in its denominator decrease with $m$, by Lemma~\ref{lem:power-demand}(i). Since $\sqrt{\ell^2-p^2}=\sqrt{71}/100>21/250$ and $d_G(\ell,p)=(\sqrt{71}+1)/20>47/100$, we have $\lambda_\ell(m)/m^2\le\lambda_\ell(p)/p^2<52/49<3(125/343)\le3\lambda_h(m)/m^2$, where $125/343=1/(8h^{3/2})$ is the limit of $\lambda_h(m)/m^2$ at zero. Also $\lambda_\ell(p)<13/100$. For any finite separation distribution $\nu$, let $\bar\lambda_\ell\equiv\mathbb E_\nu[\lambda_\ell(M)]$ and $\lambda_\Delta\equiv \bar\lambda_\ell-\mathbb E_\nu[\lambda_h(M)]$. Then $\gamma_{q,G}(\nu)=1/10+\lambda_\Delta$ and $0\le \lambda_\Delta\le 2\bar\lambda_\ell/3$, where the lower bound follows from Lemma~\ref{lem:power-demand}(i). It follows that $\bar\gamma_{q,G}<23/100$, so $\rho\alpha\bar\gamma_{q,G}<23/400<\bar c$. For every finite experiment, $\bar\lambda_\ell>0$ exactly when $\nu$ assigns positive mass to $m>0$.

\textit{Without rewards.} Since $\alpha=1$, $v_G(e,\nu)=3/5-\bar\lambda_\ell+e\gamma_{q,G}(\nu)$. Uniform costs give $e_{0,G}(\nu)=\gamma_{q,G}(\nu)/2$. Thus the viewing difference is $v_{0,G}(\nu)-v_{0,G}(0)=-\bar\lambda_\ell+\tfrac12\lambda_\Delta[\gamma_{q,G}(\nu)+1/10]$, which is at most $-167\bar\lambda_\ell/200$. Profit moves in the same direction as viewing. The share under full disclosure is strictly higher because $\gamma_{q,G}$ is strictly increasing on $[0,p]$.

\textit{With rewards.} Omission has the smallest zero-reward share and can implement every target feasible under another experiment. At any such target $e$, Lemma~\ref{lem:outside-demand}(i) gives $\pi_{p,G}(e,\nu)-\pi_{p,G}(e,0)=-\tfrac34\bar\lambda_\ell+e\lambda_\Delta\le-\bar\lambda_\ell/12$. Thus the unique optimal separation distribution assigns probability one to zero, even when the platform chooses its target and experiment jointly.

\textit{Ecosystem surplus.} For $y\in[\ell,h]$ and $0<m\le p$,
\[
\frac{\partial}{\partial m}[d_G(y,m)+\psi_G(y,m)]
=\frac{\sqrt{y+m}-\sqrt{y-m}}{2}\left(1-\frac{1}{2\sqrt{y^2-m^2}}\right)<0,
\]
since $\sqrt{y^2-m^2}\le h<1/2$. At any common target, the investment cost is independent of the experiment. As $\alpha=1$, the comparison is a weighted average of the strict inequalities for $y=h$ and $y=\ell$. Thus $w_G(e,\nu)<w_G(e,0)$ whenever $\bar\lambda_\ell>0$. Omission can implement $e$, so it is also the unique optimal separation distribution for ecosystem surplus.

\textit{Policy outcomes.} For each of $m=0,p$, minimum-reward profit and ecosystem surplus on $[e_{0,G}(m),1]$ are
\begin{align*}
\pi_{p,G}(e,m)
&=\tfrac34 d_G(\ell,m)+\gamma_{q,G}(m)e-\tfrac12 e^2,\\
w_G(e,m)
&=d_G(\ell,m)+\psi_G(\ell,m)+[\gamma_{q,G}(m)+\psi_G(h,m)-\psi_G(\ell,m)]e-\tfrac14 e^2.
\end{align*}
The respective maximizing targets are $\gamma_{q,G}(m)$ and $2[\gamma_{q,G}(m)+\psi_G(h,m)-\psi_G(\ell,m)]$. The platform chooses a strictly higher target under full disclosure because $\gamma_{q,G}$ is strictly increasing on $[0,p]$. Both maximizing targets are interior, since $e_{0,G}(m)=\gamma_{q,G}(m)/2>0$, $\gamma_{q,G}(m)<23/100$, and $0<\psi_G(h,m)-\psi_G(\ell,m)\le h-\ell=13/100$ by $\partial_y\psi_G=d_G\le1$. At omission, $d_G(y,0)=\sqrt y$ and $\psi_G(y,0)=2y^{3/2}/3$. Thus the zero-reward, platform-optimal, and surplus-maximizing targets are $1/20$, $1/10$, and $277/750$, the two platform profits are $363/800$ and $91/200$, and maximum ecosystem surplus is $1750729/2250000$. At full disclosure, the viewing rates are $d_G(h,p)=(2\sqrt{21}+\sqrt{14})/20$ and $d_G(\ell,p)=(\sqrt{71}+1)/20$. The surplus terms are $\psi_G(h,p)=(168\sqrt{21}+14\sqrt{14})/3000$ and $\psi_G(\ell,p)=(71\sqrt{71}+1)/3000$. For the reported full-disclosure outcomes, rational enclosures of width $1/10^6$ for $\sqrt{21}$, $\sqrt{14}$, and $\sqrt{71}$ have respective lower endpoints $4582575/10^6$, $3741657/10^6$, and $8426149/10^6$, as verified by squaring the endpoints. Substitution yields the shares $8.70\%$, $17.40\%$, and $49.67\%$ and the corresponding profits and surplus of approximately $0.36$, $0.37$, and $0.73$.
\Halmos


\section{Computation, Data Provenance, and Reproduction}\label{app:computation}
This appendix documents the data, calibration, and policy calculations underlying Section~\ref{sec:data}. Quantities on the scale of utility and advertising revenue are reported in multiples of $10^{-4}$ unless otherwise indicated.


\textit{Factorial evidence on stance and credibility labels.}
\citet{gao2018label} analyzed 122 readers in a $2\times2$ experiment varying stance and credibility labels. All readers saw the same 14 articles (7 liberal, 7 conservative, 8 real, and 6 false) in two stance-grouped columns without outlet names. The columns signaled stance, and the five-selection minimum constrained viewing. Credibility labels covered 4 of 8 real articles and 4 of 6 false articles, whereas \eqref{eq:audit} uses a common audit probability $\alpha$. The interaction gave an $F$-statistic of 0.06 ($p=0.81$). The real--false coefficient was 0.10 ($z=1.01$, $p=0.31$).

Panel A of Table~\ref{tab:evidence} uses published rounded summaries. The contrasts share participants, so a joint likelihood needs their unreported covariance. The factorial analysis needs participant-level data.

\begin{table}[!htb]
\caption{Observed Label Contrasts}\label{tab:evidence}
{\centering\renewcommand{\arraystretch}{1.08}
\begin{tabular}{lrrrrr}
\hline
\up Outcome & Sizes & Treated & Comparison & Difference & 95\% interval\down\\
\hline
\multicolumn{6}{l}{\up\textit{A. \citet{gao2018label}: published summaries}}\\
Stance labels: SEI & 57/65 & 0.65 & 0.51 & $+0.14$ & $[0.07,\ 0.21]$\\
Credibility labels: SEI & 57/65 & 0.53 & 0.61 & $-0.08$ & $[-0.15,\ -0.01]$\\
\multicolumn{6}{l}{\textit{B. \citet{aslett2022news}: assignment through June 30, 2020}}\\
Unreliable-news share (\%) & 537/320 & 3.11 & 3.05 & $+0.05$ & $[-1.35,\ 1.46]$\\
Reliability score (0--100) & 537/320 & 87.32 & 87.26 & $+0.05$ & $[-1.08,\ 1.19]$\down\\
\hline
\end{tabular}\par}
\vspace{2pt}
{\TableNoteStyle\noindent\NOTE{\TableNoteName}Sizes are treated/comparison. Panel A pools each label contrast over the other factor. SEI is the mean participant-level share of selections matching the participant's stance. Approximate Welch intervals use published standard deviations of 0.19/0.18 for stance labels and 0.18/0.20 for credibility labels, in the same order. Panel B uses unweighted, unadjusted offer-minus-control differences and Welch intervals for observed NewsGuard outcomes. Share differences are in percentage points. Differences are rounded after calculation.\par}
\end{table}

\textit{A reproducible field-data check.}
\citet{aslett2022news} randomly encouraged respondents to install NewsGuard, which scores news domains from 0 to 100 and classifies scores below 60 as unreliable. Their \href{https://github.com/SMAPPNYU/Labels_Have_Limited_Effects}{replication repository} supplies \nolinkurl{Clean_NewsGuard_Digital_Trace_Data.csv} with two source-level measures from unrestricted desktop browsing, the share of news visits to unreliable domains and the mean domain score. The file omits URLs and covers 968 respondents (612 offered the extension and 356 controls). Through June 30, 2020, both outcomes are observed for 537 offered respondents and 320 controls. Panel B excludes the 75 and 36 missing or undefined records without imputation. Its offer-minus-control differences, standard errors, and sample sizes match the authors' unadjusted results within rounding.

For an outcome observed in two independently assigned groups, a treated group $\mathrm T$ and a comparison group $\mathrm C$, with means $\bar y_{\mathrm T}$ and $\bar y_{\mathrm C}$, sample standard deviations $\mathrm{sd}_{\mathrm T}$ and $\mathrm{sd}_{\mathrm C}$, and sizes $n_{\mathrm T}$ and $n_{\mathrm C}$, the Welch interval is $\bar y_{\mathrm T}-\bar y_{\mathrm C}\pm t_{\mathrm{df}}\,\mathrm{se}$, where
\begin{equation*}
\mathrm{se}^2=\frac{\mathrm{sd}_{\mathrm T}^2}{n_{\mathrm T}}+\frac{\mathrm{sd}_{\mathrm C}^2}{n_{\mathrm C}},\qquad
\mathrm{df}=\frac{\mathrm{se}^4}{(\mathrm{sd}_{\mathrm T}^2/n_{\mathrm T})^2/(n_{\mathrm T}-1)+(\mathrm{sd}_{\mathrm C}^2/n_{\mathrm C})^2/(n_{\mathrm C}-1)},
\end{equation*}
Here $t_{\mathrm{df}}$ is the two-sided 95\% critical value from Student's $t$ distribution. In a regression on an intercept and a treatment indicator, leverage $1/n_g$ gives HC2 variance $\mathrm{sd}_g^2/n_g$ for the mean of group $g\in\{\mathrm T,\mathrm C\}$. The indicator coefficient therefore has HC2 standard error $\mathrm{se}$.

For \citet{gao2018label}, we transcribe the published means, standard deviations, test statistics, and group sizes. We recompute the Welch interval for all 16 combinations obtained by shifting each mean and standard deviation by plus or minus half a unit of its last printed digit.





\textit{NewsLens and the calibration bridge.}
The Knight Foundation and Gallup's NewsLens aggregator randomly displayed or hid outlet names (Figure~\ref{fig:evidence}(a)). Names convey stance and reputation, and headlines can still convey stance when names are hidden. NewsLens computed community quality scores after data collection and awarded activity points convertible to lottery entries for \$100 gift cards. We map source-visible rates for partisan users to full disclosure without rewards, using outlet alignment for item stance and excluding nonpartisan outlets. We assume a common quality distribution, symmetric viewer types, and uniform outside options. We impose the proposed audit probability $\alpha$ because NewsLens had no audit.

Under full disclosure without rewards, aligned and opposing viewers have posterior expected utilities $y+p$ and $y-p$. At equilibrium share $e_0(p)$, averaging over audit outcomes gives the first rate below. If $p<\bar q(e_0(p))$, only a low-quality verdict can truncate opposing demand. The last term in the second rate corrects for this truncation.
\begin{equation}\label{eq:bridge}
\bar q(e_0(p))+p=4.6\%,\qquad \bar q(e_0(p))-p+\alpha[1-e_0(p)](p-\ell)^+=3.8\%.
\end{equation}
Given imposed $\ell$, $\alpha$, and $e_0(p)$, the rates are linear in $p$ and $\bar q(e_0(p))$ within each branch. The solution has $p>\ell$ exactly when $\ell<40.00\times10^{-4}$, half the rate gap. Otherwise $p=40.00\times10^{-4}$ and $\bar q(e_0(p))=420.00\times10^{-4}$, with no truncation. Recover $h$ from $\bar q(e_0(p))=\ell+\delta_qe_0(p)$ and use $\bar c=\rho\alpha\gamma_q(p)/e_0(p)$ to match the imposed share under uniform costs (Lemma~\ref{lem:demand}). Proposition~\ref{prop:nonid} gives the limits on identifying the production response.

\textit{Central scenario.}
Table~\ref{tab:scenario} gives the central inputs and implied values. The revenue-share benchmark is the 55\% of net public-video ad revenue paid to partners who accept YouTube's Watch Page Monetization Module. This benchmark is external to NewsLens and NewsGuard. Utilities such as $h$ are normalized.

\begin{table}[!htb]
\caption{Central Scenario}\label{tab:scenario}
{\centering\renewcommand{\arraystretch}{1.08}
\begin{tabular}{llr}
\hline
\up Quantity & Status & Value\down\\
\hline
\up Click rate, sympathetic outlets & Published NewsLens rate & $4.6\%$\\
Click rate, adversarial outlets & Published NewsLens rate & $3.8\%$\\
Low quality, $\ell$ & Imposed & $21.00\times10^{-4}$\\
Audit probability, $\alpha$ & Imposed & $0.50$\\
Baseline high-quality share, $e_0(p)$ & Imposed & $60.00\%$\\
Revenue share of creators, $\rho$ & External benchmark & $0.55$\\
Polarization intensity, $p$ & Derived from \eqref{eq:bridge} & $42.11\times10^{-4}$\\
High quality, $h$ & Derived from \eqref{eq:bridge} & $682.48\times10^{-4}$\\
Quality gap, $\delta_q$ & Derived from \eqref{eq:bridge} & $661.48\times10^{-4}$\\
Upper bound of costs, $\bar c$ & Rationalizes $e_0(p)$ & $298.34\times10^{-4}$\down\\
\hline
\end{tabular}\par}
\vspace{2pt}
{\TableNoteStyle\noindent\NOTE{\TableNoteName}Costs are uniform on $[0,\bar c]$. The baseline $e_0(p)$ is under full disclosure without rewards. The central scenario implies $\bar e\approx60.97\%$ and $\beta_c\approx0.75$.\par}
\end{table}

\textit{Sensitivity domain and inferential scope.}
The 539 scenarios in Table~\ref{tab:ranges} cross eleven values of $\ell$ (5.00, 10.00, 21.00, 30.00, 40.00, 60.00, 100.00, 150.00, 200.00, 250.00, and 300.00, in multiples of $10^{-4}$), seven values of $\alpha$ (0.20, 0.30, \dots, 0.80), and seven values of $e_0(p)$ (20.00\%, 30.00\%, \dots, 80.00\%), with $\rho=0.55$. Each matches both rates and satisfies $h+p\le1$ and $\bar c\ge\rho\alpha(h-\ell)$ by Proposition~\ref{prop:nonid}(i). In 196 scenarios, $\ell<40.00\times10^{-4}$ and $p>\ell$. In the other 343, $p=40.00\times10^{-4}\le\ell$, so disclosure leaves quality and profit unchanged (Theorems~\ref{thm:general}(ii) and~\ref{thm:joint-finite}(i)).

The Welch intervals in Table~\ref{tab:evidence} describe sampling uncertainty. The rounding exercise for Gao et al.\ assesses sensitivity to published precision, and we take the NewsLens rates as printed. The policy comparisons report structural sensitivity over a chosen grid, with no statistical coverage level.

\textit{Exact policy calculations.}
Under uniform costs and outside options, viewing, consumer surplus, and reward expenditure are piecewise polynomial in $e$. For each experiment, we check the endpoints of $[e_0(\nu),1]$, kinks where $\bar q(e)$ equals a separation, and stationary points of the concave pieces. The cap and full disclosure suffice for the joint optimum over finite common stance experiments (Theorem~\ref{thm:joint-finite}). The same search under full disclosure gives the ecosystem benchmark (Proposition~\ref{prop:benchmark}). For the central scenario and Figure~\ref{fig:reward-thresholds}(a), we compute in exact rationals and round half up to two decimals.

\textit{Central preview benchmarks.}
In the reduced audit-contingent class of Theorem~\ref{thm:audit-contingent}, feasible targets satisfy $e\ge e_0(p)$. At the central inputs, $p<\bar q(e_0(p))<h$, so favorable-verdict and unaudited viewing are $h$ and $\bar q(e)$ for every feasible separation. A common binary preview with separation $m=2v_\ell-\ell$ matches any unfavorable-verdict viewing rate $v_\ell\in[\ell,d(\ell,p)]$ and preserves the investment cutoff, expenditure, and profit at the same bonus. The two classes therefore have the same maximum profit. The audit-contingent cap attains it by taking $v_\ell=\ell$. Common omission also attains it, since viewing and investment incentives are constant on $m\le\ell$.

All three policies implement $e=8178/10175$ at $b=6251/540000$. Relative to the common cap, omission lowers $w_v$ by $\ell^2/2$, and conditioning raises it by $[\alpha e+(1-\alpha)](p^2-\ell^2)/2$ by \eqref{eq:psi}. Total viewing and production costs are identical, so $w$ changes by the same amounts.

\begin{table}[!htb]
\caption{Ranges of Policy Effects Across 539 Demand-Matched Scenarios}\label{tab:ranges}
{\centering\renewcommand{\arraystretch}{1.08}
\begin{tabular}{lrrr}
\hline
\up Policy & Change in $e$ (pp) & Change in $\pi_p$ (\%) & Change in $w$ (\%)\down\\
\hline
\up Omission, no reward & $[0.00, 3.07]$ & $[-2.68, 3.35]$ & $[-3.59, 3.19]$\\
Optimal experiment, no reward & $[0.00, 3.07]$ & $[0.00, 3.35]$ & $[-0.58, 3.19]$\\
Full disclosure, optimal reward & $[0.23, 60.00]$ & $[0.00, 58.42]$ & $[0.20, 138.16]$\\
Joint optimum & $[0.23, 60.00]$ & $[0.00, 59.51]$ & $[0.20, 138.97]$\down\\
\hline
\end{tabular}\par}
\vspace{2pt}
{\TableNoteStyle\noindent\NOTE{\TableNoteName}Sensitivity ranges are relative to full disclosure without rewards. The abbreviation pp denotes percentage points. The smallest platform profit gain from rewards is positive and below 0.01\%.\par}
\end{table}

Relative to full disclosure without rewards, both rewarded policies raise quality, viewing, consumer surplus, platform profit, and ecosystem surplus throughout the grid. Rewards under full disclosure also raise aggregate creator profit (Proposition~\ref{prop:stakeholders}(ii)). Joint optimization lowers it by 0.62\% and 0.30\% in two cases because disclosure also changes.\footnote{Both cases have $(\alpha,e_0(p))=(0.80,50.00\%)$. At $\ell=5.00$, $(h,p,\bar c)=(817.50,48.75,695.75)$ and aggregate creator profit falls from 144.03 to 143.14. At $\ell=10.00$, $(h,p,\bar c)=(815.00,47.50,691.90)$ and profit falls from 144.51 to 144.08. Values are in multiples of $10^{-4}$ except for $\alpha$ and $e_0(p)$.}

\textit{General creator costs.}
For the power cost distributions in Table~\ref{tab:costs}, $F^{-1}(e)=\bar ce^{1/\kappa_F}$ and $K(e)=\bar c\kappa_F e^{1+1/\kappa_F}/(1+\kappa_F)$. Set $\bar c=\rho\alpha\gamma_q(p)/0.60^{1/\kappa_F}$ to match the baseline share. To optimize over finite common stance experiments, use Theorem~\ref{thm:budget}. At each grid target, the coefficient of $t$ in profit selects an endpoint in \eqref{eq:t-bounds}. Refine the maximum over $e$ locally, with $\bar\sigma=0$ for the no-reward optimum.

The same baseline share can imply different costs of expanding investment.

\begin{table}[!htb]
\caption{Cost Distributions at the Same Demand and Baseline Share}\label{tab:costs}
{\centering\renewcommand{\arraystretch}{1.08}
\begin{tabular}{lrrrrr}
\hline
\up $F(c)$ & $\bar c$ & $e$, no reward (\%) & $e$, rewards (\%) & $\sigma$, rewards & $\pi_p$, rewards\down\\
\hline
\up $(c/\bar c)^{1/2}$ & 497.24 & 60.48 & 60.48 & 0.00 & 189.49\\
$c/\bar c$ & 298.34 & 60.97 & 80.37 & 46.52 & 202.18\\
$(c/\bar c)^2$ & 231.09 & 61.96 & 100.00 & 49.19 & 257.93\\
$(c/\bar c)^4$ & 203.39 & 63.99 & 100.00 & 21.48 & 285.64\down\\
\hline
\end{tabular}\par}
\vspace{2pt}
{\TableNoteStyle\noindent\NOTE{\TableNoteName}Each $\bar c$ yields a 60.00\% high-quality share under full disclosure without rewards. Other inputs take their central values. Both optima allow finite common stance experiments. The values of $\bar c$, $\sigma$, and $\pi_p$ are in units of $10^{-4}$.\par}
\end{table}

Appendix~\ref{app:additional-calibration} reports independent checks.

\subsection{Fixed-Contract Transfer and Implementation Cost}\label{app:fixed-transfer}
The eleven scenarios use $\alpha=0.50$, $\rho=0.55$, uniform costs and outside options, and the baseline share $e_0(p)=0.60$. Subtracting the rates in \eqref{eq:bridge} gives $p=40.00\times10^{-4}+(40.00\times10^{-4}-\ell)^+/9$. Recover $h$ and $\bar c$ as in the calibration bridge. The two stance groups have equal mass, so their matched rates give baseline viewing of $4.20\%$ and profit $189.00\times10^{-4}$ without rewards.

\textit{Fixed and reoptimized policies.}
In the central scenario, the selected common-preview optimum uses the cap with $(\beta,b)=(284/379,6251/540000)$, and the best full-disclosure policy uses $(\beta,b)=(1,12559/1080000)$. To evaluate a fixed contract in another economy, compute $m=p(2\beta-1)$ and apply Proposition~\ref{prop:target}(i) to obtain $e$. From $(1-\rho)v(e,m)$ subtract the actual payout $\alpha be$, using the announced $b$ at $e=1$ as at interior targets.

For reoptimization, Theorem~\ref{thm:joint-finite} reduces the comparison to the separations $\min\{p,\ell\}$ and $p$, which coincide when $p\le\ell$. In every matched economy, $h>\bar q(e_0(p))>p$, and $e_0(m)\ge e_0(p)$ by \eqref{eq:Gamma}. Hence every feasible target has $\bar q(e)>m$ and uses branch $\mathrm I$ of \eqref{eq:Vbranches}. At each candidate separation we evaluate the profit $\pi_p(e,m)$ from Proposition~\ref{prop:target}(iii) at $e^{\mathrm I}(m)$ from Proposition~\ref{prop:two-candidates}, using the minimum implementing reward. Table~\ref{tab:fixed-transfer-detail} reports the higher profit and both fixed-contract outcomes.

\begin{table}[!htb]
\caption{Calibration and Results for All Fixed-Contract Cases}\label{tab:fixed-transfer-detail}
{\centering\small\setlength{\tabcolsep}{4pt}\renewcommand{\arraystretch}{1.06}
\begin{tabular}{@{}rrrrrr@{\quad}rrr@{\quad}rr@{}}
\hline
\multicolumn{4}{c}{\up Calibration} & \multicolumn{2}{c}{High-quality share (\%)} & \multicolumn{3}{c}{Platform profit} & \multicolumn{2}{c}{Regret (\%)}\\
$\ell$ & $h$ & $p$ & $\bar c$ & Common & Full & Common & Full & Reoptimized & Common & Full\down\\
\hline
\up 5.00 & 690.19 & 43.89 & 305.13 & 79.96 & 79.06 & 202.89 & 200.95 & 204.43 & 0.81 & 1.84\\
10.00 & 687.78 & 43.33 & 303.01 & 80.09 & 79.19 & 202.67 & 200.76 & 203.72 & 0.55 & 1.57\\
21.00 & 682.48 & 42.11 & 298.34 & 80.37 & 79.49 & 202.18 & 200.33 & 202.18 & 0.00 & 0.98\\
30.00 & 678.15 & 41.11 & 294.52 & 80.17 & 79.74 & 200.93 & 199.97 & 200.93 & 0.00 & 0.51\\
40.00 & 673.33 & 40.00 & 290.28 & 79.94 & 80.03 & 199.56 & 199.55 & 199.58 & 0.01 & 0.01\\
60.00 & 660.00 & 40.00 & 275.00 & 81.05 & 81.14 & 198.92 & 198.91 & 199.02 & 0.06 & 0.06\\
100.00 & 633.33 & 40.00 & 244.44 & 83.68 & 83.79 & 197.39 & 197.37 & 197.91 & 0.27 & 0.29\\
150.00 & 600.00 & 40.00 & 206.25 & 88.06 & 88.19 & 194.86 & 194.81 & 196.52 & 0.88 & 0.90\\
200.00 & 566.67 & 40.00 & 168.06 & 94.44 & 94.60 & 191.17 & 191.08 & 195.13 & 2.10 & 2.14\\
250.00 & 533.33 & 40.00 & 129.86 & 100.00 & 100.00 & 182.12 & 181.86 & 193.73 & 6.14 & 6.28\\
300.00 & 500.00 & 40.00 & 91.67 & 100.00 & 100.00 & 167.12 & 166.86 & 192.34 & 13.34 & 13.48\down\\
\hline
\end{tabular}\par}
\vspace{2pt}
{\TableNoteStyle\noindent\NOTE{\TableNoteName}Calibration parameters and profits are in units of $10^{-4}$. Common and Full keep their central contracts. Regret uses the baseline profit of 189.00 as its denominator. Entries use exact calculations before rounding.\par}
\end{table}

At $\ell=300.00\times10^{-4}$, the fixed common contract earns $18049/1080000$ and the reoptimized profit is $8463/440000$. The difference divided by the baseline profit gives the 13.34\% regret. The fixed common payment exceeds the minimum reward for full investment in this case. Reoptimization instead uses a lower target of $87/110$ and a bonus of $35.00\times10^{-4}$.

\textit{Break-even preview cost.}
The central profit increment from the best rewarded full-disclosure policy to the common-preview optimum is $90041/488400000$. Omission and the audit-contingent cap give the same increment. Multiplying by the reserved opportunities per item and net advertising revenue per view gives the monetary gain before additional preview costs. For the one-at-a-time checks, multiply the central $\bar c$, $\alpha$, or $\rho$ by $0.95$, $0.99$, $1.00$, $1.01$, and $1.05$, holding the other primitives fixed. In these cases every feasible target still falls on branch $\mathrm I$, and the reoptimized cap wins at every tested point. At the illustrative revenue scale of \(\$200\), the break-even cost ranges are 3.29--4.13 cents for $\bar c$, 3.35--4.04 for $\alpha$, and 3.56--3.82 for $\rho$. These ranges refer to the tested perturbations.

\section{Supplemental Analysis: Variants and Extensions}\label{app:variants}
\subsection{Expected Reward Budgets and Randomized Stance Disclosure}\label{sec:budget}
Let viewer outside options be uniform and let $F$ be general. The budget $\bar\sigma\ge0$ caps expected reward expenditure per item, $\alpha be\le\bar\sigma$. In a finite cohort, the payout per item is $b$ times the realized fraction of favorable verdicts and can exceed $\bar\sigma$. For a binary symmetric experiment with separation $m$, let $e_{\bar\sigma}(m)$ be the largest $e\in[e_0(m),1]$ with $\sigma(e,m)\le\bar\sigma$. On branch $j\in\{\mathrm I,\mathrm{II}\}$ of \eqref{eq:Vbranches}, profit is $\pi_p^j(e,m)=(1-\rho)v^j(e,m)-\sigma(e,m)$ with $\sigma$ as in \eqref{eq:nu-defs}.

\begin{corollary}[Regular Costs]\label{cor:regular}
Suppose $F$ has a positive continuous density $f$ on $(0,\bar c)$ and $\mu(e)\equiv F^{-1}(e)+e/f(F^{-1}(e))$ is strictly increasing on $(0,1)$. For fixed $m$ and $\bar\sigma$, each branch is strictly concave on $[e_0(m),e_{\bar\sigma}(m)]$, with derivative $\eta^j(m)-\mu(e)$ in the interior. Its maximizing target is the interior zero of this derivative if one exists, or the endpoint in the direction of increase otherwise. A singleton interval gives its sole target. Comparing the two maximized branch profits yields an optimal target. Under uniform costs, $\mu(e)=2\bar ce$ and these targets reduce to those of Proposition~\ref{prop:two-candidates} if $e_{\bar\sigma}(m)=1$.
\end{corollary}

The schedule $\mu(e)$ combines the marginal creator's cost with the additional payment to creators who already invest. The observed high-quality share alone cannot identify the schedule needed to set the bonus.

For $p>\ell$, use the cap and full-disclosure mixture $\nu_t$ from Theorem~\ref{thm:two-separations}(iii). At a target $e\in(0,1]$, the mixing probabilities that implement $e$ within budget are exactly those in $[\underline t(e),\bar t(e)]$ of \eqref{eq:t-bounds}, provided $\underline t(e)\le\bar t(e)$.

\begin{theorem}[Rewards Under an Expected Expenditure Cap]\label{thm:budget}
Let $p>\ell$. At each feasible target $e$, choose $t^*(e)=\bar t(e)$ if $(1-\rho)[v(e,p)-\bar q(e)]>\rho\alpha[\delta_q-\gamma_q(p)]e$ and $t^*(e)=\underline t(e)$ otherwise. The maximum of $\pi_p(e,\nu_{t^*(e)})$ over these targets is attained and equals the maximum over finite common stance experiments in Section~\ref{sec:model} and nonnegative rewards under the expected budget. Any maximizing target $e^*$ is implemented optimally by $\nu_{t^*(e^*)}$ and its minimum reward $\underline b(e^*,\nu_{t^*(e^*)})$.
\end{theorem}

At a given target, full disclosure can add sorting revenue but raises the reward needed to sustain quality. The platform discloses fully as often as the budget allows when the revenue gain dominates. If $p\le\ell$, only the target affects profit, and the selection rule picks full disclosure.

\begin{corollary}[A Budget Can Make Randomization Strictly Optimal]\label{cor:mixed}
Let $(h,\ell,\alpha,\rho,p)=(0.45,0.05,0.50,0.20,0.55)$, with costs uniform on $[0,0.04]$ and expected reward budget $\bar\sigma=0.01$. $h+p\le1$ and $\bar c\ge\rho\alpha(h-\ell)$ hold. The maximum profit over finite common stance experiments and nonnegative rewards under this budget is $0.37$, attained by $\nu_{1/2}$ at $e=1$ and $b=0.02$. The budget binds, and $(t,e)=(\frac12,1)$ is unique within the family $\nu_t$. Under the cap alone, the optimum gives $e=1$ without a reward and profit $0.36$. Under full disclosure alone, it gives $e=(1+\sqrt5)/4\approx0.81$ and profit $0.27+0.04\sqrt5\approx0.36$.
\end{corollary}

A public mix preserves full investment in this example and uses the budget to disclose the stance fully for half of the items. Full disclosure alone cannot sustain full investment within the budget, while the cap alone forgoes profitable sorting. The bottom row of Figure~\ref{fig:budget-frontier} traces the optimal mix as the budget changes and compares its profit with that of each pure policy at $\bar\sigma=0.01$.

\begin{corollary}[Budgets Under General Outside Options]\label{cor:outside-budget}
Theorem~\ref{thm:two-separations} applies under a budget $\bar\sigma\ge0$ with the additional constraint $e[F^{-1}(e)-\rho\alpha z]\le\bar\sigma$. The replacement in Theorem~\ref{thm:curvature}(i) respects the budget.
\end{corollary}

\subsection{Imperfect Verification}\label{sec:noisy}
Maintain uniform viewer outside options and keep audit coverage $\alpha$ fixed. Let $\varepsilon\in(0,1/2)$ be the probability of a wrong verdict conditional on an audit and either evidence level. Correct, wrong, and absent verdicts then have probabilities $\alpha(1-\varepsilon)$, $\alpha\varepsilon$, and $1-\alpha$, respectively, independently of stance, the stance cue, and cost given actual quality. Every favorable verdict earns the reward, including those on items meeting only the basic standard. The posterior mean qualities after favorable and unfavorable verdicts are
\begin{equation}\label{eq:yHL}
 y_h(e)=\ell+\delta_q\frac{(1-\varepsilon)e}{\varepsilon+(1-2\varepsilon)e},\qquad
 y_\ell(e)=\ell+\delta_q\frac{\varepsilon e}{1-\varepsilon-(1-2\varepsilon)e}.
\end{equation}
After no verdict, when possible, the posterior mean is $\bar q(e)$.

\begin{proposition}[Rewards Remove the All-Low-Quality Equilibrium]\label{prop:noisy}
Fix a finite common stance experiment with distribution $\nu$ and a reward $b\ge0$ under imperfect verification.
\begin{enumerate}
\item[(i)] The continuation equilibria correspond to the solutions $e\in[0,1]$ of
\begin{equation}\label{eq:noisy-fp}
 e=F\Big(\alpha(1-2\varepsilon)\big\{\rho\,\mathbb{E}_{M\sim\nu}\big[d(y_h(e),M)-d(y_\ell(e),M)\big]+b\big\}\Big),
\end{equation}
and at least one exists.
\item[(ii)] Every equilibrium has $e\ge F(\alpha(1-2\varepsilon)b)$. In particular, $e=0$ is an equilibrium if and only if $b=0$, and $b\ge F^{-1}(\underline e)/[\alpha(1-2\varepsilon)]$ guarantees $e\ge\underline e$ for any $\underline e\in[0,1]$, regardless of the experiment.
\item[(iii)] Expected reward expenditure is $\alpha b[\varepsilon+(1-2\varepsilon)e]$.
\end{enumerate}
\end{proposition}

When viewers expect no investment, both verdicts imply low quality. A positive reward still gives creators an incentive to invest because high quality is more likely to earn a favorable verdict.

For the reward choice, consider uniform costs and common previews with every separation at most $\ell$. Write $\omega_\varepsilon=\varepsilon(1-\varepsilon)/(1-2\varepsilon)^2$. The largest zero-reward equilibrium share in this class is $e_\circ\equiv\tfrac12[1+\bar e-\sqrt{(1-\bar e)^2+4\omega_\varepsilon}]^+$. For $e\in[e_\circ,1]$, define the reward and expenditure supporting that share by
\begin{equation}\label{eq:noisy-target}
 b_\varepsilon(e)\equiv\frac{\bar c}{\alpha(1-2\varepsilon)}
 \left[e-\bar e\,\frac{e(1-e)}{\omega_\varepsilon+e(1-e)}\right],\qquad
 \sigma_\varepsilon(e)\equiv\alpha b_\varepsilon(e)[\varepsilon+(1-2\varepsilon)e].
\end{equation}

\begin{theorem}[Optimal Rewards Without Avoidance]\label{thm:noisy-coarse}
Under uniform costs and outside options, restrict common previews to separations at most $\ell$ and allow rewards without a budget constraint.
\begin{enumerate}
\item[(i)] At $b=0$, the equilibrium shares are $\{0,e_\circ\}$. Each $b>0$ has a unique equilibrium. Every $e\in(e_\circ,1]$ is implemented at minimum reward $b_\varepsilon(e)$.
\item[(ii)] Expenditure $\sigma_\varepsilon(e)$ is strictly convex on $[e_\circ,1]$. Let $e_\varepsilon^*$ be the unique maximizer of $(1-\rho)\bar q(e)-\sigma_\varepsilon(e)$ on that interval. An interior maximizer satisfies $\sigma_\varepsilon'(e_\varepsilon^*)=(1-\rho)\delta_q$.
\item[(iii)] When each contract is evaluated at its smallest equilibrium share, $b_\varepsilon(e_\varepsilon^*)$ is optimal if $e_\varepsilon^*>e_\circ$ or $e_\circ=0$. If $e_\varepsilon^*=e_\circ>0$, positive rewards tending to zero approach the unattained profit supremum $(1-\rho)\bar q(e_\circ)$.
\end{enumerate}
\end{theorem}

Within this class, preview precision leaves viewing and investment unchanged at a given reward. The choice is how much to pay for a favorable verdict as that verdict becomes less informative and more payments go to low-quality items. At the boundary in part~(iii), setting a reward of zero selects zero investment. At equal coverage, Appendix~\ref{app:additional-calibration} compares reoptimization with retaining the error-free contract.

\subsection{Identification from Two Click Rates}\label{sec:identification}
An economy matches the two rates if its click rates under full disclosure without rewards are $4.6\%$ for viewers aligned with an item's stance and $3.8\%$ for opposing viewers.

\begin{proposition}[Two Click Rates Do Not Identify the Production Response]\label{prop:nonid}
Let viewer outside options and creator costs be uniform.
\begin{enumerate}
\item[(i)] Fix $\alpha\in(0,1]$, $\rho\in(0,1)$, $\ell\in(0,0.042)$, and $e\in[0.05,0.85]$. Exactly one tuple $(h,p,\bar c)$ satisfies $h+p\le1$ and $\bar c\ge\rho\alpha(h-\ell)$ and matches the two rates with $e_0(p)=e$. It has $p>\ell$ if and only if $\ell<0.004$.
\item[(ii)] Fix $\alpha\in(0,1]$, $\rho\in(0,1)$, and $\bar c>0$. For every $\delta_q\in(0,\min\{\bar c,0.038\}]$, set $p=0.004$, $\ell=0.042-\rho\alpha\delta_q^2/\bar c$, and $h=\ell+\delta_q$. This economy satisfies $h+p\le1$ and $\bar c\ge\rho\alpha(h-\ell)$ and matches the two rates. Allowing rewards raises the high-quality share by $\delta_q(1-\rho-\rho\alpha)^+/(2\bar c)$ and maximum platform profit by $\delta_q^2[(1-\rho-\rho\alpha)^+]^2/(4\bar c)$. Both gains vanish as $\delta_q\downarrow0$.
\end{enumerate}
\end{proposition}

The assumed low-quality utility determines whether the calibrated economy exhibits avoidance. To size a reward, a platform can vary bonus offers across creator cohorts and measure output quality under common preview and audit rules.

\begin{proposition}[Two Click Rates Do Not Identify the Outside-Option Distribution]\label{prop:outside-nonid}
Let costs be uniform and fix $(\ell,\alpha,\rho)=(0.0021,0.50,0.55)$. Consider economies that match the two rates with a $60.00\%$ high-quality share under full disclosure without rewards.
\begin{enumerate}
\item[(i)] With uniform outside options the central scenario is unique. With or without rewards, all optimal experiments have separations at most $\ell<p$, and the selection rule picks the cap.
\item[(ii)] With $G(u^{\mathrm o})=(u^{\mathrm o})^2$, such an economy exists with $(h,p,\bar c)\approx(2948.60,112.28,398.66)\times10^{-4}$ and satisfies $h+p\le1$ and $\bar c\ge\rho\alpha\bar\gamma_{q,G}$. With or without rewards, every optimal experiment reveals the stance.
\end{enumerate}
\end{proposition}

The calibrations favor opposite disclosure policies. A platform can vary preview precision on the same audited items and measure total viewing and the viewing gap between favorable and unfavorable verdicts.

\subsection{Audit-Contingent Stance Disclosure}\label{app:audit-contingent}
Retain uniform viewer outside options and perfect audits, and allow the general cost distribution $F$ in Section~\ref{sec:model}. Before investment, the platform commits to a finite stance-only rule common to items within each public audit outcome and to a reward $b\ge0$. After the audit outcome is realized, the applicable experiment draws its cue conditional on assigned stance. The reward is paid on every favorable verdict.

Let $v_\ell$ denote the viewing share of a verified low-quality item, averaged over the announced unfavorable-verdict experiment even if that verdict is off path. For $e\in[e_0(p),1]$, define $\underline v_\ell(e)\equiv\max\{\ell,d(h,p)-F^{-1}(e)/(\rho\alpha)\}$.

\begin{theorem}[Optimal Audit-Contingent Previews]\label{thm:audit-contingent}
\begin{enumerate}
\item[(i)] There is a profit-maximizing policy that fully discloses stance after a favorable verdict and for unaudited items and uses a binary symmetric experiment after an unfavorable verdict.
\item[(ii)] Maximum profit is attained by maximizing $\pi_p^{\mathrm{cond}}(e,v_\ell)$ over $e\in[e_0(p),1]$ and $v_\ell\in[\underline v_\ell(e),d(\ell,p)]$, where
\begin{equation}\label{eq:audit-contingent-profit}
\begin{aligned}
\pi_p^{\mathrm{cond}}(e,v_\ell)
&\equiv (1-\rho)\big\{\alpha[e\,d(h,p)+(1-e)v_\ell]+(1-\alpha)d(\bar q(e),p)\big\}
-\alpha e\,\underline b^{\mathrm{cond}}(e,v_\ell),\\
\underline b^{\mathrm{cond}}(e,v_\ell)
&\equiv [F^{-1}(e)-\rho\alpha(d(h,p)-v_\ell)]/\alpha
\end{aligned}
\end{equation}
and $\underline b^{\mathrm{cond}}(e,v_\ell)$ is the minimum implementing reward on this domain. At a fixed target, the upper endpoint of the $v_\ell$ interval is optimal if $e<1-\rho$ and the lower endpoint if $e>1-\rho$. Every point in the interval is optimal at $e=1-\rho$.
\end{enumerate}
For $p>\ell$, a binary symmetric experiment with separation $2v_\ell-\ell$ implements $v_\ell$. If $p\le\ell$, the interval reduces to $v_\ell=\ell$ and full disclosure implements it.
\end{theorem}

Section~\ref{sec:audit-contingent} explains the endpoint rule. At $e=1$, any unfavorable-verdict preview inducing full investment at zero reward matches the normalized lower endpoint's profit when the other previews reveal stance.

\begin{corollary}[Value of Conditioning at a Common Target]\label{cor:audit-contingent-cap}
Let $\ell<p\le h$ and take a target $e\in[e_0(\ell),1]$ implemented at the minimum reward under the common cap. Revealing stance after favorable verdicts and for unaudited items, while retaining the cap after unfavorable verdicts, preserves the target and reward. The platform profit gain is $(1-\rho)(1-\alpha)(p-\bar q(e))^+/2$, and consumer surplus strictly rises.
\end{corollary}

An editor can retain detailed stance information for verified high-quality items even when adding this detail generates no extra viewing revenue. Appendix~\ref{app:preview-examples} illustrates a case in which conditioning raises both investment and profit.

\subsection{Stance Information Outside the Platform's Control}\label{sec:outside-revelation}
Retain uniform viewer outside options and perfect audits, and allow general costs $F$. After investment and stance assignment, an outside source fully reveals the item's stance with probability $\lambda\in[0,1]$. The revelation event is independent of stance, quality, cost, and auditing, and viewers observe whether it occurs. Before investment, the platform commits to a finite common, audit-independent, stance-only preview for items without outside revelation and to a reward $b$ that applies in both branches. These conditions model a source that viewers sometimes recognize and that, when recognized, identifies the assigned stance.

For $p>\ell$, use $\nu_t$ from Theorem~\ref{thm:two-separations}(iii), with $t$ now the effective probability of full disclosure. When $\lambda<1$, the platform obtains $t\in[\lambda,1]$ by using full disclosure with probability $(t-\lambda)/(1-\lambda)$ on the unrevealed branch and the cap otherwise. At $\lambda=1$, all stances are known.

\begin{theorem}[Rewards and Disclosure with Outside Revelation]\label{thm:outside-revelation}
Let $p>\ell$.
\begin{enumerate}
\item[(i)] Any finite common policy can be replaced by a mixture $\nu_t$ with $t\ge\lambda$ that preserves the investment cutoff, high-quality share, and reward expenditure and weakly increases viewing and consumer surplus.
\item[(ii)] Under expected reward budget $\bar\sigma$, a target $e\in[e_0(p),1]$ is feasible exactly when $[\max\{\lambda,\underline t(e)\},\bar t(e)]$ in \eqref{eq:t-bounds} is nonempty. Maximizing $\pi_p(e,\nu_t)$ over feasible targets using the slope and endpoint rule of Theorem~\ref{thm:budget} on this interval attains the optimum over the common preview policies above.
\item[(iii)] At a fixed budget, maximized platform profit is nonincreasing in $\lambda$. If full disclosure is optimal at some $\lambda$, it remains an optimum at every higher $\lambda$.
\item[(iv)] If $F$ is convex on $[c_0(p),c_0(\nu_\lambda)]$, an optimum uses either $\nu_\lambda$ or full disclosure, both without rewards and with unconstrained rewards.
\end{enumerate}
If $p\le\ell$, effective experiments yield the same viewing and profit at each feasible target, and full disclosure is most informative.
\end{theorem}

Outside revelation sets a floor on how often viewers learn the exact stance. If that floor is below the effective full-disclosure probability chosen without outside revelation, the platform can preserve its policy by reducing disclosure on the unrevealed branch. Appendix~\ref{app:preview-examples} illustrates how a higher floor can constrain a budgeted program.

\begin{corollary}[Investment and Spending under Outside Revelation]\label{cor:outside-revelation}
For $p>\ell$, the largest no-reward share is $e_0(\nu_\lambda)$, which strictly decreases in $\lambda$. At any target $e\in[e_0(\nu_\lambda),1]$, the least implementing reward and expenditure are $\underline b(e,\nu_\lambda)$ and $\sigma(e,\nu_\lambda)$. For a common target $e\ge e_0(\ell)$, the reward difference relative to the cap without outside revelation is $\rho\lambda[\delta_q-\gamma_q(p)]$ per favorable verdict. The greatest share feasible under a fixed budget is nonincreasing in $\lambda$.
\end{corollary}

A platform can measure source recognition separately from the effectiveness of its own cue. Recognition can increase the cash needed to sustain the same quality target even if the platform keeps the cap on every item whose stance remains unknown.

\end{APPENDICES}

\theendnotes

\clearpage
\setcounter{page}{1}
\renewcommand*{\thepage}{O\arabic{page}}
\renewcommand*{\theHsection}{O.\thesection}
\pdfbookmark[0]{Additional E-Companion}{additional-e-companion}
\ECHead{Additional E-Companion for \PaperTitle}
Appendix~\ref{app:additional-proofs} proves the supplemental results in Appendix~\ref{app:variants} and gives auxiliary results. Appendix~\ref{app:additional-calibration} reports additional calibration analyses. Appendix~\ref{app:welfare-weight} studies the valuation of consumer surplus.

\begin{APPENDICES}
\renewcommand*{\thesection}{O\Alph{section}}

\setcounter{equation}{0}
\renewcommand*{\theequation}{O\arabic{equation}}
\renewcommand*{\theHequation}{O.\arabic{equation}}
\setcounter{theorem}{0}
\renewcommand*{\thetheorem}{O\arabic{theorem}}
\renewcommand*{\theHtheorem}{O.\arabic{theorem}}
\setcounter{corollary}{0}
\renewcommand*{\thecorollary}{O\arabic{corollary}}
\renewcommand*{\theHcorollary}{O.\arabic{corollary}}
\setcounter{proposition}{0}
\renewcommand*{\theproposition}{O\arabic{proposition}}
\renewcommand*{\theHproposition}{O.\arabic{proposition}}
\setcounter{lemma}{0}
\renewcommand*{\thelemma}{O\arabic{lemma}}
\renewcommand*{\theHlemma}{O.\arabic{lemma}}
\setcounter{figure}{0}
\renewcommand*{\thefigure}{O\arabic{figure}}
\renewcommand*{\theHfigure}{O.\arabic{figure}}
\setcounter{table}{0}
\renewcommand*{\thetable}{O\arabic{table}}
\renewcommand*{\theHtable}{O.\arabic{table}}

\section{Additional Technical Proofs}\label{app:additional-proofs}

\subsection{Proofs of the Supplemental Results}

\subsubsection*{Proof of Corollary~\ref{cor:regular}.}\label{app:cor-regular}
On $[e_0(m),1]$, $\sigma(e,m)$ in \eqref{eq:nu-defs} is continuous and strictly increasing, since $F^{-1}(e)-c_0(m)$ is nonnegative and strictly increasing there. Thus the feasible targets are $[e_0(m),e_{\bar\sigma}(m)]$. By \eqref{eq:Vbranches} and \eqref{eq:aj}, differentiating the branch objective on $(0,1)$ gives $\eta^j(m)-\mu(e)$, because $(F^{-1})'(e)=1/f(F^{-1}(e))$. This derivative is continuous and strictly decreasing, giving strict concavity and the stated maximizer by its sign. Maximizing $\max_j\pi_p^j(\cdot,m)$ over the feasible interval amounts to taking the larger branch maximum. For uniform costs, the derivative is $\eta^j(m)-2\bar ce$, yielding $e^j(m)$ when $e_{\bar\sigma}(m)=1$.
\Halmos

\subsubsection*{Proof of Theorem~\ref{thm:budget}.}\label{app:thm-budget}
Lemma~\ref{lem:reduction}(i) and (iii) replace any feasible policy by a mixture $\nu_t$ with the same target, weakly lower expenditure, and weakly higher profit. Conversely, every pair $(e,t)\in[0,1]^2$ with $e\ge e_0(\nu_t)$ and $\sigma(e,\nu_t)\le\bar\sigma$ is feasible at the minimum reward. This set is compact by continuity of the quantities in \eqref{eq:nu-defs} and contains $(e_0(\nu_t),t)$ for each $t$. The continuous profit therefore attains its maximum there. Each feasible $e$ satisfies $e\ge e_0(p)>0$.

At a given $e>0$, substituting $c_0(\nu_t)$ into $F^{-1}(e)\ge c_0(\nu_t)$ and $\sigma(e,\nu_t)\le\bar\sigma$ gives the feasible interval $[\underline t(e),\bar t(e)]$ if its lower endpoint does not exceed its upper endpoint, where
\begin{equation}\label{eq:t-bounds}
\underline t(e)\equiv\max\bigg\{0,\frac{\rho\alpha\delta_q-F^{-1}(e)}{\rho\alpha[\delta_q-\gamma_q(p)]}\bigg\},\qquad
\bar t(e)\equiv\min\bigg\{1,\frac{\bar\sigma/e-F^{-1}(e)+\rho\alpha\delta_q}{\rho\alpha[\delta_q-\gamma_q(p)]}\bigg\}.
\end{equation}
At fixed $e$, viewing is affine in $t$ by its definition in Section~\ref{sec:model}, and expenditure is affine in $t$ by \eqref{eq:nu-defs}. The slope of profit is $(1-\rho)[v(e,p)-\bar q(e)]-\rho\alpha[\delta_q-\gamma_q(p)]e$, so $t^*(e)$ attains the maximum over the interval. Applying this endpoint choice to a maximizing pair on the compact set proves attainment and optimality of the reduced problem.
\Halmos

\subsubsection*{Proof of Corollary~\ref{cor:mixed}.}\label{app:cor-mixed}
Here $h+p=1$, $p>h$, and $\bar c=\rho\alpha\delta_q$. Equations~\eqref{eq:Gamma}, \eqref{eq:V}, and \eqref{eq:nu-defs} give $c_0(\nu_t)=0.04-0.02t$, $v(e,\nu_t)=0.05+0.40e+t(0.25-0.20e)$, and $\sigma(e,\nu_t)=e[0.04e-c_0(\nu_t)]$. Since $\partial_e\pi_p(e,\nu_t)=0.36-0.18t-0.08e\ge0.10$, the highest feasible target is optimal at each $t$. Expenditure increases on $[e_0(\nu_t),1]$ and $\sigma(1,\nu_t)=0.02t$. Thus for $t\le\tfrac12$ the optimum is $e=1$, with profit $0.36+0.02t$. The reward is zero at $t=0$ and equals $\bar\sigma/\alpha=0.02$ at $t=\tfrac12$, where the budget binds.

For $t\in[\tfrac12,1]$, the budget-binding target $e_{\max}(t)=[c_0(\nu_t)+\sqrt{c_0(\nu_t)^2+0.16\bar\sigma}]/0.08$ has $e_{\max}'<0<e_{\max}''$ by differentiation. Profit $0.80v(e_{\max}(t),\nu_t)-\bar\sigma$ is strictly convex because the second derivative of viewing is $(0.40-0.20t)e_{\max}''-0.40e_{\max}'>0$. At $t=1$, $e_{\max}(1)=(1+\sqrt5)/4$ gives profit $0.27+0.04\sqrt5$, below $0.37$ at $t=\tfrac12$. Thus $(t,e)=(\tfrac12,1)$ uniquely maximizes profit among mixtures, which suffice by Theorem~\ref{thm:budget}.
\Halmos

\subsubsection*{Proof of Corollary~\ref{cor:outside-budget}.}
In Theorem~\ref{thm:two-separations}, the replacement keeps $e$ and $z$ fixed, so the minimum expenditure in \eqref{eq:outside-envelope} is unchanged. Conversely, every pair satisfying the additional constraint is feasible at the minimum reward. The budget restricts the theorem's compact feasible set to a closed, nonempty subset, since zero-reward targets remain feasible. The maximum thus exists and is attained with at most two separations. The full-disclosure replacement in Theorem~\ref{thm:curvature}(i) weakly lowers expenditure and therefore preserves feasibility.
\Halmos

\subsubsection*{Proof of Proposition~\ref{prop:noisy}.}\label{app:prop-noisy}
\textit{Part (i).} The posterior factorization in Section~\ref{sec:model} applies to the common experiment, using the means in \eqref{eq:yHL} and $\bar q(e)$ after no verdict when possible. High quality raises the probability of a favorable verdict by $\alpha(1-2\varepsilon)$, lowers that of an unfavorable verdict by the same amount, and leaves the probability of no verdict unchanged. Weighting viewing and reward by these differences gives the investment cutoff in \eqref{eq:noisy-fp}. Consistency requires that $e$ equal the mass of creators at or below the cutoff. The denominators in \eqref{eq:yHL} are positive on $[0,1]$. The right side of \eqref{eq:noisy-fp} is a continuous map from $[0,1]$ into itself, so it has a fixed point.

\textit{Part (ii).} Since $\varepsilon<1/2$, \eqref{eq:yHL} gives $y_h(e)\ge y_\ell(e)$, with equality at $e=0$ and $e=1$. Monotonicity of $d$ in $y$ gives the stated floor. Under the maintained cost support it is positive for $b>0$ and reaches $\underline e$ if the reward satisfies the stated bound. At $b=0$ and $e=0$, the cutoff is zero and $F(0)=0$.

\textit{Part (iii).} The probability of a favorable verdict is $\alpha[(1-\varepsilon)e+\varepsilon(1-e)]$, giving the stated expenditure.
\Halmos

\subsubsection*{Proof of Theorem~\ref{thm:noisy-coarse}.}\label{app:thm-noisy-coarse}
For every separation in this class, $d(y,m)=y$ for all posterior means in $[\ell,h]$. Average viewing is thus $\bar q(e)$ by iterated expectations. From \eqref{eq:yHL}, the posterior quality gap is $\delta_q e(1-e)/[(1-2\varepsilon)(\omega_\varepsilon+e(1-e))]$. Substituting into \eqref{eq:noisy-fp} with uniform costs yields $b=b_\varepsilon(e)$ at interior equilibria. At $e=1$ the posterior gap is zero, and saturation occurs exactly when $b\ge b_\varepsilon(1)=\bar c/[\alpha(1-2\varepsilon)]$. At $e=0$ the gap is also zero, so this share requires $b=0$.

At zero reward a positive interior root solves $\bar e=e+\omega_\varepsilon/(1-e)$. The right side strictly increases from $\omega_\varepsilon$ to infinity, so a root exists exactly when $\bar e>\omega_\varepsilon$. Solving for that root gives $e_\circ$. The fraction in \eqref{eq:noisy-target} composes $e(1-e)$ with the increasing, concave map $x\mapsto x/(\omega_\varepsilon+x)$. Since the inner map has second derivative $-2$, the fraction has strictly negative second derivative, and $b_\varepsilon''>0$ on $[0,1]$ using its defining formula. Thus $b_\varepsilon$ strictly increases to the right of its largest zero $e_\circ$, with $b_\varepsilon'(e_\circ)\ge0$. If $e_\circ>0$, strict convexity and the zeros at $0$ and $e_\circ$ rule out positive rewards for interior shares below $e_\circ$. These facts give the unique positive-reward equilibria and minimum implementing rewards.

On $[e_\circ,1]$, differentiating the expenditure gives $\sigma_\varepsilon''(e)=\alpha\{[\varepsilon+(1-2\varepsilon)e]b_\varepsilon''(e)+2(1-2\varepsilon)b_\varepsilon'(e)\}>0$. Platform profit on this interval is therefore strictly concave. Larger rewards than $b_\varepsilon(1)$ leave investment and viewing unchanged and increase expenditure. For $e_\circ>0$, the profit at the left endpoint of the target problem is $(1-\rho)\bar q(e_\circ)$, strictly above the profit $(1-\rho)\ell$ at the smallest zero-reward equilibrium. If the target maximizer is this left endpoint, continuity and strict monotonicity of $b_\varepsilon$ let positive rewards approach its value without attaining it. All other maximizers are implemented by the stated reward.
\Halmos

\subsubsection*{Proof of Proposition~\ref{prop:nonid}.}\label{app:prop-nonid}
Use units of $10^{-4}$ for utilities, clicks, costs, and profits. By the viewing calculation in Section~\ref{sec:model}, the full-disclosure click rates of matching and opposing viewers are, respectively,
\begin{equation}\label{eq:rates-fd}
\bar q(e)+p\qquad\text{and}\qquad
\alpha e(h-p)^++\alpha(1-e)(\ell-p)^++(1-\alpha)(\bar q(e)-p)^+.
\end{equation}

\textit{Part (i).} Matching the first rate gives $\bar q(e)=460.00-p$. If $p\ge\bar q(e)$, the opposing rate is at most $\alpha e[h-\bar q(e)]<\bar q(e)\le230.00$. Thus $p<\bar q(e)$ is necessary. In that region the opposing equation becomes $2p-\alpha(1-e)(p-\ell)^+=80.00$. Its left side is strictly increasing, with the unique solution $p=40.00+\alpha(1-e)(40.00-\ell)^+/[2-\alpha(1-e)]$. Hence $p>\ell$ exactly when $\ell<40.00$, and the other parameters must be $h=\ell+[460.00-p-\ell]/e$ and $\bar c=\rho\alpha\gamma_q(p)/e$ by Lemma~\ref{lem:demand}.

To verify feasibility, $40.00\le p<80.00$ implies $p<\bar q(e)$, and $\bar q(e)>\ell$ follows from $\bar q(e)>380.00$ when $\ell<40.00$ and $\bar q(e)=420.00$ otherwise. Thus $h>\bar q(e)$ and $h+p=460.00+(1/e-1)[\bar q(e)-\ell]<8{,}440.00$. By \eqref{eq:Gamma}, the cost bound reduces to $(1-e)\delta_q\ge(p-\ell)^+/2$. It holds if $p\le\ell$ and, if $p>\ell$, follows from $(1-e)\delta_q>60.00$ (using $\bar q(e)-\ell>340.00$ and $e\le0.85$) and $(p-\ell)/2<40.00$. The construction therefore satisfies $h+p\le1$ and $\bar c\ge\rho\alpha(h-\ell)$ and both rate equations, with $e_0(p)=e$.

\textit{Part (ii).} The construction gives $40.00<\ell<420.00$ since $0<\rho\alpha\delta_q^2/\bar c<\delta_q\le380.00$. Hence $h+p<840.00$ and $\bar c>\rho\alpha\delta_q$. Because $p<\ell$, all experiments give the demand and investment incentives of the cap. The zero-reward share $\bar e=\rho\alpha\delta_q/\bar c$ gives $\bar q(\bar e)=420.00$, which matches both rates in \eqref{eq:rates-fd}. At a minimum reward, profit as a function of the target is a quadratic with coefficient $-\bar c$ on $e^2$ and vertex $e^\circ=\delta_q(1-\rho+\rho\alpha)/(2\bar c)\le\frac12$, by \eqref{eq:nu-defs}. Maximizing on $[\bar e,1]$ raises the share by $(e^\circ-\bar e)^+$ and the profit by $\bar c[(e^\circ-\bar e)^+]^2$ by completing the square. Substituting $e^\circ-\bar e=\delta_q(1-\rho-\rho\alpha)/(2\bar c)$ gives the stated gains and limits.
\Halmos

\subsubsection*{Proof of Proposition~\ref{prop:outside-nonid}.}\label{app:prop-outside-nonid}
\textit{Part (i).} Proposition~\ref{prop:nonid}(i) gives the unique calibration $(h,p,\bar c)=(18427/270000,379/90000,7733/259200)$. Since $\bar q(e_0(m))>m$ for $m\in\{\ell,p\}$, branch~$\mathrm I$ of \eqref{eq:Vbranches} gives viewing at every feasible target. By Proposition~\ref{prop:two-candidates}, the resulting profit gaps are $\pi_{p,0}(\ell)-\pi_{p,0}(p)=7201/37000000>0$ without rewards and $\pi_{p,\mathrm \sigma}(\ell)-\pi_{p,\mathrm \sigma}(p)=90041/488400000>0$ with rewards. Theorem~\ref{thm:general}(iii) and the selection proof of Theorem~\ref{thm:joint-finite} characterize the optima and select the cap.

\textit{Part (ii).} For $e=3/5$ and $\ell<p<\bar q(e)<h$ with $h+p<1$, the quadratic click rates have gap $(12/5)ph+(\ell^2+6\ell p+p^2)/5$ and opposing rate $(3/10)(h-p)^2+\tfrac12[\bar q(e)-p]^2$. Equating the gap to $1/125$ gives $ph=a(p)$, where $a(p)=(1/25-\ell^2-6\ell p-p^2)/12$. The opposing-rate equation at $19/500$, multiplied by $p^2$, then reads $q_4(p)=0$ for
\[
q_4(p)=\tfrac3{10}[a(p)-p^2]^2+\tfrac12[\tfrac35a(p)+\tfrac25\ell p-p^2]^2-\tfrac{19}{500}p^2.
\]
At $p_L=1122793/10^8$ and $p_U=1122794/10^8$, exact substitution gives $10^{12}q_4(p_L)\in(3,4)$ and $10^{12}q_4(p_U)\in(-6,-5)$. A root lies between them by continuity. The ratio $a(p)/p$ is positive and decreasing on this bracket, and its endpoint values put $h=a(p)/p$ in $2948600<10^7h<2948604$. These bounds verify the assumed branch and $h+p<1$, so the two rates match.

By Lemma~\ref{lem:power-demand}(iv), $\bar\gamma_{q,G}=\gamma_{q,G}(p)>0$. Set $\bar c=\rho\alpha\gamma_{q,G}(p)/e$ to obtain the required cost bound and $e_{0,G}(p)=e$. Substitution of the brackets into $\bar c=(11/24)[h^2-\ell^2+(p-\ell)^2/2]$ gives $398656<10^7\bar c<398658$, yielding the stated rounding together with the brackets for $p$ and $h$. Theorem~\ref{thm:curvature}(iii) gives full disclosure with or without rewards.
\Halmos

\subsubsection*{Proof of Theorem~\ref{thm:audit-contingent}.}\label{app:thm-audit-contingent}
\textit{Beliefs and investment.} Conditional on the audit outcome, the stance prior is uniform and the applicable cue depends only on stance. The posterior of quality therefore depends only on the audit outcome, with the full-support belief convention of Section~\ref{sec:model}. At each feasible signal pair, \eqref{eq:d} applies with separation computed from the experiment for that audit outcome. Let $v_h$ and $v_\varnothing(e)$ be the counterparts of $v_\ell$ at posterior qualities $h$ and $\bar q(e)$. A creator's unaudited viewing is common to both qualities. The investment cutoff is $\rho\alpha(v_h-v_\ell)+\alpha b$, and the share is $F$ evaluated at this cutoff, using the extensions of $F$ in Section~\ref{sec:model}. The cutoff is independent of $e$, so the continuation investment share is unique. Aggregate viewing is $\alpha[ev_h+(1-e)v_\ell]+(1-\alpha)v_\varnothing(e)$.

\textit{Reducing the policy class.} By \eqref{eq:d}, $d(y,m)$ increases weakly in $m$. Replace the favorable-verdict experiment by full disclosure and the reward by $[b-\rho(d(h,p)-v_h)]^+$. If the adjustment preserves the cutoff, viewing weakly rises and expenditure weakly falls. Otherwise the new reward is zero and the cutoff increases. With full disclosure after favorable verdicts, viewing is increasing in $e$ because $d(h,p)>d(\ell,p)\ge v_\ell$ and $v_\varnothing(e)$ is nondecreasing. Thus viewing weakly rises and zero expenditure weakly improves profit. Full disclosure for unaudited items can then increase viewing without affecting the cutoff or reward. At $\alpha=1$, the unaudited rule is immaterial.

\textit{Targets and optimal previews.} With these two experiments fixed at full disclosure, $v_\ell$ ranges over $[\ell,d(\ell,p)]$. For $p>\ell$, \eqref{eq:d} gives $d(\ell,2v_\ell-\ell)=v_\ell$ for $2v_\ell-\ell\in[\ell,p]$. For $p\le\ell$, all experiments give $v_\ell=\ell$. In this reduced class, the smallest cutoff is $c_0(p)$, attained at $v_\ell=d(\ell,p)$ and $b=0$, so the smallest target is $e_0(p)$. For $e<1$, exact implementation requires $F^{-1}(e)=\rho\alpha[d(h,p)-v_\ell]+\alpha b$. The reward is nonnegative exactly when $v_\ell\ge\underline v_\ell(e)$. At $e=1$, if $v_\ell<\underline v_\ell(1)$, the unrewarded cutoff exceeds $\bar c$, so setting $b=0$ preserves full investment and weakly raises profit. Raising $v_\ell$ to $\underline v_\ell(1)$ then preserves full investment and zero expenditure. Since unfavorable verdicts are off path, it also preserves viewing. For $v_\ell\ge\underline v_\ell(1)$, the least reward sets the cutoff at $\bar c$. In particular, this argument allows $\rho\alpha[d(h,p)-\ell]>\bar c$.

On the resulting domain, the minimum reward and profit are \eqref{eq:audit-contingent-profit}. The coefficient on $v_\ell$ is $\alpha[(1-\rho)(1-e)-\rho e]=\alpha(1-\rho-e)$. The interval is nonempty for every $e\ge e_0(p)$ because $F^{-1}(e)\ge c_0(p)$ under the maintained bound $c_0(p)\le\rho\alpha\delta_q\le\bar c$. Continuity of $F^{-1}$ gives a compact feasible set and a continuous objective, so the maximum is attained.
\Halmos

\subsubsection*{Proof of Corollary~\ref{cor:audit-contingent-cap}.}\label{app:cor-audit-contingent-cap}
Since $p\le h$, $d(h,p)=d(h,\ell)=h$, and the low-verdict cap gives $d(\ell,\ell)=\ell$. Thus the cutoff and minimum reward are unchanged. Only unaudited viewing changes, by $(1-\alpha)[d(\bar q(e),p)-d(\bar q(e),\ell)]=(1-\alpha)(p-\bar q(e))^+/2$ by \eqref{eq:d}. Multiplying by $1-\rho$ gives the profit gain. By \eqref{eq:psi}, surplus is strictly increasing in separation on $[\ell,p]$ at each posterior mean quality. The favorable-verdict branch has positive mass $\alpha e$, so its surplus rises strictly, and the other branches weakly gain.
\Halmos

\subsubsection*{Proof of Theorem~\ref{thm:outside-revelation}.}\label{app:thm-outside-revelation}
\textit{Part (i).} With outside revelation, separation is $p$. Conditional on no outside revelation, independence leaves the original stance prior and audit law. Apply Lemma~\ref{lem:reduction}(iii) to the latter branch. The resulting cap/full mixture preserves its viewing premium and weakly raises viewing at each target. It also weakly raises consumer surplus. For $m\le\ell$, \eqref{eq:psi} and \eqref{eq:C} give $w_v(e,m)\le w_v(e,\ell)$. For $m>\ell$, the ratio $[w_v(e,m)-w_v(e,\ell)]/[\delta_q-\gamma_q(m)]$ is nondecreasing in $m$. Up to $h$, this follows from convexity of $w_v(e,\cdot)$ and the affine denominator $(m-\ell)/2$. Beyond $h$, the denominator is constant and $w_v(e,\cdot)$ is increasing. The two expressions agree at $h$. Thus $w_v(e,m)-w_v(e,\ell)$ is bounded above by the ratio at $p$ times $\delta_q-\gamma_q(m)$ for all feasible $m$. Averaging over the residual experiment gives the surplus bound for the same replacement as in Lemma~\ref{lem:reduction}(iii). If the replacement uses full disclosure with probability $t'$ on the unrevealed branch, the effective probability is $t=\lambda+(1-\lambda)t'$. Adding the unchanged revelation branch and keeping the reward preserves the effective premium, cutoff, target, and expenditure. At $\lambda=1$, only full disclosure is relevant.

\textit{Parts (ii) and (iii).} Impose $t\ge\lambda$ on the feasible set in the proof of Theorem~\ref{thm:budget}. The set stays compact and contains the zero-reward target of full disclosure, so the reduced maximum exists. The lower bound on $t$ becomes $\max\{\lambda,\underline t(e)\}$. At fixed $e$, the affine profit and its slope are unchanged, so an endpoint is optimal and either endpoint suffices at zero slope. Increasing $\lambda$ shrinks the feasible set while leaving the value of each feasible pair $(e,t)$ unchanged. Since full disclosure is feasible at every $\lambda$ with the same set of rewards, its optimality persists once attained.

\textit{Part (iv).} Under the stated convexity of $F$, the proof of Lemma~\ref{lem:reduction}(iv) on $[\lambda,1]$ gives strict convexity of $v_0(\nu_t)$ there if $\lambda<1$. This yields the two endpoints without rewards. With unconstrained rewards, profit at a fixed target is maximized at an endpoint of $[\max\{\lambda,\underline t(e)\},1]$. An interior lower endpoint implements $e=e_0(\nu_t)$ at zero reward. By strict convexity its profit is smaller than the greater of the two zero-reward endpoint profits, which in turn is bounded above by the optimized endpoint profit. Thus one of $\nu_\lambda$ and full disclosure attains the maximum. For $p\le\ell$, \eqref{eq:d} and \eqref{eq:Gamma} give identical viewing and investment incentives across all effective experiments, and full disclosure reveals the stance.
\Halmos

\subsubsection*{Proof of Corollary~\ref{cor:outside-revelation}.}\label{app:cor-outside-revelation}
The largest effective viewing premium is $\gamma_q(\nu_\lambda)=(1-\lambda)\delta_q+\lambda\gamma_q(p)$, attained by the cap on the unrevealed branch. It strictly decreases in $\lambda$ for $p>\ell$. Consequently $e_0(\nu_\lambda)=F(c_0(\nu_\lambda))$ is the greatest unrewarded share and decreases strictly. For any target at least this large, \eqref{eq:nu-defs} gives the least reward and expenditure by using this maximal premium. Subtracting the reward for $\nu_0$ at a common feasible target gives the stated difference. The nested feasible sets of Theorem~\ref{thm:outside-revelation}(ii) imply the result for the greatest budget-feasible share.
\Halmos

\subsection{Auxiliary Results and Proofs}

\begin{lemma}[Experiment Reduction]\label{lem:reduction}
Fix a finite stance experiment with separation distribution $\nu$ and a reward $b\ge0$.
\begin{enumerate}
\item[(i)] Up to indifferent agents of measure zero, the continuation equilibrium is unique. Creators invest at costs $c\le c_0(\nu)+\alpha b$, so $e=F(\min\{c_0(\nu)+\alpha b,\bar c\})$. Total viewing, consumer surplus, and reward expenditure are $v(e,\nu)$, $w_v(e,\nu)$, and $\alpha be$. The feasible targets are $[e_0(\nu),1]$, with minimum reward $\underline b(e,\nu)$ and corresponding expenditure and profits given by \eqref{eq:nu-defs}. The experiment enters only through $\nu$.
\item[(ii)] Every finitely supported distribution on $[0,p]$ is induced by a symmetric experiment. Under a symmetric experiment, expected viewing conditional on the audit signal is independent of the item's stance.
\item[(iii)] Let $p>\ell$ and use $\nu_t$ from Theorem~\ref{thm:two-separations}(iii), implemented by publicly selecting full disclosure with probability $t$ and the cap otherwise. Set $\gamma=[\delta_q-\gamma_q(\nu)]/[\delta_q-\gamma_q(p)]$. Then $\gamma\in[0,1]$ and $\nu_\gamma$ preserves $\gamma_q(\nu)$ and weakly raises viewing at every $e\in[0,1]$. Thus $c_0$, $e_0$, $\underline b$, and $\sigma$ are unchanged, and profit weakly increases at every feasible target. We have $\gamma=0$ exactly when all separations are at most $\ell$, with equal viewing at every target. If $\gamma=1$, equality of viewing at any target requires every separation to equal $p$.
\item[(iv)] If $p>\ell$ and $F$ is convex on $[\rho\alpha\gamma_q(p),\rho\alpha\delta_q]$, then $t\mapsto v_0(\nu_t)$ is strictly convex on $[0,1]$.
\item[(v)] If $p>\ell$, every experiment whose separations are at most $\ell$ is a garbling of the cap.
\end{enumerate}
\end{lemma}

\subsubsection*{Proof of Lemma~\ref{lem:reduction}.}
\textit{Part (i).} Section~\ref{sec:model} gives the two posterior utilities $y(s_q)\pm m(s_c)$ at each feasible signal pair. Thus \eqref{eq:d} and \eqref{eq:psi} give viewing and surplus conditional on the signals. Averaging over the audit and stance signals gives $v(e,\nu)$ as in Section~\ref{sec:model} and $w_v(e,\nu)$ by \eqref{eq:C} and \eqref{eq:nu-defs}.

The stance signal is independent of a creator's quality choice. Hence the unaudited viewing term cancels from her incentive to invest, leaving $\rho\alpha\,\mathbb E_\nu[d(h,M)-d(\ell,M)]+\alpha b=c_0(\nu)+\alpha b$ by \eqref{eq:Gamma} and \eqref{eq:nu-defs}. The cutoff is independent of $e$, so it determines a unique consistent share. The beliefs and viewing choices above then determine the continuation equilibrium up to indifference. Since $c_0(\nu)\le\rho\alpha\delta_q\le\bar c$, a reward that implements $e<1$ must set the cutoff at $F^{-1}(e)$, and a reward that implements $e=1$ need only bring it to $\bar c$. This gives $\underline b(e,\nu)$ for $e\in[e_0(\nu),1]$. A mass $\alpha e$ of items receives the bonus and the bottom $e$ cost quantiles incur $K(e)$, so the expenditure and profit formulas follow from \eqref{eq:nu-defs}.

\textit{Part (ii).} Draw a separation $x$ from the desired distribution independently of stance, then use a binary symmetric experiment of accuracy $\tfrac12(1+x/p)$ and report $x$ along with its signal. By \eqref{eq:ms}, the separation is $x$ and the resulting experiment is symmetric. For any symmetric experiment, the defining bijection preserves separations by \eqref{eq:ms} and exchanges the two conditional signal laws. Reindexing $\sum_{s_c}\Pi(s_c\mid t_c)d(y,m(s_c))$ by this bijection yields the same viewing for either stance.

\textit{Part (iii).} The public randomization following Theorem~\ref{thm:two-separations} implements $\nu_t$. By \eqref{eq:Gamma}, $\gamma_q$ is nonincreasing, equals $\delta_q$ exactly for $m\le\ell$, and is strictly decreasing on $[\ell,h]$. Hence $\gamma\in[0,1]$ and $\gamma_q(\nu_\gamma)=\gamma_q(\nu)$.

For fixed $e$, \eqref{eq:d} and \eqref{eq:V} give $v(e,m)=\bar q(e)$ when $m\le\ell$. For $m>\ell$, the ratio $\zeta(m)=[v(e,m)-\bar q(e)]/[\delta_q-\gamma_q(m)]$ is
\[
\zeta(m)=
\begin{cases}
\alpha(1-e)+(1-\alpha)\big[1-\delta_q e/(m-\ell)\big]^+,&\ell<m\le h,\\
[m-\bar q(e)]/\delta_q,&m>h.
\end{cases}
\]
Both branches are nondecreasing and agree at $h$, so $v(e,m)-\bar q(e)\le \zeta(p)[\delta_q-\gamma_q(m)]$ for all $m\in[0,p]$. Averaging yields $v(e,\nu)-\bar q(e)\le\gamma[v(e,p)-\bar q(e)]$, which proves the viewing comparison. The expenditure and profit claims then follow from \eqref{eq:nu-defs}.

Since each feasible signal has positive probability, $\gamma=0$ forces all separations to be at most $\ell$ and gives equality in viewing. Conversely, such separations give $\gamma=0$. If $\gamma=1$, each separation must achieve $\gamma_q(p)$. This forces $m(s_c)=p$ when $p\le h$ and $m(s_c)\ge h$ when $p>h$. In the latter case, $v(e,m)=\tfrac12[m+\bar q(e)]$ on $[h,p]$ is strictly increasing, so equality with $v(e,p)$ requires $m(s_c)=p$ for every signal.

\textit{Part (iv).} The cutoff $c_0(\nu_t)$ decreases affinely between the two endpoints of the assumed interval of convexity for $F$. Thus $e(t)\equiv e_0(\nu_t)$ is convex and strictly decreasing. By \eqref{eq:d} and \eqref{eq:V}, the sorting term $2[v(e,p)-\bar q(e)]$ is a maximum of affine functions $\iota_j-\lambda_j e$ with $0<\lambda_j\le\delta_q$. For $p<h$, the two slopes are $-\alpha(p-\ell)$ and $-\alpha(p-\ell)-(1-\alpha)\delta_q$. For $p\ge h$, the sole slope is $-\delta_q$. Consequently, $v_0(\nu_t)$ is the maximum over $j$ of $\ell+(\delta_q-\tfrac12\lambda_j t)e(t)+\tfrac12\iota_jt$.

For each $j$, let $a(t)=\delta_q-\tfrac12\lambda_jt>0$. For distinct $t,t'$ and $\theta\in(0,1)$, convexity bounds $e(\theta t+(1-\theta)t')$ by the weighted mean of $e(t)$ and $e(t')$. Multiplying by the positive $a(\theta t+(1-\theta)t')=\theta a(t)+(1-\theta)a(t')$ gives a strict upper bound by $\theta a(t)e(t)+(1-\theta)a(t')e(t')$: the difference between this last expression and the product of weighted means is $\theta(1-\theta)[a(t)-a(t')][e(t)-e(t')]>0$. Each branch is therefore strictly convex, and its finite maximum is strictly convex.

\textit{Part (v).} By \eqref{eq:ms}, the posterior for stance $+1$ lies in $[1-\beta_c,\beta_c]$ whenever $m(s_c)\le\ell$. For a cap signal $j\in\{-1,+1\}$, draw $s_c$ with probability $\tau(s_c\mid j)=[\beta_c\Pi(s_c\mid j)-(1-\beta_c)\Pi(s_c\mid-j)]/(2\beta_c-1)$. The posterior bounds give nonnegativity, and summing over $s_c$ gives one. For each stance $j$, composing with the cap yields $\beta_c\tau(s_c\mid j)+(1-\beta_c)\tau(s_c\mid-j)=\Pi(s_c\mid j)$, proving the garbling.
\Halmos

\begin{lemma}[Reduction and Demand Properties Under General Outside Options]\label{lem:outside-demand}
Let $U^{\mathrm o}$ have CDF $G$ as in Section~\ref{sec:outside}.
\begin{enumerate}
\item[(i)] For any finite experiment and $b\ge0$, the continuation equilibrium and outcome formulas of Lemma~\ref{lem:reduction}(i) hold with the $G$-indexed quantities from Section~\ref{sec:outside}. For the target implementation and minimum-reward formulas, assume $\bar c\ge\rho\alpha\bar\gamma_{q,G}$. Under a symmetric experiment, expected viewing conditional on the audit signal is independent of the item's stance.
\item[(ii)] On $[\ell,h]\times[0,p]$, (a) $d_G$ and $\psi_G$ are continuous and strictly increasing in $y$, so $\gamma_{q,G}(m)>0$. (b) $\psi_G(y,\cdot)$ is strictly increasing. (c) $d_G(y,\cdot)$ is nondecreasing if $G$ is convex on $[0,h+p]$.
\item[(iii)] Suppose $p>\ell$ and $G$ has a density $g$ continuous on $(0,1]$ with finite right limit $g(0^+)$. At $\ell$, the right derivative minus the left derivative is $-\tfrac12g(0^+)$ for $\gamma_{q,G}$ and $\tfrac12\alpha(1-e)g(0^+)$ for $v_G(e,\cdot)$ at every $e\in(0,1]$.
\end{enumerate}
\end{lemma}

\subsubsection*{Proof of Lemma~\ref{lem:outside-demand}.}
\textit{Part (i).} Averaging over the two posterior utilities gives the viewing rate $d_G(y,m)$ defined in Section~\ref{sec:outside} and the surplus
\[
\psi_G(y,m)=\tfrac12\Big[\int_0^{y+m}G(\upsilon)\,d\upsilon+\int_0^{(y-m)^+}G(\upsilon)\,d\upsilon\Big].
\]
As in Lemma~\ref{lem:reduction}(i), unaudited viewing cancels from the investment gain, which is $c_{0,G}(\nu)+\alpha b$, with $c_{0,G}(\nu)=\rho\alpha\gamma_{q,G}(\nu)$. The equilibrium and implementation arguments apply with $c_{0,G}(\nu)\le\rho\alpha\bar\gamma_{q,G}\le\bar c$ for implementation. The symmetry argument in Lemma~\ref{lem:reduction}(ii) uses only the common separation of paired signals and applies with $d_G$.

\textit{Part (ii).} In the formulas for $d_G$ and $\psi_G$, the first term increases strictly with $y$ and the second weakly, since $G$ is strictly increasing and $y+m\le1$. Continuity and the strict positivity of $\gamma_{q,G}$ follow. For $m'>m$, the gain in the first surplus integral is strictly larger than $(m'-m)G(y+m)$, whereas the loss in the second is at most $(m'-m)G((y-m)^+)\le(m'-m)G(y+m)$. This proves (b). For (c), if $m'\le y$, the increment of convex $G$ on $[y+m,y+m']$ is at least that on $[y-m',y-m]$. If $m\ge y$, only the first demand term varies. An interval crossing $y$ can be split there by continuity.

\textit{Part (iii).} At $m=\ell$, the only possible kink in either expression is from $G((\ell-m)^+)$. Its left derivative is $-g(0^+)$, because $G(x)/x\to g(0^+)$ as $x\downarrow0$, and its right derivative is zero. The coefficient of this term is $-\tfrac12$ in $\gamma_{q,G}$ and $\tfrac12\alpha(1-e)$ in $v_G(e,\cdot)$. Here $\bar q(e)>\ell$ for $e>0$, so the unaudited term is differentiable at $\ell$.
\Halmos

\begin{lemma}[Power Distributions]\label{lem:power-demand}
Let $G(u^{\mathrm o})=(u^{\mathrm o})^{\kappa_G}$ on $[0,1]$ with $\kappa_G>0$.
\begin{enumerate}
\item[(i)] If $0<\kappa_G<1$, $\gamma_{q,G}$ increases strictly up to $\min\{\ell,p\}$ and decreases strictly thereafter if $p>\ell$. For every $y\in[\ell,h]$, $d_G(y,\cdot)$ decreases strictly on $[0,\min\{y,p\}]$.
\item[(ii)] If $\kappa_G=1$, then $\gamma_{q,G}=\gamma_q$.
\item[(iii)] If $1<\kappa_G<2$, the equation $(h+m)^{\kappa_G-1}-(h-m)^{\kappa_G-1}=(\ell+m)^{\kappa_G-1}$ has a unique solution $m^\dagger\in(\ell,h)$. On $[0,p]$, $\gamma_{q,G}$ decreases strictly up to $\min\{m^\dagger,p\}$ and increases strictly thereafter if $p>m^\dagger$. Thus $\bar\gamma_{q,G}=\max\{\gamma_{q,G}(0),\gamma_{q,G}(p)\}$.
\item[(iv)] If $\kappa_G=2$, $\gamma_{q,G}$ is constant up to $\min\{\ell,p\}$ and increases strictly thereafter if $p>\ell$. If $\kappa_G>2$, it increases strictly on $[0,p]$.
\item[(v)] If $\kappa_G>1$, $d_G(y,\cdot)$ increases strictly on $[0,p]$ for every $y\in[\ell,h]$.
\end{enumerate}
\end{lemma}

\subsubsection*{Proof of Lemma~\ref{lem:power-demand}.}
Write $k=\kappa_G$ and $\phi(x)=x^{k-1}$ for $x>0$, with $\phi(x)=0$ for $x\le0$. Away from $\ell$ and $h$, the sign of $\gamma_{q,G}'$ is the sign of $\phi(h+m)-\phi(h-m)-\phi(\ell+m)+\phi(\ell-m)$. For $0<m<\ell$, this compares equal-length increments of $\phi$ centered at $h$ and $\ell$. For $m>h$, it is the sign of $\phi(h+m)-\phi(\ell+m)$. Continuity extends the resulting monotonicity to the endpoints of the respective feasible intervals.

\textit{Parts (i) and (ii).} If $0<k<1$, strict convexity of $\phi$ on $(0,\infty)$ gives a positive sign below $\ell$. Strict decrease of $\phi$ gives a negative sign above $\ell$, including on $(\ell,h)$ where $\phi(\ell-m)=0$. For $0<m<y$, $\partial_m d_G(y,m)=\tfrac{k}{2}[\phi(y+m)-\phi(y-m)]<0$. At $k=1$, $G$ is uniform.

\textit{Part (iii).} Strict concavity of $\phi$ on $(0,\infty)$ gives a negative sign below $\ell$, and strict increase gives a positive sign above $h$. On $(\ell,h)$, let $D(m)=\phi(h+m)-\phi(h-m)-\phi(\ell+m)$. Strict subadditivity of $x^{k-1}$ gives $D(\ell)<0$, and $D(h)=\phi(2h)-\phi(h+\ell)>0$. Moreover, $D''(m)=(k-1)(k-2)[(h+m)^{k-3}-(h-m)^{k-3}-(\ell+m)^{k-3}]>0$. The bracket is negative since $k-3<0$, and the prefactor is negative. The continuous, strictly convex $D$ has a zero between $\ell$ and $h$, and a second zero to its right would contradict the increasing secant slopes from the negative value $D(\ell)$. The unique turning point gives an endpoint maximum.

\textit{Part (iv).} For $k=2$, the derivative is $0$ below $\ell$, $m-\ell$ between $\ell$ and $h$, and $\delta_q$ above $h$. For $k>2$, strict convexity and strict increase of $\phi$ give positive signs below $\ell$ and above $h$, respectively. On $(\ell,h)$, superadditivity gives $\phi(h+m)-\phi(h-m)\ge\phi(2m)>\phi(\ell+m)$.

\textit{Part (v).} For $k>1$, the extension of $\phi$ by zero gives $\partial_m d_G(y,m)=\tfrac{k}{2}[\phi(y+m)-\phi(y-m)]>0$ for $m>0$ in the feasible interior, since $y+m>0$ and $\phi$ is strictly increasing on $(0,\infty)$.
\Halmos

\begin{proposition}[Local Test at the Avoidance Boundary]\label{prop:outside-boundary}
Suppose $p>\ell$, and let $G$ have a density $g$ continuous on $(0,1]$ with finite right limit $g(0^+)$. Consider binary symmetric experiments without rewards. Let $c_\ell=c_{0,G}(\ell)\in(0,\bar c)$ and $e_\ell=e_{0,G}(\ell)$, and suppose $F$ has a density $f$ continuous at $c_\ell$. The one-sided derivatives of $v_{0,G}$ at $\ell$ are
\[
v_{0,G}'(\ell^\pm)=\partial_m^\pm v_G(e_\ell,\ell)+\rho\alpha f(c_\ell)\gamma_{q,G}'(\ell^\pm)\partial_e v_G(e_\ell,\ell).
\]
The right derivative minus the left derivative is $\tfrac12\alpha g(0^+)[1-e_\ell-\rho f(c_\ell)\partial_e v_G(e_\ell,\ell)]$. Under uniform outside options, the left derivative is zero and the right derivative is the one in Theorem~\ref{thm:hazard}(i).
\end{proposition}

\subsubsection*{Proof of Proposition~\ref{prop:outside-boundary}.}
Since $F'(c_\ell)=f(c_\ell)$ and $c_\ell$ is interior, the one-sided derivatives of $e_{0,G}$ are $\rho\alpha f(c_\ell)\gamma_{q,G}'(\ell^\pm)$. Near $(e_\ell,\ell)$, $\bar q(e)>\ell$ and $v_G$ is continuously differentiable up to the boundary on each side of $m=\ell$. Indeed, the only term with a kink there is $G((\ell-m)^+)$, whose one-sided derivatives exist by Lemma~\ref{lem:outside-demand}(iii) and are approached continuously by the respective derivatives on either side. The one-sided chain rule gives the stated derivatives, and their difference follows from Lemma~\ref{lem:outside-demand}(iii).

Let $\bar q_\ell=\bar q(e_\ell)$. Differentiating the $G$ counterpart of \eqref{eq:V} using the definition of $d_G$ gives
\begin{align*}
2\partial_m^+v_G(e_\ell,\ell)
 &=\alpha e_\ell[g(h+\ell)-g(h-\ell)]+\alpha(1-e_\ell)g(2\ell)+(1-\alpha)[g(\bar q_\ell+\ell)-g(\bar q_\ell-\ell)],\\
2\gamma_{q,G}'(\ell^+)&=g(h+\ell)-g(h-\ell)-g(2\ell),\\
2\partial_ev_G(e_\ell,\ell)&=2\alpha\gamma_{q,G}(\ell)+(1-\alpha)\delta_q[g(\bar q_\ell+\ell)+g(\bar q_\ell-\ell)].
\end{align*}
Under uniform outside options, the left derivative vanishes by \eqref{eq:Gamma} and \eqref{eq:V}, and the right derivative is given by Theorem~\ref{thm:hazard}(i).
\Halmos

\subsection{Further Results on Exposure, Welfare, and Disclosure}

\subsubsection*{Valuing Exposure with General Costs.}
Let $p>\ell$, $\pi_{p,0}(\ell)>\pi_{p,0}(p)$, and let costs be uniform or satisfy Theorem~\ref{thm:hazard}(iii). Among platform-optimal experiments without rewards, an evaluator maximizes $w^{(\varpi)}(e_0(\nu),\nu)+\xi\chi$ with $\xi\ge0$, using the weighted objective for finite experiments in Appendix~\ref{app:welfare-weight}. Theorems~\ref{thm:general}(iii) and~\ref{thm:hazard}(iii) identify the eligible experiments as those with all separations at most $\ell$. On this set, Proposition~\ref{prop:general-welfare}(i) and \eqref{eq:nu-defs} make both $v-K(e_0(\nu))$ and $w_v+p\chi$ constant. The objective therefore varies only through $(\varpi-\xi/p)w_v$. Since $w_v$ increases with $\mathbb{E}_{M\sim\nu}[M^2]$, the cap is optimal if $\xi<\varpi p$, omission is optimal if $\xi>\varpi p$, and all eligible experiments tie at $\xi=\varpi p$. The first two cases require all separations to be $\ell$ and zero, respectively.

\subsubsection*{Welfare Derivative at a Platform-Optimal Target.}
Fix a finite experiment with distribution $\nu$ and uniform viewer outside options. Let $e_{p}\in(e_0(\nu),1)$ maximize platform profit, and suppose $F$ has a density $f$ positive and continuous at $F^{-1}(e_{p})$. Then $F^{-1}$ and $\sigma(\cdot,\nu)$ are differentiable there. By \eqref{eq:B-Vsplit-nu}, if $\alpha<1$ and $\bar q(e_{p})$ belongs to the support of $\nu$, viewing has an upward kink: each term $d(\bar q(e),M)$ is convex in $e$, and the term with $M=\bar q(e_{p})$ has a strictly positive slope jump. This gives $\pi_{p,+}'>\pi_{p,-}'$, contrary to $\pi_{p,-}'\ge0\ge\pi_{p,+}'$ at an interior optimum. If $\alpha=1$, viewing is affine in $e$.

Thus viewing is differentiable at $e_{p}$. From \eqref{eq:nu-defs}, the first-order condition gives $(1-\rho)\partial_e v=F^{-1}(e_{p})+e_{p}/f(F^{-1}(e_{p}))-c_0(\nu)$. Substituting this and the derivative of \eqref{eq:B-Vsplit-nu} into $\partial_e w$ gives
\begin{equation}\label{eq:W-gap-nu}
 \frac{\partial w(e_{p},\nu)}{\partial e}=\frac{\partial w_v(e_{p},\nu)}{\partial e}+\rho(1-\alpha)\delta_q\,\mathbb{E}_{M\sim\nu}\bigg[\frac{\partial d(\bar q(e_{p}),M)}{\partial y}\bigg]+\frac{e_{p}}{f(F^{-1}(e_{p}))}>0.
\end{equation}
The middle term is omitted if $\alpha=1$. The first term is positive by the proof of Proposition~\ref{prop:general-welfare}(ii), and the other terms are nonnegative.

\subsubsection*{Intermediate Power Exponents.}
If $1<\kappa_G<2$ and $\gamma_{q,G}(p)\ge\gamma_{q,G}(0)$, the endpoint characterization and strict viewing dominance in Lemma~\ref{lem:power-demand}(iii), (v) satisfy Theorem~\ref{thm:curvature}(i). Hence every platform optimum reveals the stance, with or without rewards.

\section{Additional Calibration Details}\label{app:additional-calibration}
Utility and advertising revenue units follow Appendix~\ref{app:computation}.

\textit{Additional evidence diagnostics.}
The six NewsLens rates in Figure~\ref{fig:evidence}(a) include nonpartisan outlets. The published significance tests control for partisan affiliation and presentation order. Cell denominators and standard errors are unavailable, and the 44,377 pooled clicks do not resolve dependence within users. Panel (b) separates NewsGuard outcomes through June~30 from the July~1--13 paid-service period.

\begin{figure}[!htbp]
    \caption{Observed Demand Evidence}\label{fig:evidence}
    {\centering\includegraphics[width=0.92\textwidth]{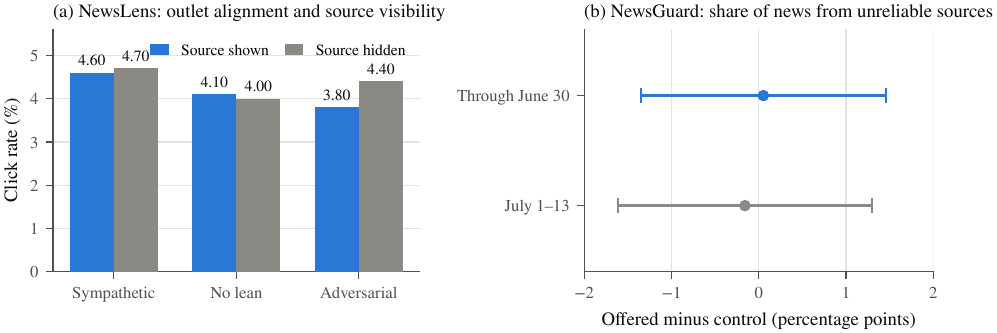}\par}
    \vspace{2pt}
    {\FigureNoteStyle\noindent\NOTE{\FigureNoteName}Panel (a) covers partisan NewsLens users. Panel (b) shows 2020 NewsGuard offer-minus-control differences in unreliable-news share with 95\% Welch intervals \citep{aslett2022news}.\par}
\end{figure}

\citet{gao2018label} report that credibility labels raised the proportion of stance-inconsistent trustworthy articles read from 0.12 to 0.17. The approximate interval for the 5.00-point increase is $[0.44,9.56]$ percentage points. Across the 16 rounding cases in Appendix~\ref{app:computation}, the smallest lower and largest upper endpoints are $-0.74$ and $10.74$ percentage points, so the positive lower bound is sensitive to rounding. Experimenter-selected articles in both comparisons leave the return to quality investment unmeasured.

If hiding the outlet amounts to omission ($\beta=1/2$) and quality stays at $e_0(p)$, the model predicts $\bar q(e_0(p))\approx 4.18\%$, for both outlet types. Source-hidden rates are 4.70\% for sympathetic and 4.40\% for adversarial outlets, leaving the discrepancy unexplained.

\textit{Detailed policy outcomes.}
In Tables~\ref{tab:policies-detail} and~\ref{tab:stakeholders}, omission without rewards gives the largest opposing-view share and less consumer surplus than the cap (Propositions~\ref{prop:welfare}(i) and~\ref{prop:exposure}). Under full disclosure, rewards increase the mass of opposing views.

\begin{table}[!htbp]
\caption{Detailed Policy Outcomes in the Central Scenario}\label{tab:policies-detail}
{\centering\renewcommand{\arraystretch}{1.06}
\begin{tabular}{lrrrrrr}
\hline
\up Policy & $e$ (\%) & $v$ & $\pi_p$ & $\pi_c$ & $w$ & $\sigma$\down\\
\hline
\up Full disclosure, no reward & 60.00 & 420.00 & 189.00 & 177.30 & 377.74 & 0.00\\
Omission, no reward & 60.97 & 424.32 & 190.95 & 177.92 & 380.47 & 0.00\\
Cap, no reward & 60.97 & 424.32 & 190.95 & 177.92 & 380.50 & 0.00\\
Full disclosure, optimal reward & 79.49 & 547.89 & 200.33 & 253.30 & 470.45 & 46.22\\
Common cap, optimal reward & 80.37 & 552.66 & 202.18 & 254.12 & 473.31 & 46.52\\
Omission, optimal reward & 80.37 & 552.66 & 202.18 & 254.12 & 473.29 & 46.52\\
Audit-contingent cap, optimal reward & 80.37 & 552.66 & 202.18 & 254.12 & 473.37 & 46.52\\
Ecosystem-surplus benchmark & 100.00 & 682.48 & 187.78 & 345.53 & 556.69 & 119.34\down\\
\hline
\end{tabular}\par}
\vspace{2pt}
{\TableNoteStyle\noindent\NOTE{\TableNoteName}Except for the percentage share $e$, entries are per item in units of $10^{-4}$. Platform profit is net of $\sigma$. Rewards are the minimum needed to implement each target. The ecosystem-surplus benchmark uses full disclosure at $e_w$.\par}
\end{table}

\begin{table}[!htbp]
\caption{Stance Information, Consumer Surplus, and Exposure in the Central Scenario}\label{tab:stakeholders}
{\centering\renewcommand{\arraystretch}{1.06}
\begin{tabular}{lrrrrr}
\hline
\up Policy & $\beta$ & $b$ & $w_v$ & $\chi$ & $\chi/v$ (\%)\down\\
\hline
\up Full disclosure, no reward & 1.00 & 0.00 & 11.44 & 190.00 & 45.24\\
Omission, no reward & 0.50 & 0.00 & 11.61 & 212.16 & 50.00\\
Cap, no reward & 0.75 & 0.00 & 11.63 & 206.93 & 48.77\\
Full disclosure, optimal reward & 1.00 & 116.29 & 16.82 & 253.43 & 46.26\\
Common cap, optimal reward & 0.75 & 115.76 & 17.02 & 271.09 & 49.05\\
Omission, optimal reward & 0.50 & 115.76 & 17.00 & 276.33 & 50.00\\
Audit-contingent cap, optimal reward & $(1,\beta_c,1)$ & 115.76 & 17.08 & 256.82 & 46.47\\
Ecosystem-surplus benchmark & 1.00 & 238.67 & 23.38 & 320.19 & 46.91\down\\
\hline
\end{tabular}\par}
\vspace{2pt}
{\TableNoteStyle\noindent\NOTE{\TableNoteName}The reward $b$ is per verified high-quality item. The values of $b$, $w_v$, and $\chi$ are in units of $10^{-4}$. $\chi/v$ is the opposing-view share. The contingent accuracies are ordered as favorable, unfavorable, and unaudited.\par}
\end{table}

\textit{Calculating exposure.}
An opposing viewer receives a matching cue with probability $1-\beta$ under the binary symmetric experiment. Averaging over the audit signal $S_q$ gives
\begin{equation}\label{eq:chi-binary}
 \chi=\tfrac12\mathbb E\big[(1-\beta)(y(S_q)+m)+\beta(y(S_q)-m)^+\big].
\end{equation}
For audit-contingent previews, use the outcome-specific $\beta$ and $m$ inside the expectation. Under $\nu_t$, average $\chi$ and $v$ across components before taking their ratio.

\textit{Disclosure across matched scenarios.} In 16 cases in Table~\ref{tab:ranges}, disclosure optimization without rewards lowers ecosystem surplus despite weak quality and profit gains over unrewarded full disclosure (Proposition~\ref{prop:welfare}).

\textit{Expected reward budgets.}
Figure~\ref{fig:budget-frontier} applies Theorem~\ref{thm:budget}. The one-dimensional target search in Appendix~\ref{app:computation} agrees with a search over $(t,e)$ to within $7.80\times10^{-6}$.

In the top row, $p<h$ and $\bar q(e_0(p))>p$, so all feasible targets lie on branch~$\mathrm I$. The profit slope $\frac12\alpha(p-\ell)(1-\rho-e)$ is negative since $e\ge0.60>1-\rho$. The smallest feasible $t$ is zero for $e\ge\bar e$. Below $\bar e$, it implements a zero-reward target that earns less than the zero-reward cap (Proposition~\ref{prop:outside-nonid}(i)). The cap therefore wins at every budget, with target $\min\{e^{\mathrm I}(\ell),e_{\bar\sigma}\}$, where $e_{\bar\sigma}$ solves $e(\bar ce-\rho\alpha\delta_q)=\bar\sigma$ on $[\bar e,\infty)$. Target and profit rise until $\bar\sigma\approx46.52\times10^{-4}$. The unconstrained target is below the ecosystem-surplus target (Proposition~\ref{prop:stakeholders}(iii)).

In the bottom row, profit rises at $e=1$ up to $t=\min\{1,\bar\sigma/0.02\}$ (proof of Corollary~\ref{cor:mixed}). For $0\le\bar\sigma<0.02$, profit is strictly convex on the remaining budget boundary, including the affine target boundary at $\bar\sigma=0$. The other endpoint is full disclosure, whose target $e_{\mathrm{full}}<1$ solves $\bar\sigma=0.04e_{\mathrm{full}}^2-0.02e_{\mathrm{full}}$. The mix at $e=1$ earns $0.36+\bar\sigma$, beating full disclosure by $(1-e_{\mathrm{full}})(3-2e_{\mathrm{full}})/25>0$ and the cap for $\bar\sigma>0$.

\begin{figure}[!htbp]
    \caption{Expected Reward Budgets and Randomized Disclosure}\label{fig:budget-frontier}
    {\centering\includegraphics[width=0.92\textwidth]{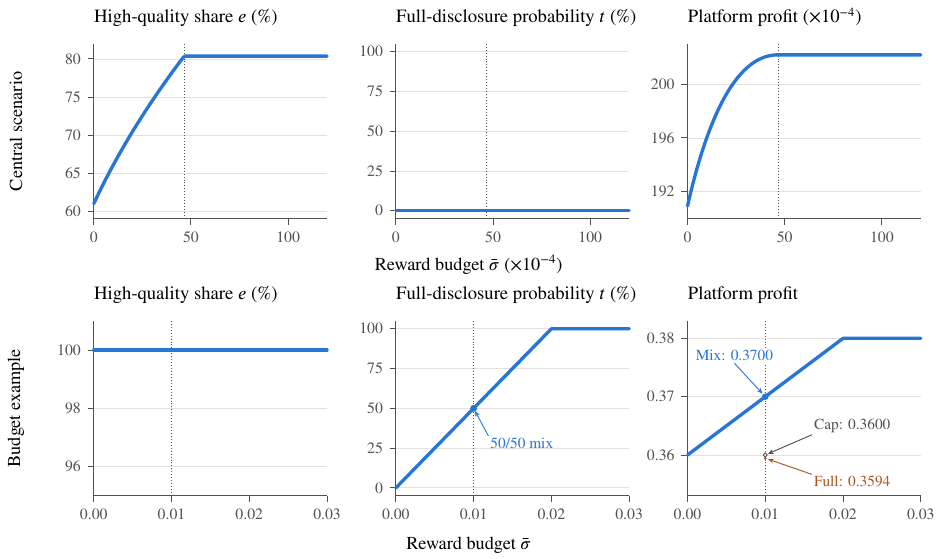}\par}
    \vspace{2pt}
    {\FigureNoteStyle\noindent\NOTE{\FigureNoteName}Budget values cap expected payout per item. Dotted lines mark unconstrained reward expenditure in the central scenario and the budget in Corollary~\ref{cor:mixed}.\par}
\end{figure}

\textit{Contract adaptation under verification errors.}
At central audit coverage $\alpha=0.50$, we vary the conditional error rate $\varepsilon$ and search over common binary previews and rewards at positive error rates. We compare the best contract found with the cap and reward $b\approx115.76\times10^{-4}$ chosen at $\varepsilon=0$. Both series coincide there. For each contract, we use the smallest investment equilibrium, average viewing over audit outcomes, and subtract expenditure from the platform's share of revenue (Proposition~\ref{prop:noisy}(iii)).

We split the search at crossings of $y_h(e)$ or $y_\ell(e)$ with $m$. Clearing the positive denominators in \eqref{eq:yHL} gives a cubic for interior roots of \eqref{eq:noisy-fp}. We check the original equation for roots in each interval, including tangencies and endpoints. Zero investment requires $b=0$. At saturation, $\alpha(1-2\varepsilon)b\ge\bar c$, and any further reward only raises expenditure.

An independent check allows any equilibrium and uses the least nonnegative reward supporting each target at the cutoff $\bar ce$. At fixed $e$, viewing and the required reward are piecewise affine in $m$, so the search checks $0$, $p$, any interior kink at $y_h(e)$, $y_\ell(e)$, or $\bar q(e)$, and any zero-reward boundary. The target and contract searches agree at all six positive error rates in Table~\ref{tab:errors}. Each plotted contract has a unique equilibrium.

Full disclosure and the cap tie in computed profit after reward optimization at errors of 5\%, 10\%, and 20\%. At 40\%, the reoptimized contract earns positive profit with zero reward, whereas the retained contract yields a loss (Figure~\ref{fig:verification-errors}).

\begin{figure}[!htbp]
    \caption{Contract Adaptation under Verification Errors}\label{fig:verification-errors}
    {\centering\includegraphics[width=0.92\textwidth]{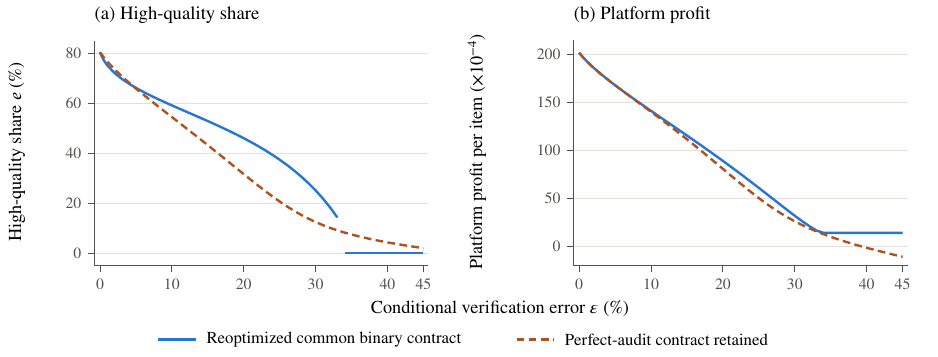}\par}
    \vspace{2pt}
    {\FigureNoteStyle\noindent\NOTE{\FigureNoteName}Coverage is $\alpha=0.50$. The gap in (a) separates the last positive and first zero shares sampled under reoptimization.\par}
\end{figure}

\begin{table}[!htbp]
\caption{Reoptimized and Retained Contracts at Fixed Audit Coverage}\label{tab:errors}
{\centering\renewcommand{\arraystretch}{1.06}
\begin{tabular}{r@{\qquad}rrrr@{\qquad}rr}
\hline
\up & \multicolumn{4}{c}{Reoptimized} & \multicolumn{2}{c}{Retained}\\
$\varepsilon$ (\%) & $\beta$ & $b$ & $e$ (\%) & $\pi_p$ & $e$ (\%) & $\pi_p$\down\\
\hline
\up 0.00 & 0.7493 & 115.76 & 80.37 & 202.175 & 80.37 & 202.175\\
0.10 & 0.7799 & 113.58 & 79.60 & 201.212 & 79.96 & 201.207\\
1.00 & 0.9823 & 105.82 & 75.16 & 193.681 & 76.66 & 193.588\\
5.00 & 1.0000 & 117.89 & 66.11 & 168.211 & 65.83 & 168.207\\
10.00 & 1.0000 & 153.23 & 59.09 & 141.468 & 54.43 & 140.484\\
20.00 & 1.0000 & 239.67 & 45.96 & 89.242 & 31.59 & 80.931\\
40.00 & 1.0000 & 0.00 & 0.00 & 14.200 & 4.29 & $-1.414$\down\\
\hline
\end{tabular}\par}
\vspace{2pt}
{\TableNoteStyle\noindent\NOTE{\TableNoteName}$b$ and $\pi_p$ are in units of $10^{-4}$. Among computed profit ties, the table reports the most informative candidate.\par}
\end{table}

\textit{Sensitivity to the distribution of outside options.}
Proposition~\ref{prop:outside-nonid} gives the uniform and quadratic calibrations that match the same click rates and baseline quality share. In the quadratic economy, $\bar c$ exceeds the support bound $\rho\alpha\bar\gamma_{q,G}\approx239.19\times10^{-4}$ of Section~\ref{sec:outside} and lies below the uniform-demand bound $\rho\alpha\delta_q\approx805.09\times10^{-4}$.

Table~\ref{tab:outside-policies} gives the outcomes for Figure~\ref{fig:matched-sensitivity}(a). Disclosure choices are the same with or without rewards. The tie-breaking rule selects the cap over omission under uniform outside options. In the quadratic calibration, every feasible target at the listed separations satisfies $\bar q(e)>m$. Rational bounds show that profit is strictly concave quadratic there with positive slope at $e=1$, so the optimal reward induces full investment.

\begin{table}[!htbp]
\caption{Disclosure Policies Under Two Calibrated Outside-Option Distributions}\label{tab:outside-policies}
{\centering\renewcommand{\arraystretch}{1.06}
\begin{tabular}{llrr@{\qquad}rrrr}
\hline
\up & & \multicolumn{2}{c}{Without rewards} & \multicolumn{4}{c}{With optimized reward}\\
Outside options & Disclosure & $e$ (\%) & $\pi_{p,G}$ & $e$ (\%) & $b$ & $\sigma_G$ & $\pi_{p,G}$\down\\
\hline
\up Uniform & Omission or cap & 60.97 & 190.95 & 80.37 & 115.76 & 46.52 & 202.18\\
 & Full disclosure & 60.00 & 189.00 & 79.49 & 116.29 & 46.22 & 200.33\\
Quadratic & Omission & 59.97 & 188.35 & 100.00 & 319.16 & 159.58 & 231.66\\
 & Cap & 59.97 & 188.37 & 100.00 & 319.16 & 159.58 & 231.68\\
 & Full disclosure & 60.00 & 189.00 & 100.00 & 318.93 & 159.46 & 232.35\down\\
\hline
\end{tabular}\par}
\vspace{2pt}
{\TableNoteStyle\noindent\NOTE{\TableNoteName}The units of $b$, $\sigma_G$, and $\pi_{p,G}$ are $10^{-4}$. Each rewarded disclosure policy optimizes its own $b$.\par}
\end{table}

\textit{Computing policies under general outside options.}
For the frontier in Theorem~\ref{thm:two-separations}, one implementation enumerates single separations and feasible two-point mixtures. The other solves a linear program over the same separation grid, which includes the endpoints and any interior $\ell$ and $h$. The target grid includes the zero-reward shares at grid separations and ends at full investment or the highest budget-feasible target. Pair enumeration refines both grids near the best policy. For Proposition~\ref{prop:concave-omission}, analytic bounds establish optimality over finite common stance experiments and rational enclosures certify the rounded outcomes.

In Figure~\ref{fig:premium-curvature}(b), subtracting the chord slope times $\gamma_{q,G}(m)$ from $v_G(e,m)$ gives a function nondecreasing on $[0,\ell]$ and $[h,p]$, convex on $[\ell,h]$, and equal at $\ell$ and $p$. Thus the chord supports the single-separation curve.

\textit{Numerical checks.}
A direct search recomputes the calibrated policies over grids of $\beta$ and $e$ with local refinement, over $\nu_t$, and over 2,300 random asymmetric experiments with two to five signals. Its maxima agree with the exact values to within the search resolution of $1.40\times10^{-8}$. No searched experiment beats the theoretical maximum by more than $2.08\times10^{-17}$ (Theorems~\ref{thm:general}, \ref{thm:joint-finite}, and~\ref{thm:budget}). The thresholds $p_0^*$ and $p_\sigma^*$ agree with numerical solutions to within $4.16\times10^{-17}$ (\eqref{eq:pstar} and Theorem~\ref{thm:joint}).

For uniform outside options, the first implementation evaluates the model directly and uses the closed forms and budget reduction separately. The independent implementation agrees to within $1.19\times10^{-8}$ for closed-form or one-dimensional results and $6.32\times10^{-6}$ for budget comparisons. It checks 200 parameter vectors, including $\alpha=1$, $p=0$, $\bar c=\rho\alpha\delta_q$, and $h+p=1$. An independent search matches the uniform-cost reward solution to within $1.11\times10^{-16}$. For general outside options, independent fixed-premium solutions cross-check the frontier, and exact arithmetic verifies the examples in Proposition~\ref{prop:concave-omission} and Proposition~\ref{prop:outside-nonid}.

\subsection{Examples of Audit Contingency and Outside Revelation}\label{app:preview-examples}
\textit{Audit-contingent previews.}
The example in Section~\ref{sec:audit-contingent} uses $(h,\ell,p,\alpha,\rho,\bar c)=(0.40,0.10,0.45,0.50,0.70,0.13)$ and uniform costs. The branch comparisons below verify both optima.

\textit{Outside revelation under an expected reward budget.}
In Corollary~\ref{cor:mixed}, outside revelation up to $\lambda=0.50$ leaves the effective optimum at $t=0.50$ with full investment. At $\lambda=0.75$, the optimum uses the cap on all unrevealed items and induces $90.21\%$ high quality. Platform profit is $3604.25\times10^{-4}$, down from $3700.00\times10^{-4}$ when $\lambda=0$. At $\lambda=1.00$, when every stance is known, quality and profit fall to $80.90\%$ and $3594.43\times10^{-4}$. The budget binds in all three cases. The comparisons below verify the optima.

\textit{Verification of the Audit-Contingent Preview Example.}\label{app:example-audit-contingent}
In Appendix~\ref{app:preview-examples}, $d(h,p)=17/40$, $d(\ell,p)=11/40$, and $e_0(p)=21/52>1-\rho$. Thus the lower endpoint in Theorem~\ref{thm:audit-contingent} applies throughout. It is $\underline v_\ell(e)=\max\{1/10,17/40-13e/35\}$, with a switch at $e=7/8$. As $p>h$, $d(\bar q(e),p)=11/40+3e/20$ throughout. Substitution into \eqref{eq:audit-contingent-profit} gives the maximized profit at each target,
\[
\begin{cases}
21/200-(93/2800)e+(39/700)e^2, & 21/52\le e\le 7/8,\\
9/160+(37/200)e-(13/100)e^2, & 7/8\le e\le1.
\end{cases}
\]
The first branch is strictly convex and gives $1047/10400$ at $21/52$ and $759/6400$ at $7/8$. The second branch is strictly concave with derivative $-17/400$ at $7/8$, so it decreases throughout. Hence profit is maximized at $e=7/8$, with $b=0$ and $v_\ell=\ell$.

For common previews, Theorem~\ref{thm:joint-finite} reduces the comparison to the cap and full disclosure. Their unconstrained quadratic candidates are $3/4$ and $3/8$, below their unrewarded shares $21/26$ and $21/52$, respectively. By Proposition~\ref{prop:two-candidates}, both choose zero reward, and the cap's profit $267/2600$ exceeds full disclosure's $1047/10400$. Conditioning raises the share by $7/104$ and profit by $441/2848$ of the common-preview profit.

\textit{Verification of the Outside Revelation Example.}\label{app:example-outside-revelation}
In the economy of Corollary~\ref{cor:mixed}, the optimum at $\lambda=0$ has $t=1/2$, so any $\lambda\le1/2$ preserves it. For $\lambda=3/4$, the admissible probabilities lie on the budget-binding branch studied in that corollary's proof. Profit optimized over $e$ is strictly convex on this branch, so it suffices to compare $t=3/4$ with $t=1$. At $t=3/4$, the budget equation $e[0.04e-(0.04-0.02t)]=0.01$ gives $e=(5+\sqrt{89})/16$ and profit $(97+5\sqrt{89})/400$. At $t=1$, it gives $e=(1+\sqrt5)/4$ and profit $0.27+0.04\sqrt5$. The former profit is larger by the bounds $\sqrt{89}>943/100$ and $\sqrt5<56/25$. At $\lambda=1$ the latter is the only disclosure policy. In each case $b=\bar\sigma/(\alpha e)$.

\section{Consumer-Surplus Valuation and Welfare Sensitivity}\label{app:welfare-weight}
For a finite experiment with separation distribution $\nu$, apply \eqref{eq:W} to $w_v(e,\nu)$ and $v(e,\nu)$ to obtain $w^{(\varpi)}(e,\nu)$. Under general outside options, write $w_G^{(\varpi)}$ using $w_{v,G}$ and $v_G$ in the same objective. The conversion weight leaves investment incentives, minimum rewards, and platform profit unchanged.

\textit{Welfare at a fixed preview.}
At the minimum implementing reward, $w^{(\varpi)}-\pi_p=\varpi w_v+\pi_c$ is strictly increasing in the target by the proof of Proposition~\ref{prop:general-welfare}(ii). The same argument with $G$ applies by the proof of Proposition~\ref{prop:general-demand-welfare}(i). Thus a platform-optimal reward that raises quality strictly raises weighted surplus, and no target below a platform optimum maximizes it. For strict target ordering when $e_p<1$, the right-increment bounds in these proofs replace the marginal consumer-surplus term by $\varpi$ times that term. It remains strictly positive, and the other bounds are unchanged. For general $G$, this uses the conditions in Proposition~\ref{prop:general-demand-welfare}(i): $e_p=e_{0,G}(\nu)$ or $G$ has a continuous density on $(0,1]$. The marginal gap in \eqref{eq:W-gap} likewise multiplies its first term by $\varpi$.

\textit{Disclosure at a common target.}
With uniform outside options, full disclosure can implement every feasible target, weakly raises viewing, and strictly raises consumer surplus if some positive-probability cue has separation below $p$. Thus it also maximizes the weighted ecosystem objective once the target is optimized, as in Propositions~\ref{prop:benchmark} and~\ref{prop:general-welfare}(iii). Under general outside options satisfying the viewing dominance condition of Proposition~\ref{prop:general-demand-welfare}(ii), the same common-target comparison applies. If $e<e_{0,G}(p)$, the increase to $e_{0,G}(p)$ under full disclosure raises both consumer surplus and viewing net of investment costs by the bounds in that proof. Hence the full-disclosure conclusion holds for every $\varpi>0$ under the respective demand conditions.

\textit{Disclosure without rewards.}
In Proposition~\ref{prop:welfare}, weighted surplus at the induced target is $\varpi w_{v,0}+(1-\rho)v_0+\pi_{c,0}$. The existing convexity and limiting arguments apply to this sum for every $\varpi>0$. Its right derivative at $\ell$ is $w_0'(\ell^+)+(\varpi-1)w_{v,0}'(\ell^+)$ by \eqref{eq:derivs}. The cap beats full disclosure on a nonempty interval immediately above $\ell$ in the algebraic extension exactly when this derivative is negative, with policy comparisons restricted to feasible $p$. The ecosystem threshold can therefore depend on the weight.

\textit{Concave-demand example.}
At the primitives of Proposition~\ref{prop:concave-omission}, compare omission and full disclosure at their respective surplus-maximizing targets. Since $\alpha=1$ and $K(e)=e^2/4$, the weighted surplus at either $m=0$ or $m=p$ is a strictly concave quadratic with derivative $\gamma_{q,G}(m)+\varpi[\psi_G(h,m)-\psi_G(\ell,m)]-e/2$. For $\varpi=1,2$, its root is strictly above $e_{0,G}(m)=\gamma_{q,G}(m)/2$ and below one, since $0<\gamma_{q,G}(m)<23/100$ and $0<\psi_G(h,m)-\psi_G(\ell,m)\le13/100$. Both bounds follow from the proof of Proposition~\ref{prop:concave-omission}. The target is therefore implemented by a positive reward.

Substituting these targets gives Table~\ref{tab:welfare-weight}. At omission the expressions are rational. For full disclosure, enclose $\sqrt{21}$, $\sqrt{14}$, and $\sqrt{71}$ between adjacent multiples of $10^{-8}$ with lower numerators $458257569$, $374165738$, and $842614977$, respectively. Squaring the endpoints verifies these bounds, which certify the rounding and the ranking. At weight two, the full-disclosure policy strictly exceeds the best omission policy, so omission ceases to maximize weighted surplus.

\begin{table}[!htb]
\caption{Ecosystem Surplus under Alternative Consumer-Surplus Valuations}\label{tab:welfare-weight}
{\centering\renewcommand{\arraystretch}{1.08}
\begin{tabular}{clrr}
\hline
\up $\varpi$ & Preview & Optimal $e$ (\%) & $10^4 w_G^{(\varpi)}$\down\\
\hline
\up 1 & Omission & 36.93 & 7781.02\\
1 & Full disclosure & 49.67 & 7327.45\\
2 & Omission & 53.87 & 9605.40\\
2 & Full disclosure & 64.54 & 9749.47\down\\
\hline
\end{tabular}\par}
\end{table}

\end{APPENDICES}

\end{document}